\documentclass[11pt,a4paper]{article}

\usepackage[T1]{fontenc}
\usepackage[utf8]{inputenc}
\usepackage{lmodern}
\usepackage[margin=2.5cm]{geometry}
\usepackage{microtype}

\usepackage{amsmath}
\usepackage{amssymb}
\usepackage{xcolor}
\usepackage{graphicx}
\usepackage{subcaption}
\usepackage{float}
\usepackage{placeins}
\usepackage{enumitem}
\usepackage{tikz}
\usepackage{authblk}
\usepackage{etoolbox}
\usepackage{array}

\AtBeginEnvironment{tabular}{\footnotesize}
\AtBeginEnvironment{tabularx}{\footnotesize}
\AtBeginEnvironment{longtable}{\footnotesize}
\definecolor{highlightgreen}{RGB}{146,208,80}
\definecolor{highlightpink}{RGB}{255,0,210}

\usepackage[backend=biber, style=numeric-comp]{biblatex}

\DeclareBibliographyDriver{inproceedings}{%
  \usebibmacro{bibindex}%
  \usebibmacro{begentry}%
  \printnames{author}%
  \setunit{\addperiod\space}%
  \textquotedbl\printfield{title}\textquotedbl%
  \setunit{\space}%
  \printtext{in\space}%
  \printfield[emph]{booktitle}%
  \printtext{,\space}%
  \mkbibbold{\printfield{year}}%
  \setunit{\addcomma\space}%
  \printfield{pages}%
  \usebibmacro{finentry}%
}

\usepackage[colorlinks=true,linkcolor=blue!50!black,citecolor=blue!50!black,urlcolor=blue!50!black]{hyperref}

\newcommand\figref{Figure~\ref}

\newcommand{\beginsupplement}{%
    \setcounter{figure}{0}
    \setcounter{section}{0}
    \renewcommand{\thefigure}{S\arabic{figure}}%
    \renewcommand{\figurename}{Supplementary Figure}
}

\newcommand{\PaperTitle}{Electron-tomography-informed super-resolved X-ray nanotomography of hierarchical porous materials}

\newcommand{\TitleBlock}[1][]{%
  \begin{center}
    \ifx\relax#1\relax\else{\large\scshape #1\par}\vskip 0.8em\fi
    {\LARGE\bfseries \PaperTitle\par}
    \vskip 1.5em
    {\normalsize
      Dominik Drobek\textsuperscript{1},
      Tom Kirstein\textsuperscript{2},
      Niklas Eiermann\textsuperscript{2},
      Allison Götz\textsuperscript{1},
      Moritz Buwen\textsuperscript{1},
      Orkun Furat\textsuperscript{3},
      Umair Bleyer-Sultan\textsuperscript{4},
      Nicolas Vogel\textsuperscript{4},
      Erdmann Spiecker\textsuperscript{1},
      Volker Schmidt\textsuperscript{2}, and
      Benjamin Apeleo Zubiri\textsuperscript{1,*}\par}
    \vskip 1em
    {\small\itshape
      \textsuperscript{1}Institute of Micro- and Nanostructure Research (IMN) \& Center for Nanoanalysis and Electron Microscopy (CENEM), Friedrich-Alexander-Universität Erlangen-Nürnberg, IZNF, Cauerstraße 3, 91058 Erlangen, Germany\par
      \textsuperscript{2}Institute of Stochastics, Ulm University, Helmholtzstraße 18, 89069 Ulm, Germany\par
      \textsuperscript{3}SDU Applied AI and Data Science Unit, University of Southern Denmark, Campusvej 55, 5230 Odense, Denmark\par
      \textsuperscript{4}Institute of Interfaces and Particle Technology (IPT), Friedrich-Alexander-Universität Erlangen-Nürnberg, Cauerstraße 4, 91058 Erlangen, Germany\par}
    \vskip 1em
    {\small\textsuperscript{*}Corresponding author: \href{mailto:benjamin.apeleo.zubiri@fau.de}{benjamin.apeleo.zubiri@fau.de}}
  \end{center}
  \vskip 1em
}

\begin{document}

\TitleBlock

% ---------------------------------------------------------------
% Abstract and keywords
% ---------------------------------------------------------------
\begin{abstract}
\noindent
Correlative, scale-bridging nanotomography is essential to link process, structure, and properties in hierarchical porous materials, but individual imaging modalities face a trade-off between field of view and spatial resolution. In X-ray nanotomography (nano-CT), Zernike phase-contrast effects further hinder quantification. This study introduces electron-tomography-informed nano-CT (ETiCT), a two-part strategy that uses high-resolution electron tomography (ET) to improve lower-resolution nano-CT images of larger volumes. A needle-shaped, pyramidal specimen fabricated by laser ablation and focused ion beam milling enables both modalities to image the same region. Within this shared volume, 360°-ET provides a missing-wedge-free, high-resolution 3D experimental reference. First, co-registered ET annotations guide supervised nano-CT segmentation, reducing the influence of Zernike halo and shade-off effects and improving pore delineation and pore-size estimates relative to uninformed thresholding. Second, a generative adversarial network (GAN) trained on paired grayscale nano-CT inputs and high-resolution ET targets produces super-resolved 2D images with ET-like contrast, reduced halos, and sharper pore-material interfaces. Mesopore-like textures below the resolving power of nano-CT reflect learned microstructural priors rather than experimentally verified features. Together, these ETiCT workflows improve segmentation fidelity and interface sharpness, supporting quantitative, scale-bridging 3D characterization of hierarchical porous and particulate materials.
\end{abstract}

\medskip
\noindent\textbf{Keywords:} nano-CT, electron tomography, correlative microscopy, super-resolution, generative adversarial network, hierarchical porous material

\bigskip

% ---------------------------------------------------------------
% Main text
% ---------------------------------------------------------------
\section{Introduction}

Nanotomography techniques – including electron tomography (ET), focused ion beam (FIB) scanning electron microscopy (SEM) serial sectioning and nano X-ray computed tomography (nano-CT) – enable high-resolution 3D imaging and yield quantitative structural information on functional materials, such as catalyst supports and battery electrodes~\cite{scharf2022bridging,apeleo2021,Withers_2019}. They provide quantitative access to key descriptors – particle and pore sizes, their spatial distribution, interconnectivity, and the material's chemical composition – crucial for establishing process-structure-property relationships~\cite{scharf2022bridging}. Because relevant structural features (e.g., pores) and their descriptors often span multiple length scales, their hierarchical organisation strongly influences performance (e.g., transport properties and accessibility of catalytically active sites), making scale-bridging 3D analyses essential~\cite{Withers_2019}. \\

A fundamental constraint of any single imaging modality is the inherent trade‑off between field of view (FOV) and spatial resolution: larger volumes entail lower resolution. Strategies to mitigate this compromise include enlarging the effective FOV by stitching \cite{kyrieleis2009image,englisch2023} and combining complementary 3D techniques that cover different FOVs and resolutions \cite{burnett2019completing}. For instance, ET delivers nanometer-scale- and, in favourable cases, atomic-scale-resolution over very small volumes, with performance governed by the material, electron dose, and specimen geometry, which typically ranges from a few nanometers to several micrometers \cite{baba2023three,Goris2013,wang2018magic}. Missing‑wedge artefacts present in limited tilt-angle reconstructions can be suppressed using 360°-ET, in which a needle‑shaped specimen is tilted over at least 180° to obtain a complete tilt series \cite{Koguchi2001,apeleo2021}. More recently, electron ptychographic tomography has enabled 3D reconstructions of heterogeneous nanomaterials, including those containing light elements, at atomic resolution \cite{nguyen2024,romanov2025}. \\

Larger specimens, from a few micrometers up to about 100 µm, can be probed by X‑ray microscopy (XRM) and nano‑CT \cite{withers2021x,apeleo2021,sultan2023meso}, achieving spatial resolutions of a few tens of nanometers. In this regime, absorption contrast follows the Beer-Lambert law and provides mass-thickness information, while phase-contrast imaging – for example, with a Zernike phase ring – enhances visibility in low‑Z and porous materials exhibiting abrupt refractive‑index variations. However, Zernike phase contrast produces image intensities that are not directly proportional to attenuation or thickness, complicating quantitative tomography and data interpretation; common artefacts include halos (edge enhancement) and shade-off (contrast flattening within larger structures) \cite{Vartiainen2014,Yang2014}. Quantitative analysis therefore requires separating phase and amplitude (phase retrieval). Because detectors record intensity only, this inverse problem is inherently ill‑posed \cite{zuo2020transport} and must be regularized. Approaches include iterative phase‑retrieval algorithms \cite{fienup1978reconstruction,fienup1982phase}, model‑based analytical methods that formulate and invert a forward imaging model \cite{kumar2015image,paganin2002simultaneous,langer2008quantitative,yu2017phase,burvall2011phase,allen2001phase,beltran20102d,mayo2002quantitative,guigay2007mixed}, and data‑driven approaches based on machine and deep learning \cite{wang2024use,dong2023phase,nishizaki2020analysis,wu2021three,han2022phase,silveira2024deep}, with hybrid schemes offering additional gains \cite{mohan2016direct}. Yet most established methods target propagation‑based X‑ray microscopy, and dedicated solutions for Zernike phase‑contrast nano‑CT remain comparatively limited \cite{paganin2002simultaneous,langer2008quantitative,yu2017phase,burvall2011phase,allen2001phase,beltran20102d,mayo2002quantitative,guigay2007mixed}. Even with accurate phase-amplitude recovery, achievable resolution and quantitative accuracy are ultimately constrained by source brightness and stability, optical transfer (coherence, numerical aperture, lens characteristics), radiation dose, detector sampling and signal transfer, and sample motion. \\

Correlative imaging that integrates ET with nano‑CT offers a route to bridge scales and mitigate modality-specific limitations \cite{lou2020multi,ziesche2023multi}. Realising the full value of such datasets requires quantitative tomography enabling robust, precise 3D data segmentation to derive reliable descriptors \cite{maire2014quantitative}. In this regard, AI‑informed segmentation has shown promise for complex microstructures and challenging contrasts \cite{apeleo2021,englisch20233d,della2024physics}. \\

Beyond segmentation, machine‑learning-assisted reconstruction \cite{villarraga2024assessing,mirzaee2023minireview,BROSSET2026114414} and super‑resolution methods, most prominently using generative adversarial networks (GAN) \cite{furat2022,dahari2023,Song2023}, can enhance image fidelity and effective resolution, reduce artefacts, and reveal fine structural details. For example, a super-resolution GAN (SRGAN)~\cite{Ledig2017} was trained on low-/high-resolution grayscale SEM image pairs of Li-ion battery cathode particles and achieved markedly better crack segmentation on super-resolution images than on upsampled low-resolution data~\cite{furat2022}. In another study, 3D segmented super-resolution micro-CT volumes with only a few discrete grayscale levels were generated using a GAN trained on unpaired segmented 2D low-resolution micro-CT images and segmented high-resolution laser‑scanning microscopy images, enabling sub-micron feature detection and correcting mineral-phase segmentation errors in rocks~\cite{ugolkov2025super}. Segmented super-resolution micro-CT volumes of Li-ion battery cathode particles were also generated using a GAN trained on segmented high-resolution SEM images acquired by FIB-SEM serial sectioning and segmented low-resolution X-ray computed tomography volumes~\cite{dahari2023}. These GAN-approaches largely differ in the data they utilize. While in the first example~\cite{furat2022}, a SRGAN was trained in a supervised manner on registered pairs of measured low- and high-resolution images and generated grayscale images, the other two ~\cite{dahari2023,ugolkov2025super} used unpaired 2D and 3D data and generated segmented volumes. \\

In contrast to GANs, the deep image prior (DIP) method requires no training data at all, since a neural network is fitted to a single low-resolution image and its structure alone regularizes the result, but it often fails to recover realistic high-frequency textures~\cite{ulyanov2018deep,ulyanov2020deep}. To address this limitation, DIP was combined with a GAN to estimate image noise~\cite{han2021deep}. Beyond GAN-based methods that directly perform super-resolution in 3D, a 2.5D mixed‑scale dense network (MSDNet) has been used for micro-CT super-resolution, trained on registered low-/high-resolution scan pairs \cite{klos2025super}. Moreover, single-image super-resolution has also been approached with transformer-based architectures, such as SwinIR (image restoration using Swin Transformer)~\cite{Liang2021} and HAT (Hybrid Attention Transformer)~\cite{Chen2023}, as well as with diffusion models, such as SR3 (Super-Resolution via Repeated Refinement)~\cite{Saharia2023} and latent diffusion~\cite{Rombach2022}. These methods were primarily developed and benchmarked on natural-image datasets. Diffusion models generate an image by many successive network evaluations and produce one of several plausible outputs for the same input, whereas a GAN generator is a deterministic function that is applied in a single pass. We therefore restrict ourselves to the GAN approach, whose applicability to microscopy data has been demonstrated~\cite{furat2022,dahari2023,ugolkov2025super}. \\

Taken together, advances in microstructure reconstruction enable recovery of intricate features – such as hierarchical pore networks with interconnected pore systems spanning nanometers to micrometers \cite{schwieger2016hierarchy} – often missed by traditional pipelines and the synthesis of stochastic virtual microstructures that are statistically consistent with experiments \cite{mirzaee2023minireview,fu2026computational}. These capabilities enable more reliable segmentation and higher‑precision quantitative analyses, enhancing insights into microstructural organization and properties. Despite substantial progress across modalities, a key gap remains: methods to generate grayscale super-resolution nano-CT directly from grayscale high-resolution ET – particularly under Zernike phase‑contrast conditions – are still lacking. \\

In this study, we present two coherent strategies that use high‑resolution 360°-ET to inform and enhance lower-resolution nano‑CT of a hierarchically porous, terrace‑shaped pillar specimen. By transferring ET information, we improve nano‑CT reconstruction quality and segmentation fidelity. We refer to these ET‑guided workflows collectively as ET‑informed nano‑CT (ETiCT). In the first approach, co‑registered ET data inform nano-CT segmentation via supervised machine learning, improving pore delineation and enabling more reliable quantitative pore analysis. In the second approach, we perform supervised cross-modal super-resolution of nano-CT using co-registered ET/nano‑CT image pairs, where grayscale Zernike phase-contrast nano-CT serves as input and high-resolution grayscale ET of porous silica (capturing mesopores and small macropores) as target. Because we aim to produce grayscale images with ET-like contrast (not binary segmentations) and have registered pairs of nano-CT and ET images, we adopt a supervised GAN framework. Specifically, we use  enhanced super-resolution GAN (ESRGAN)~\cite{Wang2018}, which improves SRGAN via an enhanced generator and adversarial loss, and its extension ESRGAN‑DP~\cite{Song2023}, which adds a dual perceptual (DP) loss through a second pretrained network. We slightly adapt the loss terms to emphasize transfer of ET grayscale texture statistics to nano‑CT. After training, the network produces super-resolved nano-CT images in 2D with ET-like contrast from grayscale nano-CT inputs. 

\section{Results and Discussion}

\subsection{ET-informed nano-CT (ETiCT) workflow}

\begin{figure} [h!]
\centering
  \includegraphics[width=12cm]{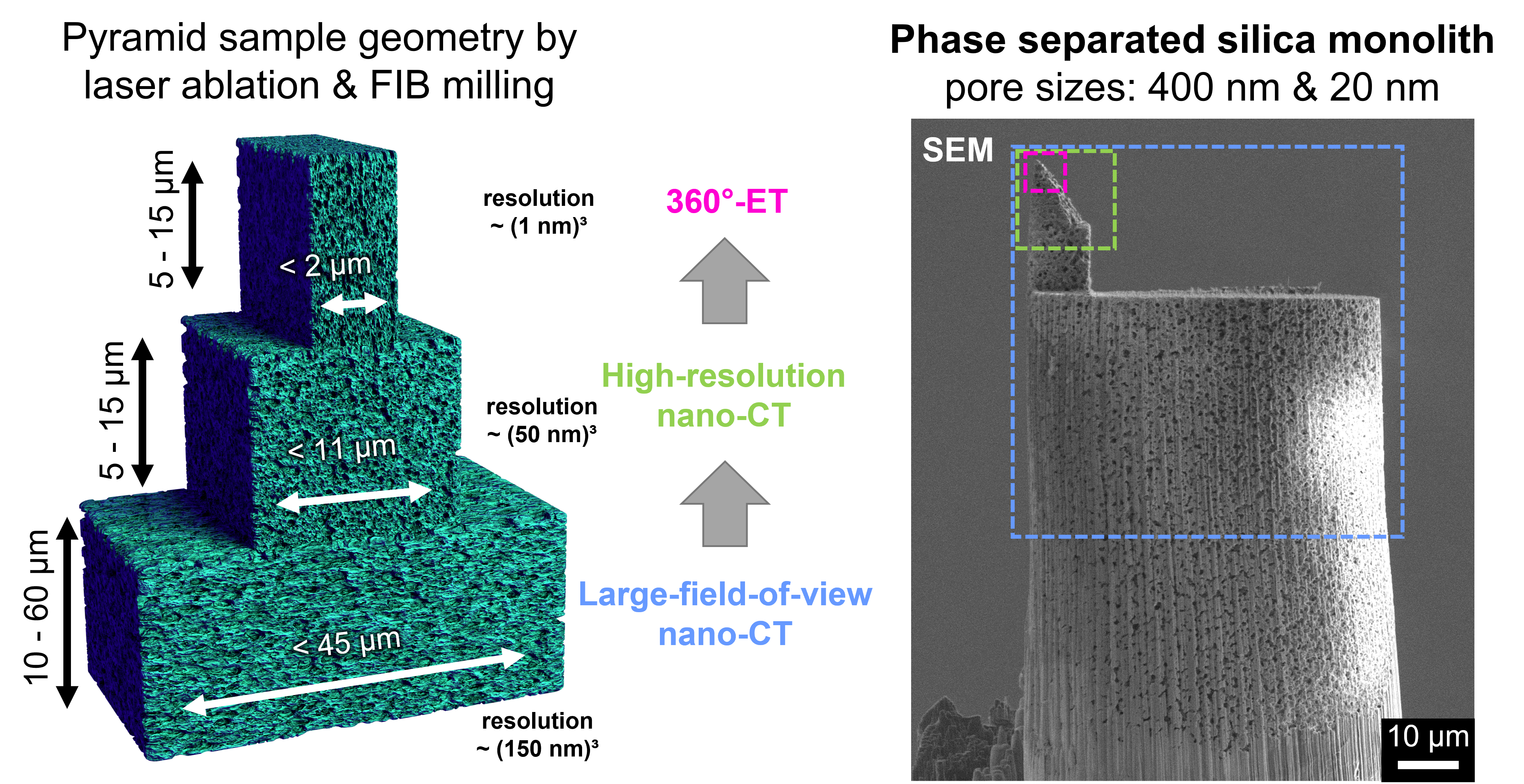}
  \caption{(Left) Principle of ET-informed nano-CT. The indicated specimen dimensions are adapted to the fields of view (FOVs) of the respective 3D imaging modalities. (Right) SEM image of pyramidal sample geometry realized for a phase-separated silica monolith sample with nominal pore sizes of 400 nm and 20 nm. To allow for 3D data registration and correlation, the regions of interest of the higher-resolved scans are also included in the larger FOVs.
 }
  \label{fig:ETiCT_Principle}
\end{figure}

Below, we present ETiCT strategies that leverage ET images to enhance co-registered nano-CT images. All approaches acquire nano-CT and 360°-ET on the same specimen. Consequently, the specimen must have a geometry that accommodates the disparate FOVs and be mounted on a needle post compatible with both the X-ray microscope and the transmission electron microscope. We achieve this by preparing tailored terraced, conical, or pyramidal tips, see \figref{fig:ETiCT_Principle}(left). For bulk material, laser ablation and FIB milling can be employed to machine such a structure~\cite{bailey2017laser}. Alternatives include mechanical preparation such as sawing, grinding and polishing. \figref{fig:ETiCT_Principle}(right) shows the tailored tip geometry prepared on a phase-separated silica monolith with nominal pore sizes of $\sim$400 nm and $\sim$20 nm, which we use to demonstrate the ETiCT strategies in this study. As a model system, the phase‑separated silica, either as monolith~\cite{wu2023diffusion} or as particles~\cite{sultan2025}, exhibits a hierarchical pore architecture linking mesopores to a macropore network, and is relevant as a stationary-phase material in chromatography and as a catalyst support. \\

\begin{figure} [h!]
\centering
  \includegraphics[width=12cm]{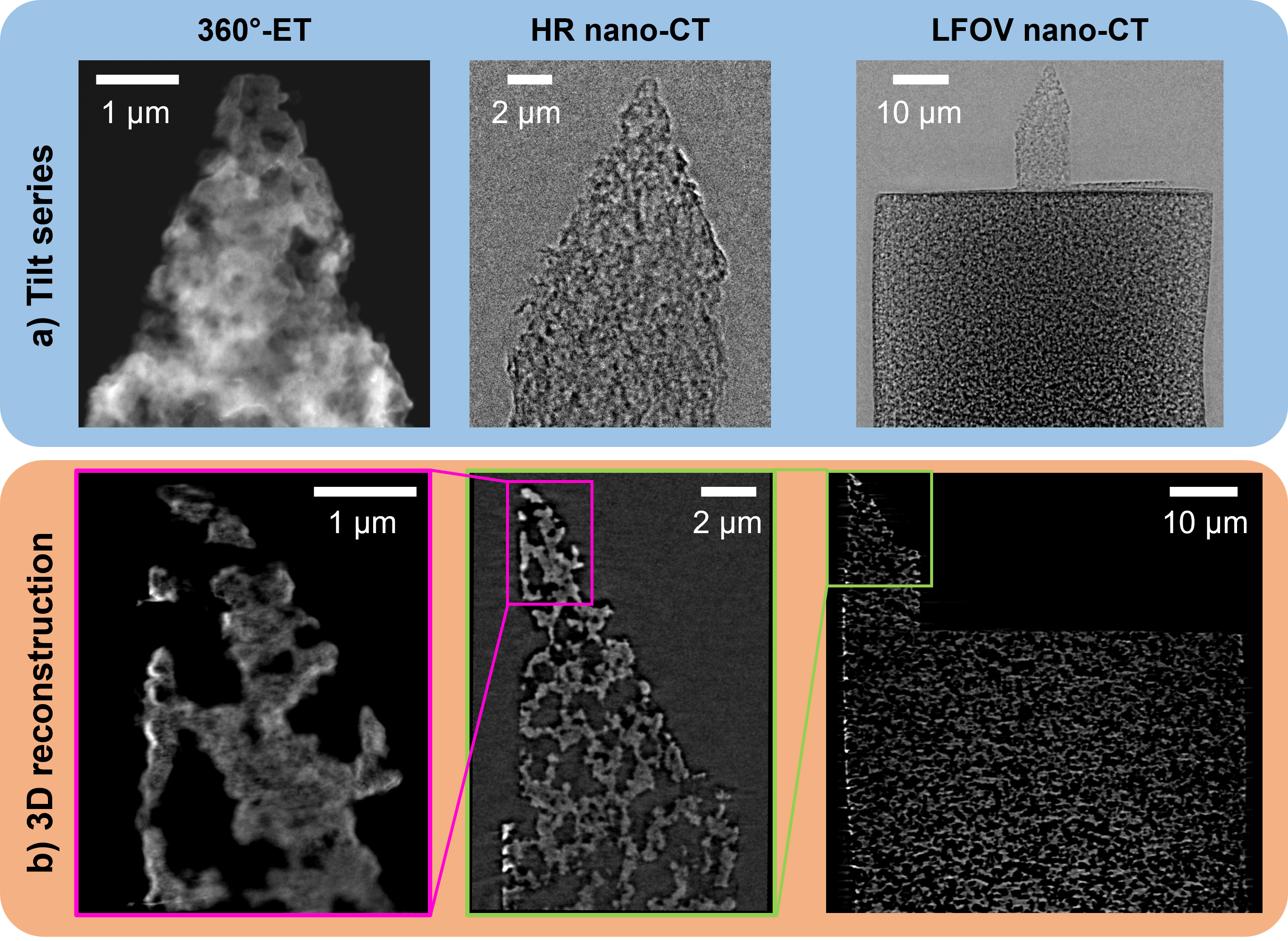}
  \caption{(Top row) Exemplary projections from the 360°-ET, HR nano-CT and LFOV nano-CT tilt series (see Supplementary Videos 1-3 for animated videos of the full tilt series). (Bottom row) Exemplary images (slices) from the 360°-ET, HR nano-CT and LFOV nano-CT 3D reconstructions (see Supplementary Videos 4-6 for animated slicings through the full reconstructed volumes).
 }
  \label{fig:Proj_slices}
\end{figure}

The sample dimensions should be adapted to the available FOVs of the employed microscopic modalities, as shown in \figref{fig:Proj_slices}. For our setup, the thickest part at the bottom of the sample is milled down to a diameter of 10-60 µm to fit the FOV of 65 µm x 65 µm of the large-field-of-view (LFOV) mode of the used laboratory-scale X-ray microscope, a Zeiss Xradia Ultra 810. The center part needs to fit into the FOV of the high-resolution (HR) XRM mode, being 16 µm x 16 µm. The upper portion was examined by 360°-ET, which requires an electron-transparent specimen to resolve the features of interest. The silica monolith has high porosity ($> 50\%$) with the smallest pores in the mesoporous regime; accordingly, we prepared a wedge-shaped top section with a base thickness of a few µm, which was cut as shown in \figref{fig:supp_prep}. \\

Regarding the height of the tailored specimen, one needs to take into account that the investigated region of interest (ROI) – from the thickest to the thinnest part – fits into the FOV of the imaging mode with the lowest spatial resolution, here the LFOV XRM mode.  For reliable inter-modality correlation, the specimen tip must be visible in all 3D reconstructions; this shared, well-defined feature acts as a fiducial, enabling precise registration of congruent ROIs and accurate transfer of high-resolution 360°-ET information to refine the lower-resolution nano-CT volumes. \\

In the following, we showcase the results of two ETiCT workflows:
(1) ET‑informed nano-CT for improved machine‑learning segmentation in Section \ref{sub:ETiCT_seg}, and (2) super‑resolution nano-CT generation in Section \ref{sec:SR_ETiCT}. Both workflows are shown for ET and HR nano‑CT only, with the chosen specimen geometry offering a path to future extension to LFOV nano‑CT.

\subsection{ET-informed nano-CT segmentation}
\label{sub:ETiCT_seg}

\begin{figure} [h!]
\centering
  \includegraphics[width=12cm]{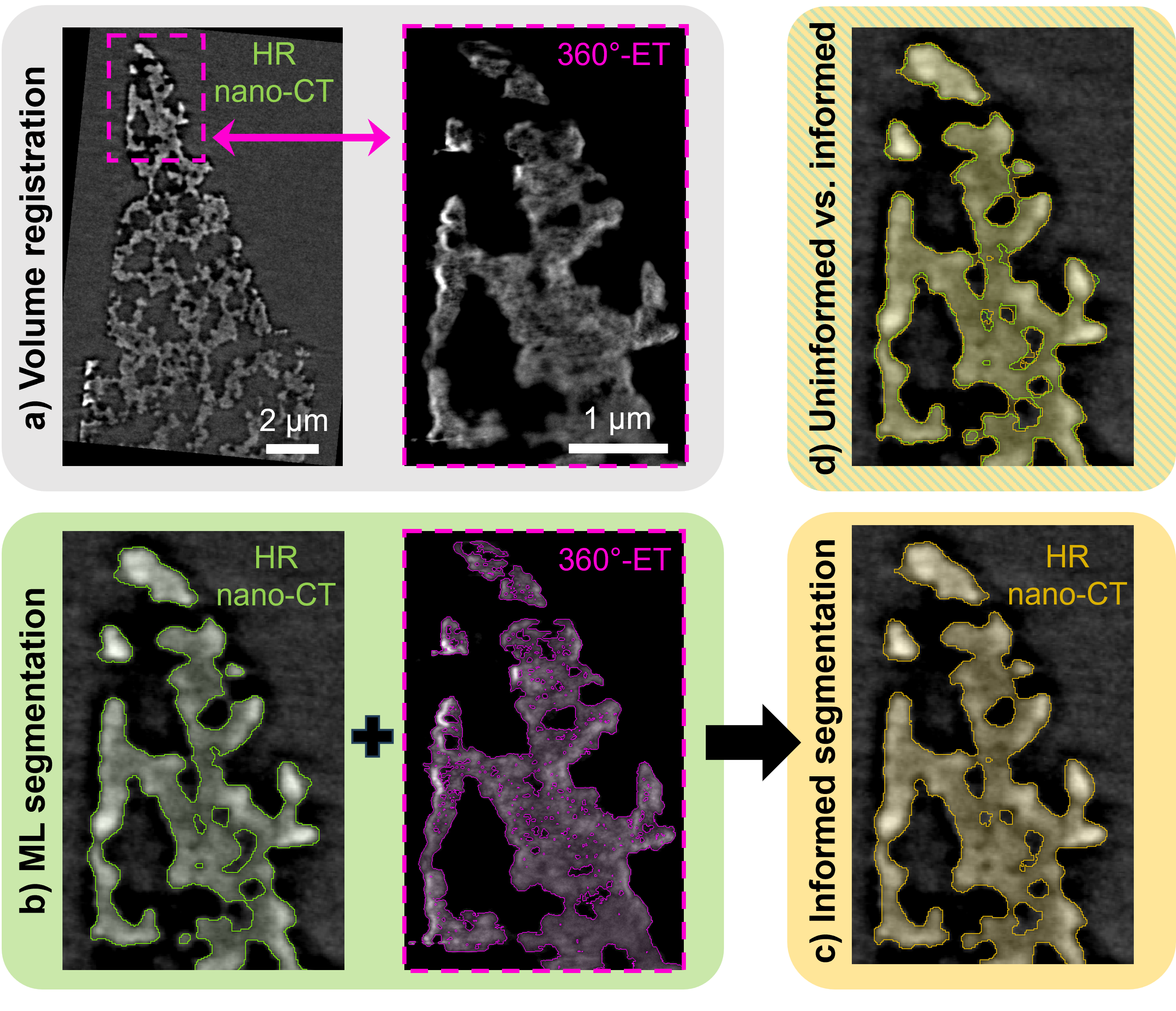}
  \caption{ET-informed nano-CT segmentation workflow: (a) volume registration, (b) machine-learning segmentation, (c) informed nano-CT segmentation. (d) Comparison between uninformed (green outlines) and informed (orange outlines) nano-CT segmentation. See Supplementary Videos 7-9 for animated slicings through the full segmented volumes.
 }
  \label{fig:ET-inf_nano-CT}
\end{figure}

The first ETiCT strategy, shown in \figref{fig:ET-inf_nano-CT}, uses co-registered, high-resolution ET to inform nano-CT segmentation. We first co-register the ET and nano-CT volumes (\figref{fig:ET-inf_nano-CT}a) using the Image Registration Wizard in Thermo Scientific Avizo (version 2021.2). The volumes are aligned using a rigid transform to establish voxel-wise correspondence, with principal-axis alignment applied as an initial pre-alignment step. After volume registration, we train a random forest classifier using ET-derived annotations and apply it to the nano-CT volume. Compared with a baseline segmentation obtained using a random forest classifier trained without ET information, the ET-informed segmentation more accurately reproduces the structural features resolved by ET. Training data are obtained by manually labeling several grayscale images from the co-registered volume (i.e., slices from the 3D reconstruction) into pore and solid. These modality-informed labels guide the classifier to distinguish genuine pore space from Zernike phase-contrast effects in nano-CT. \\

A central motivation for this informed workflow is the bright phase-contrast halo surrounding interfaces in nano-CT, which can bias the apparent position of the pore–material interface and thereby lead to an overestimation of pore sizes in the uninformed segmentation, as illustrated by the representative segmented HR nano-CT slice in \figref{fig:ET-inf_nano-CT}b. By contrast, the ET-informed model learns to account for halo-induced intensity variations and locates the pore–material interfaces at lower (darker) intensities within the halo, yielding more accurate and physically plausible pore delineations (\figref{fig:ET-inf_nano-CT}c,d). We perform machine-learning-based segmentation using ilastik’s random forest classifier~\cite{Sommer2011}, as integrated in arivis Vision4D, adopting a compact, reproducible feature configuration that combines standard feature families with multi-scale smoothing. The utilized parameters – feature type, smoothing, and the scale parameter sigma, as described in Section \ref{sec:segmentation} – enable principled training (i.e., tuning of the pore-material segmentation) while minimizing human operator bias and ensuring repeatability across datasets. \\

\begin{figure} [h!]
\centering
  \includegraphics[width=8cm]{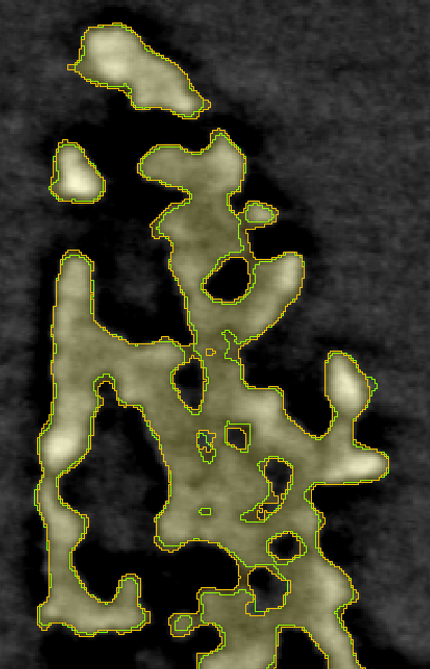}
  \caption{Comparison between uninformed (green outlines) and informed (orange outlines) Zernike phase-contrast nano-CT segmentation. Magnified version of \figref{fig:ET-inf_nano-CT}d.
 }
  \label{fig:Informed_Improvement}
\end{figure}

We first apply the segmentation framework without ET guidance, using the parameters in Table~\ref{tab:arivis_features}, yielding the uninformed nano-CT segmentation in \figref{fig:ET-inf_nano-CT}b (see Supplementary Video 8 for an animated slice-through of the full segmented volume). Relative to the ET reference, this segmentation overestimates the pore space (Supplementary Video 7). In contrast, the ET-informed nano-CT result (\figref{fig:ET-inf_nano-CT}c; Supplementary Video 9), obtained with adapted parameters (Table~\ref{tab:arivis_features}), more closely follows ET-resolved boundaries and suppresses halo-induced over-segmentation. Representative differences between the uninformed (green) and informed (orange) results are highlighted in \figref{fig:ET-inf_nano-CT}d (for a magnified version see \figref{fig:Informed_Improvement}). This ETiCT strategy is particularly useful to overcome blurred boundary effects, which arise in nano-CT segmentations due to the partial-volume effect \cite{bull2013}: when a voxel spans materials with different degree of X-ray attenuation, its intensity is an average. This blurs interfaces, inflates or erodes sub-voxel details like pores, and degrades segmentation accuracy and quantitative measurements. \\

Overall, the ET-informed segmentation replaces an uninformed, halo-prone thresholding by a supervised, cross-modal classifier. This yields smaller, more realistic pores and a narrower pore size distribution (full width at half maximum 587 nm vs. 722 nm for the uninformed case, see \figref{fig:supp_PSD} and Supplementary Videos 10-12), consistent with the higher-fidelity ET reference. 

\subsection{Super-resolution ETiCT}
\label{sec:SR_ETiCT}

\subsubsection{Principle and application to porous silica monolith sample}

\begin{figure} [h!]
\centering
  \includegraphics[width=\linewidth]{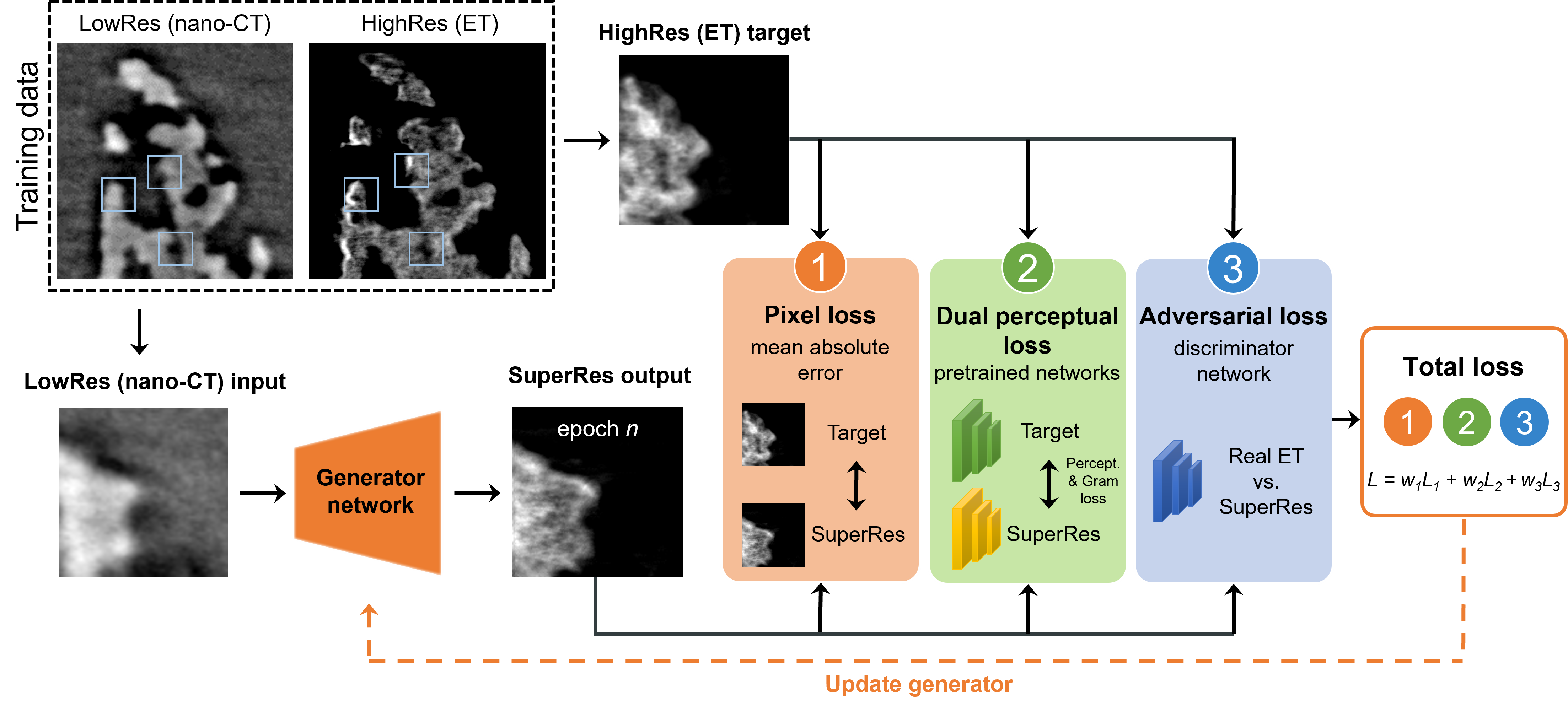}
  \caption{
  Principle of super-resolution nano-CT (SuperRes) with ESRGAN‑DP. The network, referred to as generator, is trained on co-registered image pairs: HighRes targets (360°-ET) and LowRes inputs (Zernike phase-contrast HR nano-CT). At inference, the generator maps LowRes to SuperRes. The generator is trained with a weighted total loss (see Section \ref{sec:met-superres}) comprising: (1) pixel loss (i.e., mean absolute error) between SuperRes and HighRes; (2) adaptive dual perceptual loss computed on feature maps of two pretrained CNNs (VGG-19, ResNet-50), including a Gram (i.e., texture) term; and (3) adversarial loss from a discriminator network trained to classify HighRes as real and SuperRes as fake. Generator and discriminator are trained adversarially up to over 120 epochs, yielding SuperRes images that closely match the HighRes reference.
 }
  \label{fig:ETiCT_GAN}
\end{figure}

The second, complementary ETiCT strategy adapts an established super-resolution microscopy framework~\cite{furat2022} to co-registered ET and nano-CT data. As illustrated in \figref{fig:ETiCT_GAN}, the enhanced super-resolution GAN with adaptive dual perceptual loss (ESRGAN-DP)~\cite{Song2023} learns grayscale texture statistics from ET and transfers them to nano-CT, producing super-resolved images with improved structural fidelity and sharper interfaces. The method operates on co-registered ET–nano-CT image pairs, as described in Section~\ref{sec:met-registration}, by optimizing a similarity metric between the binarized ET and ET-informed nano-CT segmentations obtained as described in Sections~\ref{sub:ETiCT_seg} and~\ref{sec:segmentation}. Because differences in imaging geometry and contrast mechanisms, as well as residual tilt-series alignment errors, limit morphological agreement between the modalities, registration is performed patch-wise to improve local correspondence, as described in Section~\ref{sec:met-registration}.\\

Training uses 360°-ET (in the following referred to as HighRes) 2D images extracted from the 3D reconstruction and co‑registered HR nano-CT (in the following referred to as LowRes) images of the porous silica monolith sample, as shown in \figref{fig:ETiCT_GAN}. In total, 15476 paired samples were used: ET target images at 128 × 128 pixels and HR nano-CT input images at 64 × 64 pixels, resulting in ×2 super‑resolution. We train a generator network to map LowRes to super‑resolved nano-CT images in 2D, in the following referred to as SuperRes. Its objective combines (see Section \ref{sec:met-superres} for more details): \\

\begin{enumerate}[label=(\arabic*)]
    \item an L1/mean absolute error (MAE) loss between the generated SuperRes and the corresponding HighRes targets, 
    \item a dual perceptual loss \cite{Song2023} that compares features extracted from SuperRes and HighRes images using pretrained VGG-19~\cite{simonyan2014very} and ResNet-50~\cite{he2015deepresiduallearningimage} networks – perceptual features from deeper ResNet‑50 layers emphasize global/coarse structure, whereas lower-level VGG-19 features capture finer textures and details,
    \item an adversarial loss derived from a discriminator.
\end{enumerate}

The discriminator is trained with HighRes slices as “real/true” and SuperRes generator outputs as “fake”, using a binary classification loss. The generator, in turn, learns to produce images that the discriminator classifies as real. Training proceeds iteratively up to over 120 epochs, where in each iteration the parameters of the generator and the discriminator are adjusted to decrease their respective losses. Through this adversarial, iterative training, the generator converges toward producing SuperRes images that are difficult to distinguish from the HighRes references. \\

\begin{figure} [h!]
\centering
  \includegraphics[width=12cm]{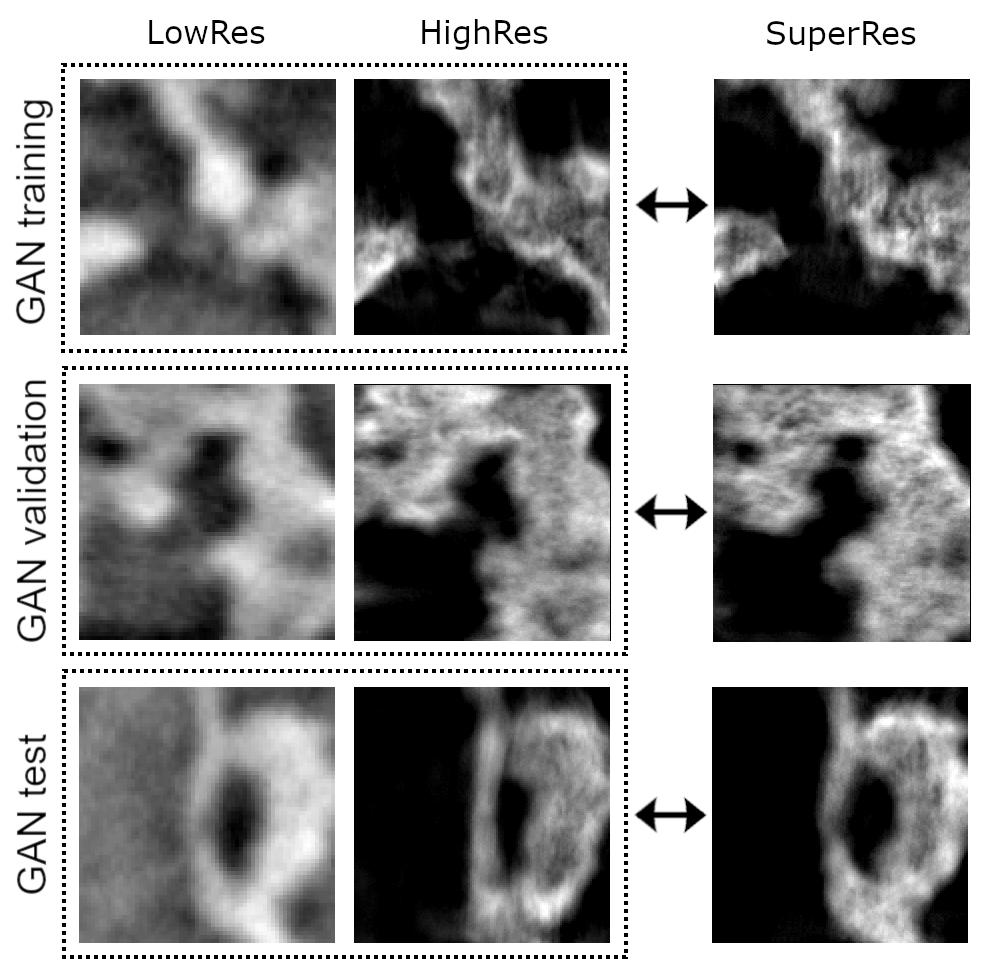}
  \caption{Application of the GAN-based super-resolution nano-CT approach to the porous silica monolith sample. (Top) Training on co-registered pairs (LowRes nano-CT inputs, HighRes 360°-ET targets) and SuperRes outputs (here, training epoch 35). (Middle) Validation on a disjoint set of co-registered LowRes-HighRes pairs with the corresponding SuperRes outputs (here, epoch 75). (Bottom) Testing on another independent set, where the trained network maps LowRes inputs to SuperRes outputs (here, epoch 75) for comparison with HighRes references. 
 }
  \label{fig:Grayscale_Super-Res}
\end{figure}

Representative slices from the co-registered LowRes and HighRes volumes split into training (15,476 pairs), validation (799 pairs), and test (799 pairs) sets, as described in Section~\ref{sec:sr_pairs}, are shown in \figref{fig:Grayscale_Super-Res}. Exemplary LowRes/HighRes training pairs are shown in \figref{fig:traininglrhr_2x3} (left/right). Training data are used to fit network parameters; validation data to select the final model; and the test set solely for final evaluation. Validation and test LowRes/HighRes slices were held out from training, and the trained model is applied slice-wise (image‑by‑image) to the nano‑CT volume (2D inference). \\ 

\begin{figure}[h!]
\centering
\begin{minipage}{12cm}
\centering
\captionsetup[subfigure]{labelformat=empty,justification=centering,font=small,skip=2pt}

% Row 1 (score 0.680)
\begin{subfigure}[t]{0.31\textwidth}
\centering
\begin{tikzpicture}
  \node[inner sep=0pt, outer sep=0pt] (img) {\includegraphics[width=\linewidth]{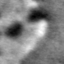}};
  \draw[highlightgreen, line width=1.2pt] (img.south west) rectangle (img.north east);
\end{tikzpicture}
\caption{(a) LowRes}
\end{subfigure}
\hfill
\begin{subfigure}[t]{0.31\textwidth}
\centering
\begin{tikzpicture}
  \node[inner sep=0pt, outer sep=0pt] (img) {\includegraphics[width=\linewidth]{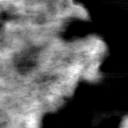}};
  \draw[highlightpink, line width=1.2pt] (img.south west) rectangle (img.north east);
\end{tikzpicture}
\caption{(b) HighRes}
\end{subfigure}
\hfill
\begin{subfigure}[t]{0.31\textwidth}
\centering
\includegraphics[width=\linewidth]{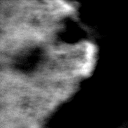}
\caption{(c) SuperRes}
\end{subfigure}

\medskip

% Row 2 (score 0.815)
\begin{subfigure}[t]{0.31\textwidth}
\centering
\begin{tikzpicture}
  \node[inner sep=0pt, outer sep=0pt] (img) {\includegraphics[width=\linewidth]{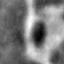}};
  \draw[highlightgreen, line width=1.2pt] (img.south west) rectangle (img.north east);
\end{tikzpicture}
\caption{(d) LowRes}
\end{subfigure}
\hfill
\begin{subfigure}[t]{0.31\textwidth}
\centering
\begin{tikzpicture}
  \node[inner sep=0pt, outer sep=0pt] (img) {\includegraphics[width=\linewidth]{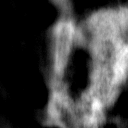}};
  \draw[highlightpink, line width=1.2pt] (img.south west) rectangle (img.north east);
\end{tikzpicture}
\caption{(e) HighRes}
\end{subfigure}
\hfill
\begin{subfigure}[t]{0.31\textwidth}
\centering
\includegraphics[width=\linewidth]{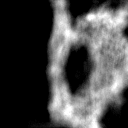}
\caption{(f) SuperRes}
\end{subfigure}

\medskip

% Row 3 (score 0.930)
\begin{subfigure}[t]{0.31\textwidth}
\centering
\begin{tikzpicture}
  \node[inner sep=0pt, outer sep=0pt] (img) {\includegraphics[width=\linewidth]{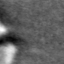}};
  \draw[highlightgreen, line width=1.2pt] (img.south west) rectangle (img.north east);
\end{tikzpicture}
\caption{(g) LowRes}
\end{subfigure}
\hfill
\begin{subfigure}[t]{0.31\textwidth}
\centering
\begin{tikzpicture}
  \node[inner sep=0pt, outer sep=0pt] (img) {\includegraphics[width=\linewidth]{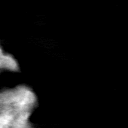}};
  \draw[highlightpink, line width=1.2pt] (img.south west) rectangle (img.north east);
\end{tikzpicture}
\caption{(h) HighRes}
\end{subfigure}
\hfill
\begin{subfigure}[t]{0.31\textwidth}
\centering
\includegraphics[width=\linewidth]{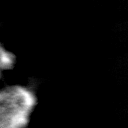}
\caption{(i) SuperRes}
\end{subfigure}
\end{minipage}
\caption{Test set: Exemplary super-resolution nano-CT (SuperRes) outputs from the best-performing GAN checkpoint (75 epochs; right), with corresponding LowRes inputs (left) and HighRes references (center). Rows correspond to different registration scores between LowRes and HighRes: (top) 0.680, (middle) 0.815, (bottom) 0.930.}
\label{fig:superrestest3x3}
\end{figure}

The LowRes images exhibit characteristic Zernike phase‑contrast behaviour: silica edges are halo‑enhanced, with an intensity overshoot at the interface followed by a decay toward the pore. Further, the intensity within the silica phase can approach that of the background (air), an effect known as shade-off. The intensity of the phase-contrast effects is dependent on both feature size and local material composition (i.e., refractive index). By contrast, the HighRes images display well‑interpretable mass‑thickness contrast characteristic of the high-angle annular dark-field (HAADF) scanning transmission electron microscopy (STEM) mode used for ET: the higher the pixel intensity, the higher the local atomic number Z and/or projected sample thickness. Owing to the higher spatial resolution, fine structures such as the intrinsic mesopores in the silica can be resolved. In both LowRes and HighRes images, however, some edges deviate from the otherwise largely homogeneous silica by appearing exceptionally bright, which we attribute to gallium redeposition during Ga+ FIB preparation (cf. \figref{fig:supp_prep} and \figref{fig:supp_Ga-Enrichment}). \\

To quantify the quality of the local alignment between modalities, we define a registration score based on OpenCV’s normalized template-matching correlation coefficient \cite{opencv_release}. The score ranges from 0 (lowest match) to 1 (best match) and is computed for the registered LowRes-HighRes image pairs. High scores typically only occur when only smaller parts of the image contain structural details. \\

\begin{figure}[H]
\centering
\captionsetup[subfigure]{labelformat=empty,justification=centering,font=small,skip=2pt}

% Row 1
\begin{subfigure}[t]{0.31\textwidth}
\centering
\includegraphics[width=\linewidth]{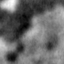}
\caption{(d) LowRes; score = 0.659}
\end{subfigure}
\hfill
\begin{subfigure}[t]{0.31\textwidth}
\centering
\includegraphics[width=\linewidth]{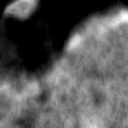}
\caption{(e) HighRes; score = 0.659}
\end{subfigure}
\hfill
\begin{subfigure}[t]{0.31\textwidth}
\centering
\includegraphics[width=\linewidth]{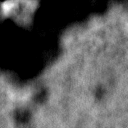}
\caption{(f) SuperRes; score = 0.659}
\end{subfigure}

\medskip

% Row 2
\begin{subfigure}[t]{0.31\textwidth}
\centering
\includegraphics[width=\linewidth]{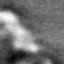}
\caption{(a) LowRes; score = 0.758}
\end{subfigure}
\hfill
\begin{subfigure}[t]{0.31\textwidth}
\centering
\includegraphics[width=\linewidth]{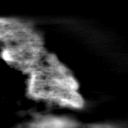}
\caption{(b) HighRes; score = 0.758}
\end{subfigure}
\hfill
\begin{subfigure}[t]{0.31\textwidth}
\centering
\includegraphics[width=\linewidth]{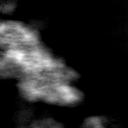}
\caption{(c) SuperRes; score = 0.758}
\end{subfigure}

\medskip

% Row 3
\begin{subfigure}[t]{0.31\textwidth}
\centering
\includegraphics[width=\linewidth]{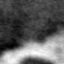}
\caption{(g) LowRes; score = 0.919}
\end{subfigure}
\hfill
\begin{subfigure}[t]{0.31\textwidth}
\centering
\includegraphics[width=\linewidth]{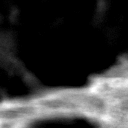}
\caption{(h) HighRes; score = 0.919}
\end{subfigure}
\hfill
\begin{subfigure}[t]{0.31\textwidth}
\centering
\includegraphics[width=\linewidth]{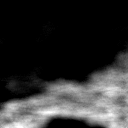}
\caption{(i) SuperRes; score = 0.919}
\end{subfigure}

\caption{
Validation set: Exemplary super-resolution nano-CT (SuperRes) outputs (75 epochs; right) with their corresponding LowRes inputs (left) and HighRes references (center). Rows correspond to different registration scores from (top) lower to (bottom) higher.}
\label{fig:superresval3x3}
\end{figure}

\figref{fig:superrestest3x3} presents exemplary SuperRes results for the test set (see \figref{fig:superresval3x3} for exemplary results of the validation set) alongside their corresponding LowRes and HighRes image pairs across varying registration quality (for all image pairs: 0.50 $<$ registration score $<$ 0.97). The SuperRes images mostly preserve morphology but adopt ET‑informed contrast learned from the HighRes data: the empty background appears dark, silica is bright, halos are suppressed, and interfaces are sharper and cleaner (cf. \figref{fig:metrics_test}c). Some local features may appear intensity-biased (darker/brighter) and show minor shape distortions. As the registration score decreases (or structural complexity increases), the likelihood of morphological deviations from the HighRes reference rises. The silica interior shows finer textural detail consistent with its mesoporous character observed by ET. Importantly, these sub‑voxel mesopore patterns in SuperRes are network‑generated priors rather than ground truth; they should be interpreted qualitatively, with quantitative pore metrics at that scale derived only from original ET data. 

\subsubsection{Super-resolution quality assessment}

To assess super-resolution reconstruction quality, we employed a suite of complementary descriptors that probe different facets of fidelity. \\

First, we computed four standard image-quality metrics to quantify agreement with the high-resolution reference. Intersection over union (IoU), also known as the Jaccard index, quantifies the agreement between binarized segmentations \cite{jaccard1902lois, bertels2019optimizing}. Spearman’s rank correlation coefficient (SRC) \cite{spearman1904} evaluates the monotonic relationship between grayscale intensities and is robust to global brightness and contrast changes. The structural similarity index (SSIM) \cite{Sadykova2017} measures perceptual similarity by jointly comparing local luminance, contrast, and structure, thereby reflecting the realism of reconstructed textures and intensities. The edge-based structural similarity index (ESSIM) \cite{Sadykova2017} extends this concept to emphasize boundary sharpness and edge fidelity. Refer to Section \ref{sec:sr_evaluation} for more detailed definitions of the used descriptors. \\

\begin{figure}[h!]
    \centering
    \includegraphics[width=8cm]{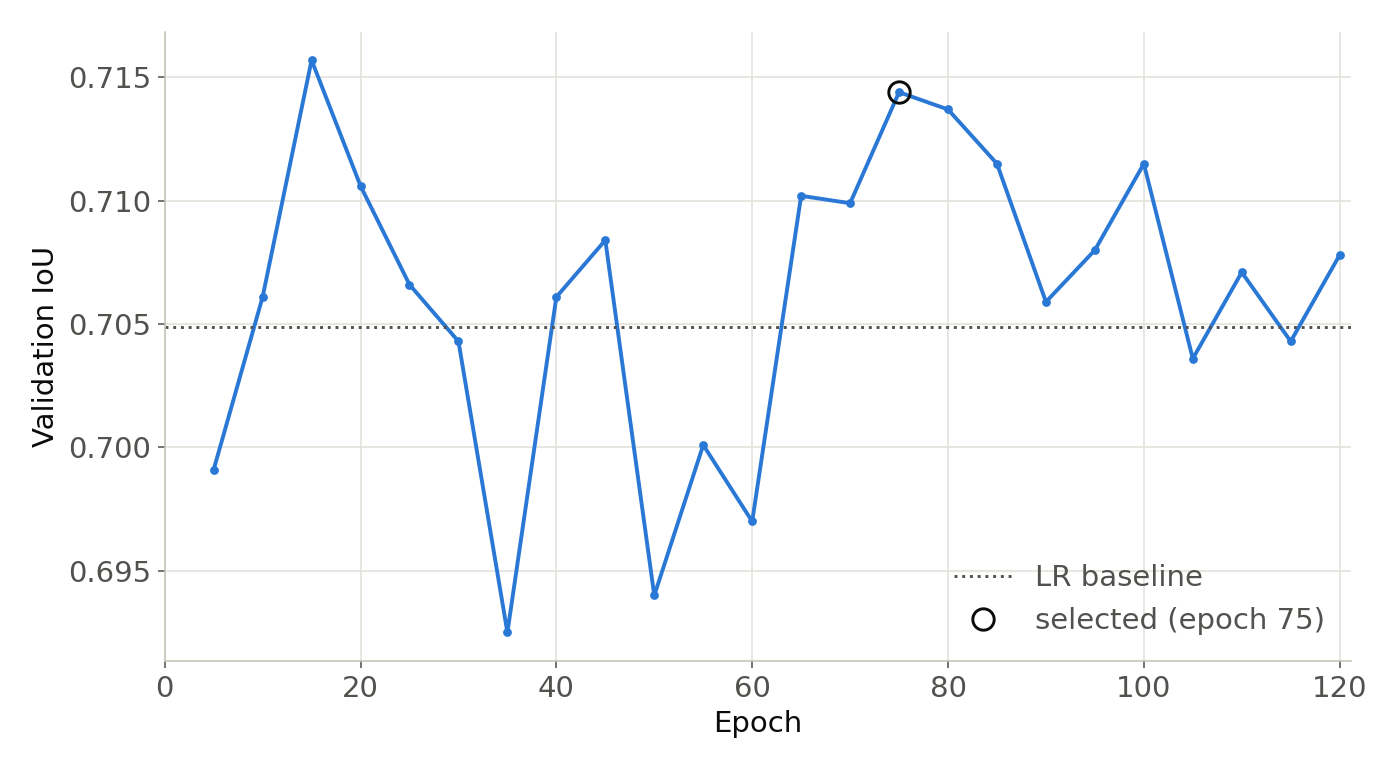}
    \caption{Validation Intersection over Union (IoU) of the super-resolved segmentation over training epochs. For each epoch, the super-resolved validation images (799 images in total) are binarized at the threshold that maximizes the mean IoU with the HighRes mask for that epoch. The dotted line is the mean IoU of the LowRes (LR) segmentation with the HighRes mask. Every fifth epoch above epoch 60 is considered for model selection.}
    \label{fig:model_selection}
\end{figure}

\begin{figure}[htbp]
\centering

\centering
\captionsetup[subfigure]{justification=centering,font=small,skip=2pt}

% Total column height (tune if needed to fit the page)
\newlength{\colh}
\setlength{\colh}{1.0\textheight}

% Left column: (a), vertically centered
\begin{minipage}[c]{0.49\textwidth}
\centering
\vspace*{\fill}
\begin{subfigure}[c]{\linewidth}
\centering
\includegraphics[width=\linewidth,height=0.7\colh,keepaspectratio]{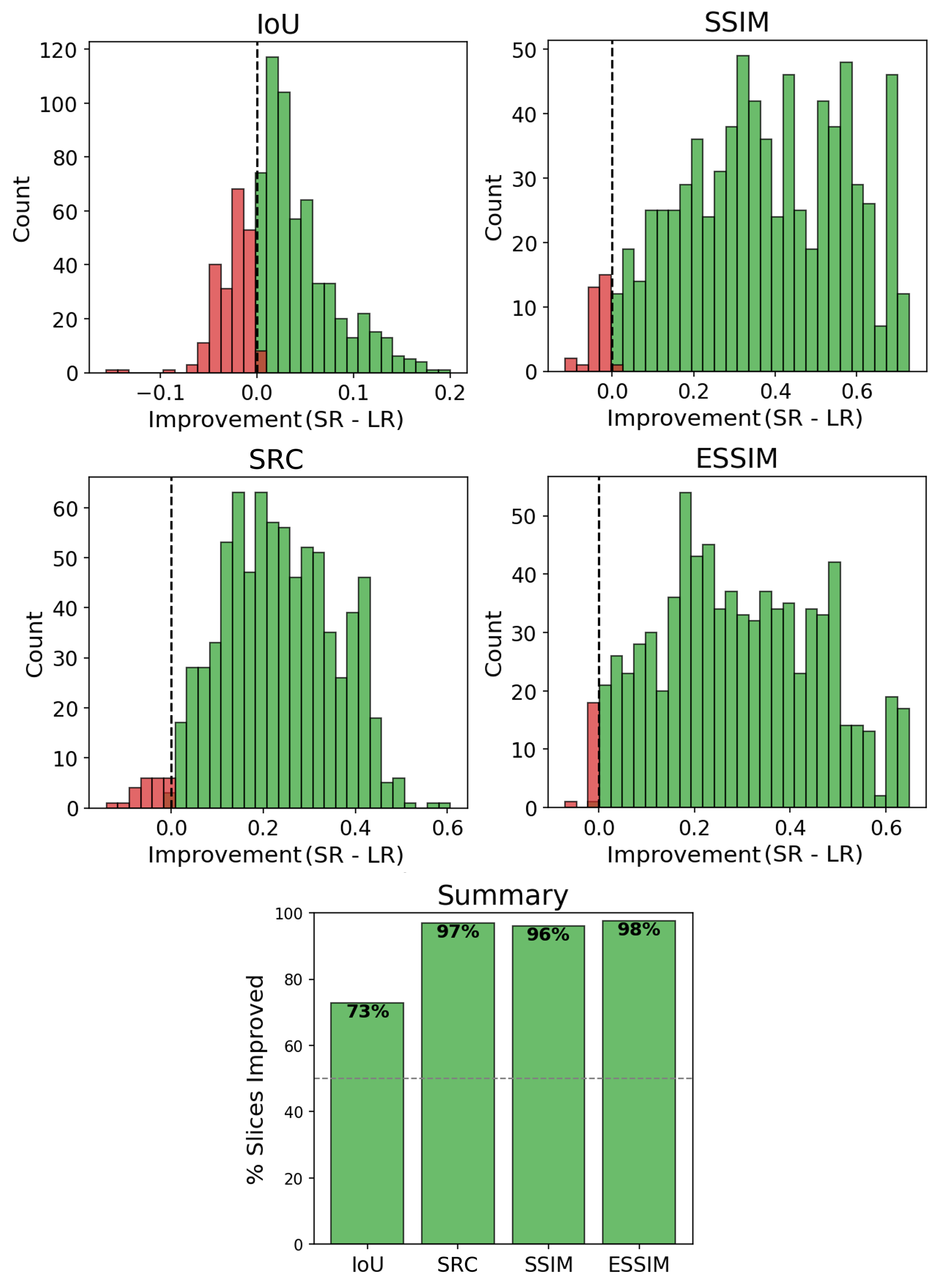}
\caption{Histogram of SR - LR improvements}
\end{subfigure}
\vspace*{\fill}
\end{minipage}
\hfill
% Right column: (b) on top, (c) below
\begin{minipage}[t]{0.49\textwidth}
\begin{subfigure}[t]{\linewidth}
\centering
\includegraphics[width=\linewidth,height=0.35\colh,keepaspectratio]{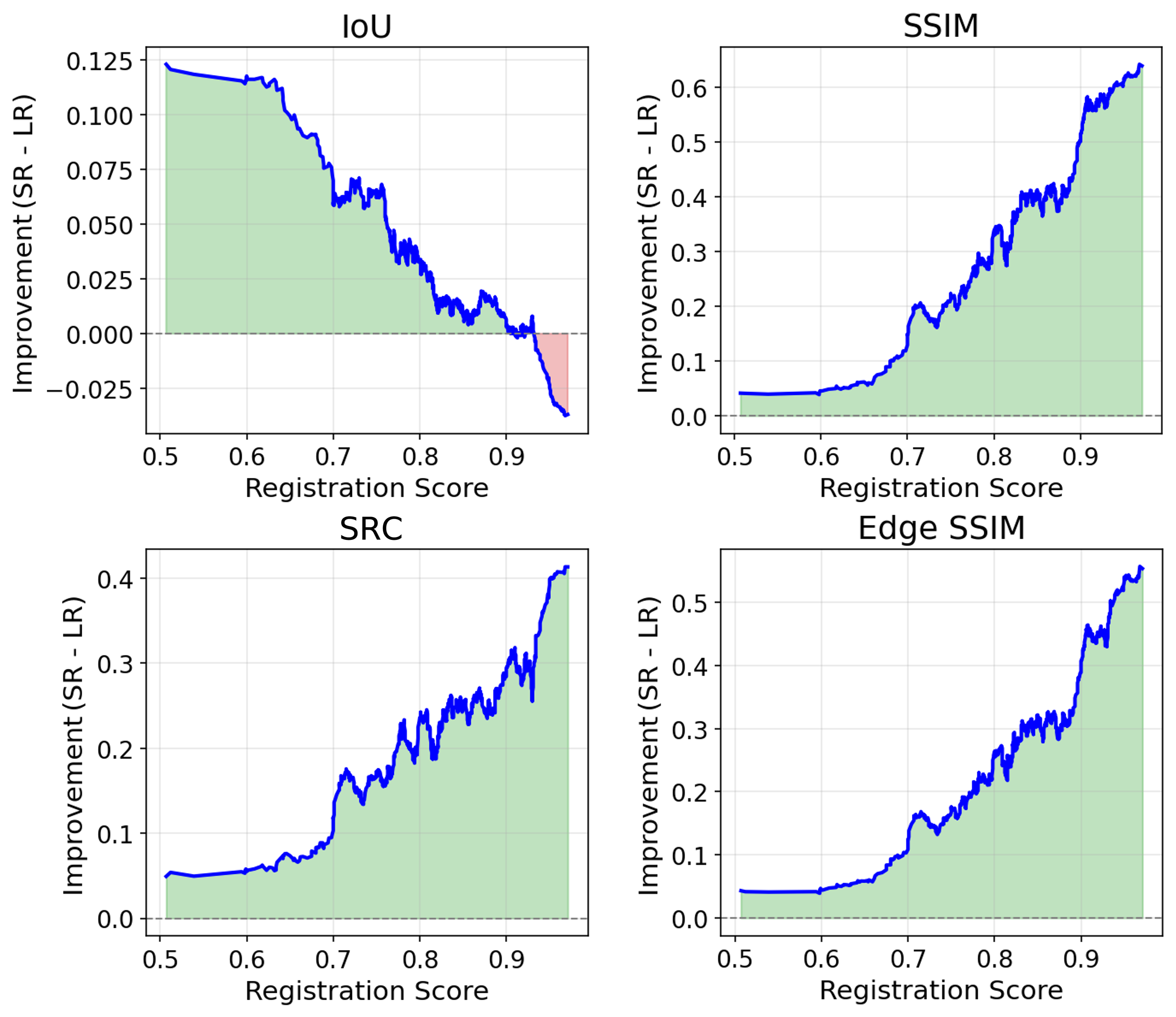}
\caption{Mean Improvement(SR - LR) related to registration score}
\end{subfigure}

\vspace{0.5em}

\begin{subfigure}[t]{\linewidth}
\centering
\includegraphics[width=\linewidth,height=0.35\colh,keepaspectratio]{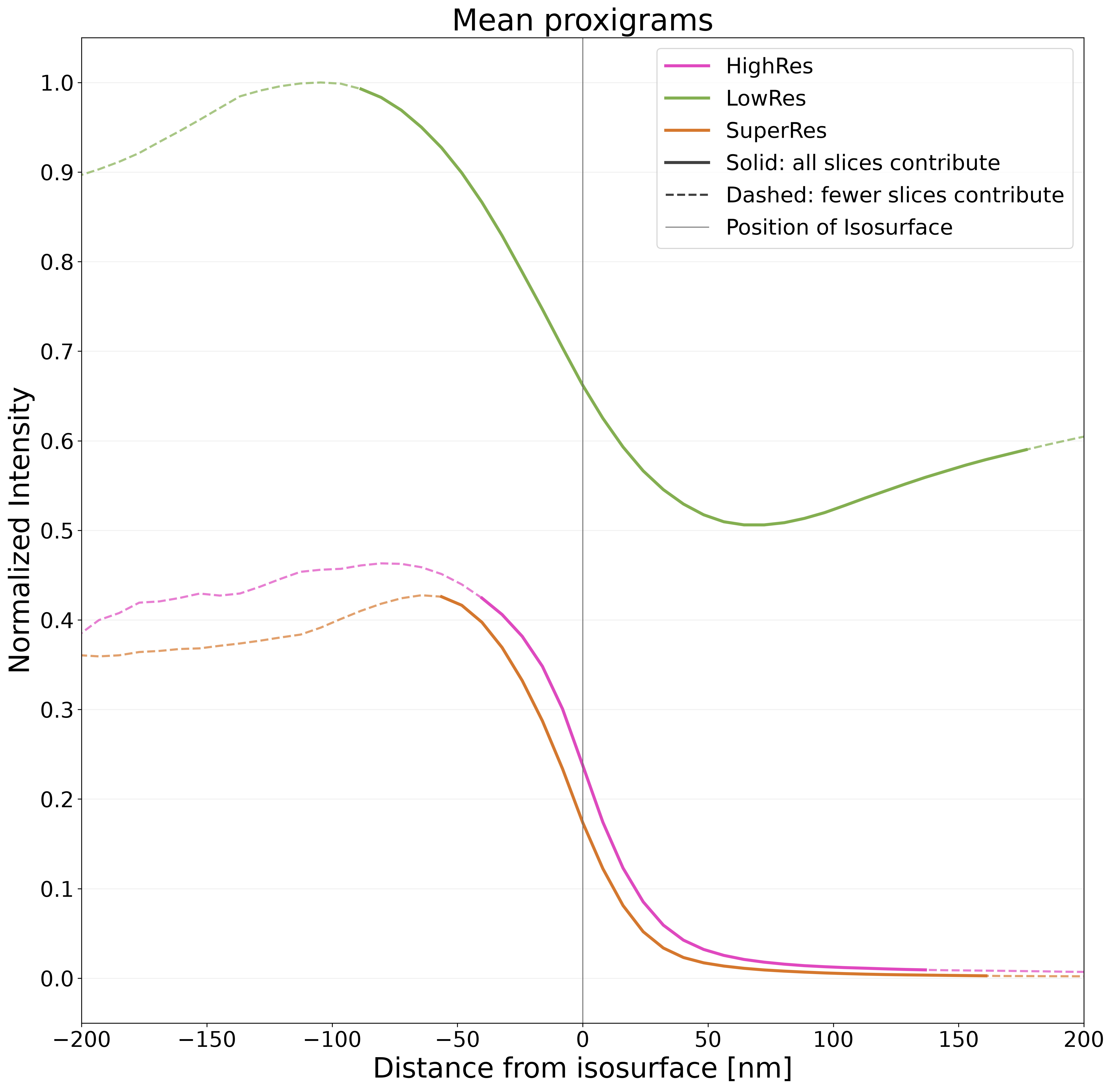}
\caption{Mean intensity profiles normal to material–pore interface}
\end{subfigure}
\end{minipage}

\caption{Quality metrics for super-resolution nano-CT at 75 training epochs on the test set: (a) Histograms (31 bins spanning the full data range) of SuperRes (SR) and LowRes (LR) improvement across all image pairs; (b) mean Improvement(SR - LR) values as a function of the registration score (rolling average over 20 consecutive image pairs sorted by registration score); (c) Proxigram analysis: mean intensity profile normal to the material–pore interface (material left, pore right), averaged over the 799 test pairs. The interface (center) is the isosurface from the segmentations. Solid lines indicate distances supported by all slices; dashed lines mark ranges with fewer samples (profiles truncated by neighboring pores or image borders). Mean curves are shown on a normalized intensity scale (normalized to highest intensity value in the test set).
}
\label{fig:metrics_test}
\end{figure}

For illustration, we chose a single GAN checkpoint – the 75‑epoch model – that achieved the highest validation IoU (\figref{fig:model_selection}). 
Note that the mean IoU improvement strongly varies based on the region of the specimen from which the pairs originate (\figref{fig:heldout_variability}).
As a selection criterion, we required the mean IoU(SuperRes, HighRes) to be larger than the mean IoU(LowRes, HighRes), ensuring that SuperRes improves morphological agreement with the HighRes reference (i.e., structural outlines coincide more closely). Epochs below 40 were excluded because undertrained models often exhibit periodic microstructural artifacts (\figref{fig:vallowscore_813}c). Moreover, most checkpoints up to 60 epochs did not surpass the IoU(LowRes, HighRes) baseline (i.e., IoU(SuperRes, HighRes) remained lower). Conversely, excessive training can induce overfitting: as adversarial loss overwhelms content loss, the generator memorizes noise, amplifies artifacts, hallucinates details, and loses structural fidelity, degrading image quality – reflected by a gradually declining validation IoU at higher epochs \cite{Song2023,Ledig2017,jabbar2021survey,Wu2026survey}. The selected checkpoint is used for the qualitative examples in \figref{fig:superrestest3x3} and for the quantitative analysis of the test set in \figref{fig:metrics_test}, where SuperRes gains over LowRes are evaluated against the HighRes reference. Improvement scores are computed per slice as Improvement(SR - LR), as described in section \ref{sec:sr_evaluation} and equation \ref{eq:sr_improvement}, enabling a direct SuperRes-LowRes comparison across the test set, always in relationship to the corresponding HighRes target. \figref{fig:metrics_test}a shows histograms of image-pair counts as a function of Improvement(SR - LR) for each quality metric. \\

First, the IoU(SuperRes, HighRes) is in $73\%$ of the tested image pairs higher than IoU(LowRes, HighRes), indicating substantial improvements in morphological agreement. Next, SRC(SuperRes, HighRes) is higher than SRC(LowRes, HighRes) in $97\%$ of the test image pairs, demonstrating a significantly better correspondence of intensity distributions. Furthermore, both SSIM and its edge-sensitive variant, ESSIM, are improved for nearly all (SuperRes, HighRes) comparisons relative to (LowRes, HighRes): SSIM improves in $96\%$ of image pairs and ESSIM improves in $98\%$ of image pairs. \\

\begin{figure}[H]
    \centering
    \includegraphics[width=\linewidth]{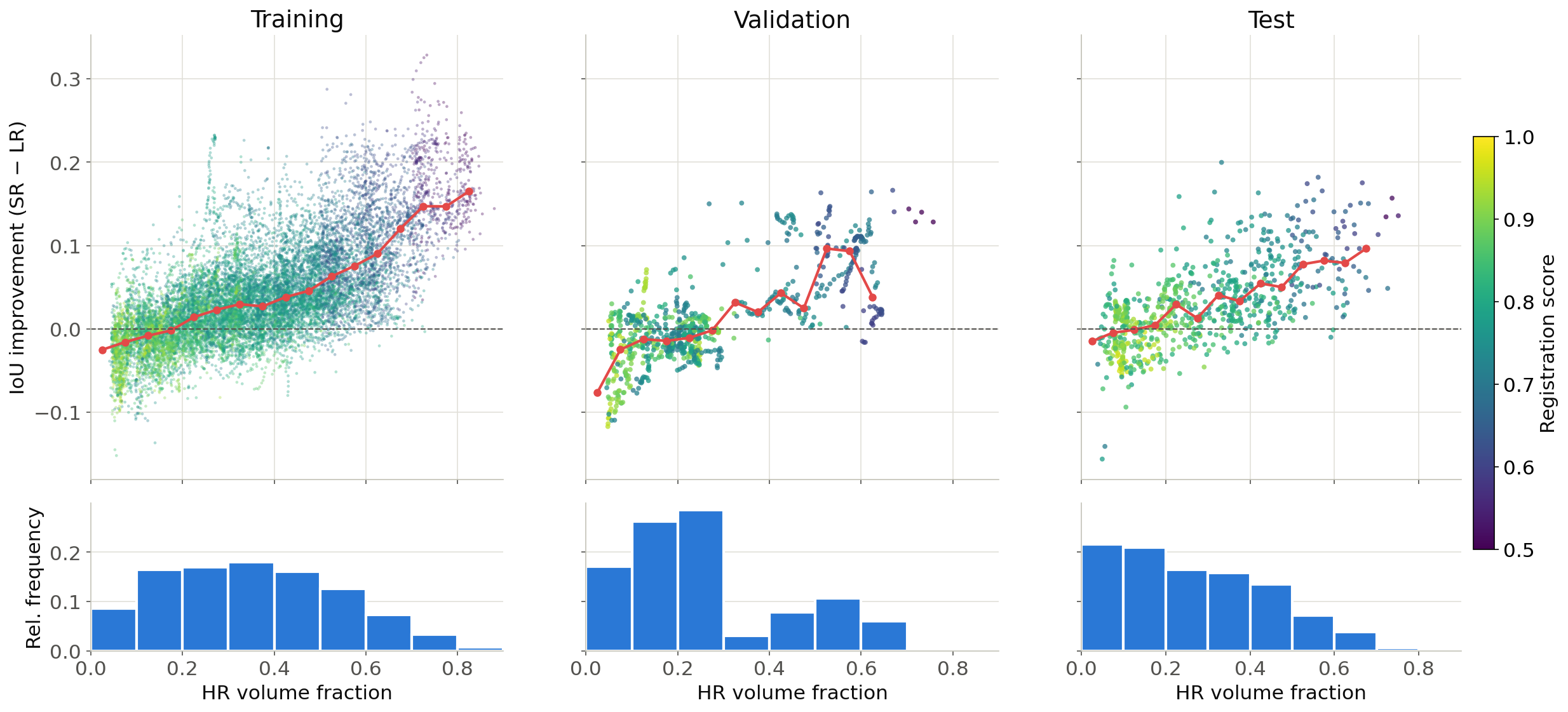}
    \caption{IoU improvement of the super-resolved segmentation over the LowRes (LR) segmentation
    (IoU$_\text{SR}$ $-$ IoU$_\text{LR}$) as a function of HighRes (HR) volume fraction,
    for the training (left, $n = 15476$), validation (middle, $n = 799$) and test patches (right, $n = 799$), using the selected model (epoch 75, threshold of 21). The red line is the median improvement in volume-fraction bins of width 0.05, and the dashed line
    marks no improvement.}
    \label{fig:vf_improvement}
\end{figure}

\figref{fig:metrics_test}b plots the mean Improvement(SR - LR) values across all 799 test-set image pairs as a function of the image-pair registration score. IoU increases for the majority of images; however, for image pairs with higher registration scores, a slight decrease in IoU is observed for SuperRes relative to LowRes, and the same holds true for image pairs with a lower fraction of foreground pixels (i.e., belonging to the silica structure) in the HighRes image (\figref{fig:vf_improvement}), meaning that high registration scores and low image filling fraction are correlated. This behavior is expected because high registration scores indicate strong alignment between LowRes and HighRes, where the corresponding IoU(LowRes, HighRes) is already high. In this regime, it is unlikely that SuperRes will further improve structural agreement beyond the already well-aligned baseline. Conversely, when the registration score is lower, an increase in IoU indicates that SuperRes achieves better morphological agreement with HighRes than the original LowRes images. Thus, IoU is a suitable metric for assessing structural and morphological agreement in both (LowRes, HighRes) and (SuperRes, HighRes) comparisons, but it should not be used alone as a comprehensive measure of overall reconstruction quality. In contrast, SRC, SSIM, and ESSIM on average improved for all registration scores. Because these grayscale-based metrics capture monotonic intensity relationships, local structural similarity, and edge fidelity, their increase indicates that SuperRes more closely matches HighRes in terms of local contrast and sharpness than LowRes. Unlike IoU, these gains are typically larger at higher registration scores, suggesting that the network benefits from better alignment and yields more faithful, sharper reconstructions in well-registered regions. \\

Finally, we characterized the interface sharpness via proxigram-derived interface width and intensity gradient normal to the pore–material interface, computed on paired 2D grayscale images with corresponding binary segmentations from the test set (HighRes, LowRes, SuperRes using the 75‑epoch model), as described in Section~\ref{sec:proxigram}. \figref{fig:metrics_test}c shows mean proxigrams obtained by averaging distance-resolved profiles orthogonal to the interface (isosurface lines) over all 799 image pairs; individual proxigrams are shown in \figref{fig:ind_proxi}. LowRes proxigrams exhibit the characteristic Zernike phase-contrast halo/shade-off: on the material side (x$<$0, higher intensity) a peak close to the interface that relaxes to the interior baseline, and on the pore side (x$>$0, lower intensity) a dip before approaching the pore baseline. In HighRes, owing to the monotonic mass-thickness contrast of HAADF-STEM, halo/shade-off artifacts are absent: the intensity approaches $\sim$0 in pores and remains approximately constant in the material, with no interfacial overshoot. The \mbox{SuperRes} proxigram closely matches HighRes, indicating faithful contrast transfer. A small residual hump on the material side (left of the isosurface) persists, plausibly due to slight residual halo or near-surface intensity variations, potentially enhanced by gallium implantation during FIB preparation. Interface width and slope were defined as in \figref{fig:proxi_25_75} and Section~\ref{sec:proxigram}, and a smaller width and steeper slope indicate sharper edges. In line with the previous reported observations, from LowRes to HighRes and SuperRes, the interface width decreases 
(from 47.93 nm to 32.47 nm and 32.34 nm) and the slope increases (from 0.56 1/nm to 0.72 1/nm and 0.69 1/nm), with SuperRes closely matching HighRes. \\

Overall, the assessments indicate that fine-scale morphological fidelity remains constrained by imperfect cross‑modal alignment and image‑wise (2D) inference, but the proposed super-resolution method consistently delivers substantial gains in grayscale fidelity and interfacial sharpness. 

\begin{figure}[htbp]
\centering

\begin{subfigure}[t]{0.24\textwidth}
\centering
\begin{tikzpicture}
  \node[inner sep=0pt, outer sep=0pt] (img) {\includegraphics[width=\linewidth]{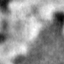}};
  \draw[highlightgreen, line width=1.2pt] (img.south west) rectangle (img.north east);
\end{tikzpicture}
\caption{LowRes input}
\end{subfigure}
\hfill
\begin{subfigure}[t]{0.24\textwidth}
\centering
\begin{tikzpicture}
  \node[inner sep=0pt, outer sep=0pt] (img) {\includegraphics[width=\linewidth]{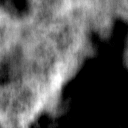}};
  \draw[highlightpink, line width=1.2pt] (img.south west) rectangle (img.north east);
\end{tikzpicture}
\caption{HighRes target}
\end{subfigure}
\hfill
\begin{subfigure}[t]{0.24\textwidth}
\centering
\includegraphics[width=\linewidth]{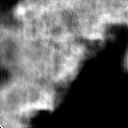}
\caption{SuperRes 10 epochs}
\end{subfigure}
\hfill
\begin{subfigure}[t]{0.24\textwidth}
\centering
\includegraphics[width=\linewidth]{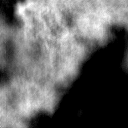}
\caption{SuperRes 40 epochs}
\end{subfigure}

\par\medskip

\begin{subfigure}[t]{0.24\textwidth}
\centering
\includegraphics[width=\linewidth]{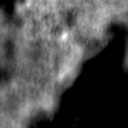}
\caption{SuperRes 60 epochs}
\end{subfigure}
\hfill
\begin{subfigure}[t]{0.24\textwidth}
\centering
\includegraphics[width=\linewidth]{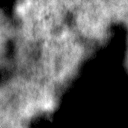}
\caption{SuperRes 80 epochs}
\end{subfigure}
\hfill
\begin{subfigure}[t]{0.24\textwidth}
\centering
\includegraphics[width=\linewidth]{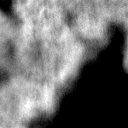}
\caption{SuperRes 100 epochs}
\end{subfigure}
\hfill
\begin{subfigure}[t]{0.24\textwidth}
\centering
\includegraphics[width=\linewidth]{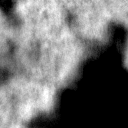}
\caption{SuperRes 120 epochs}
\end{subfigure}

\caption{Test set: Exemplary LowRes, HighRes and SuperRes images for an image pair with lower registration score (0.699) for different number of epochs.}
\label{fig:testlowscore_832}
\end{figure}

\begin{figure}[htbp]
\centering

\begin{subfigure}[t]{0.24\textwidth}
\centering
\begin{tikzpicture}
  \node[inner sep=0pt, outer sep=0pt] (img) {\includegraphics[width=\linewidth]{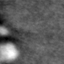}};
  \draw[highlightgreen, line width=1.2pt] (img.south west) rectangle (img.north east);
\end{tikzpicture}
\caption{LowRes input}
\end{subfigure}
\hfill
\begin{subfigure}[t]{0.24\textwidth}
\centering
\begin{tikzpicture}
  \node[inner sep=0pt, outer sep=0pt] (img) {\includegraphics[width=\linewidth]{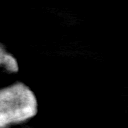}};
  \draw[highlightpink, line width=1.2pt] (img.south west) rectangle (img.north east);
\end{tikzpicture}
\caption{HighRes target}
\end{subfigure}
\hfill
\begin{subfigure}[t]{0.24\textwidth}
\centering
\includegraphics[width=\linewidth]{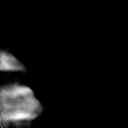}
\caption{SuperRes 10 epochs}
\end{subfigure}
\hfill
\begin{subfigure}[t]{0.24\textwidth}
\centering
\includegraphics[width=\linewidth]{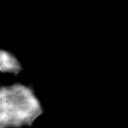}
\caption{SuperRes 40 epochs}
\end{subfigure}

\par\medskip

\begin{subfigure}[t]{0.24\textwidth}
\centering
\includegraphics[width=\linewidth]{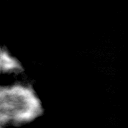}
\caption{SuperRes 60 epochs}
\end{subfigure}
\hfill
\begin{subfigure}[t]{0.24\textwidth}
\centering
\includegraphics[width=\linewidth]{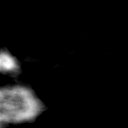}
\caption{SuperRes 80 epochs}
\end{subfigure}
\hfill
\begin{subfigure}[t]{0.24\textwidth}
\centering
\includegraphics[width=\linewidth]{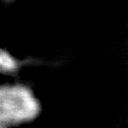}
\caption{SuperRes 100 epochs}
\end{subfigure}
\hfill
\begin{subfigure}[t]{0.24\textwidth}
\centering
\includegraphics[width=\linewidth]{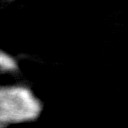}
\caption{SuperRes 120 epochs}
\end{subfigure}

\caption{Test set: Exemplary LowRes, HighRes and SuperRes images for an image pair with high registration score (0.922) for different number of epochs.}
\label{fig:testhighscore_1213}
\end{figure}

\subsubsection{Impact of training epochs on GAN-based super-resolution}

Next, \figref{fig:testlowscore_832} and \figref{fig:testhighscore_1213} illustrate SuperRes outputs from the test set (refer to
\figref{fig:vallowscore_813} for results from the validation set) for representative image pairs across different GAN training epochs (from 10 to 120) and registration scores (lower 0.699 and higher 0.919); the corresponding LowRes inputs and HighRes references are shown for comparison. Varying the number of epochs – and similarly varying the registration score – has little effect on global image characteristics in the SuperRes outputs – air/vacuum regions remain dark, interfaces are sharp, and silica exhibits detailed contrast variations corresponding to its internal mesoporous structure. However, the fine‑scale intensity patterns within the silica phase change noticeably with training duration. This underscores that such sub‑voxel textural details are network‑generated and should not be interpreted as ground truth. Consequently, model checkpoints are selected by validation metrics, and sub‑voxel features are treated qualitatively, with quantitative nanoscale metrics derived from ET. An artificial periodic microstructural pattern appears typically more pronounced at lower epoch counts (\figref{fig:testlowscore_832}c and \figref{fig:testhighscore_1213}d) and diminishing as training proceeds. Such patterns are a known artifact of gradients that pass through strided convolutions and max pooling~\cite{odena2016deconvolution}, as they do here through the pretrained VGG-19 and ResNet-50 networks. They diminish as the generator and discriminator mature. This supports avoiding a small quantity of training epochs and monitoring for periodicity during model selection. As suggested by the low validation IoU in \figref{fig:model_selection}, the 60-epoch SuperRes images (\figref{fig:testlowscore_832}e and \figref{fig:testhighscore_1213}e) show reduced perceptual fidelity: the silica phase appears reduced in intensity relative to the HighRes reference (\figref{fig:testlowscore_832}b and \figref{fig:testhighscore_1213}b). In contrast, the 80-epoch results (\figref{fig:testlowscore_832}f and \figref{fig:testhighscore_1213}f) exhibit a more balanced intensity distribution and more realistic texture. An exception is the top feature in \figref{fig:testhighscore_1213}f, which is spuriously overbright – likely reflecting a Ga-redeposition artifact from sample preparation – and inconsistent with both the LowRes input and HighRes reference. Residual ET–nano-CT misregistration, especially in the training pairs, likely drives this local mismatch, causing the GAN to locally synthesize inconsistent structure or contrast. Increasing training to $\geq 100$ epochs on average accentuates edges and dark-bright transitions, inflating ESSIM and explaining the higher-epoch ranking in Table \ref{tab:Test_Epochs_Top10}. However, comparing the 100- and 120-epoch results in \figref{fig:testlowscore_832}g,h and \figref{fig:testhighscore_1213}g,h side-by-side with the HighRes targets (\figref{fig:testlowscore_832}b and \figref{fig:testhighscore_1213}b) reveals a tendency towards overemphasized contrast and intensity bias: the silica phase appears too bright and its internal texture is compressed (flattened), reducing perceptual fidelity. \\

\begin{table}[ht]
\caption{\label{tab:Test_Epochs_Top10} Test set: Top 10 SuperRes trainings ($\#$ of epochs) in Improvement(SR - LR) regarding metrics IoU, SRC, SSIM and ESSIM (percentage of improved image pairs for the complete test set). Where epoch 75 is not part of the top 10, its metric value is shown for the sake of completeness.}
\centering
\small
\begin{minipage}[t]{0.24\textwidth}
\centering
\begin{tabular}{rr}
\hline
$\#$ epochs & Imp. IoU $[\%]$ \\
\hline
77  & 74.47 \\
102 & 73.09 \\
97  & 73.09 \\
103 & 72.97 \\
75 & 72.84 \\
95 & 72.59 \\
96 & 72.09 \\
27  & 71.34 \\
67 & 71.21 \\
84  & 71.21 \\
\hline
    &       \\   
    &       \\  

\end{tabular}
\end{minipage}
\hfill
\begin{minipage}[t]{0.24\textwidth}
\centering
\begin{tabular}{rr}
\hline
$\#$ epochs & Imp. SRC $[\%]$ \\
\hline
5 & 98.25 \\
14  & 98.25 \\
21 & 98.12 \\
24 & 98.12 \\
65 & 97.87 \\
40 & 97.75 \\
120 & 97.75 \\
39 & 97.75 \\
20 & 97.75 \\
94 & 97.62 \\
$\cdots$ & $\cdots$ \\
75 & 97.00 \\
\hline
\end{tabular}
\end{minipage}
\hfill
\begin{minipage}[t]{0.24\textwidth}
\centering
\begin{tabular}{rr}
\hline
$\#$ epochs & Imp. SSIM $[\%]$ \\
\hline
22  & 98.12 \\
15  & 98.12 \\
26  & 98.00 \\
24  & 97.62 \\
29  & 97.62 \\
18  & 97.50 \\
38  & 97.37 \\
25 & 97.37 \\
19  & 97.37 \\
14  & 97.25 \\
$\cdots$ & $\cdots$ \\
75 & 95.99 \\
\hline
\end{tabular}
\end{minipage}
\hfill
\begin{minipage}[t]{0.24\textwidth}
\centering
\begin{tabular}{rr}
\hline
$\#$ epochs & Imp. ESSIM $[\%]$ \\
\hline
48  & 99.37 \\
59  & 99.12 \\
118  & 99.00 \\
119  & 98.87 \\
102  & 98.87 \\
107  & 98.87 \\
106  & 98.87 \\
109 & 98.87 \\
6  & 98.87 \\
15   & 98.87 \\
$\cdots$ & $\cdots$ \\
75 & 97.62 \\
\hline
\end{tabular}
\end{minipage}
\end{table}

\begin{figure}[htbp]
\centering
\captionsetup[subfigure]{labelformat=empty,justification=centering,font=small,skip=2pt}

% Row 1 (6 columns)
\begin{subfigure}[t]{0.155\textwidth}
\centering
\includegraphics[width=\linewidth]{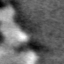}
\caption{LowRes}
\end{subfigure}
\hfill
\begin{subfigure}[t]{0.155\textwidth}
\centering
\includegraphics[width=\linewidth]{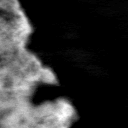}
\caption{HighRes}
\end{subfigure}
\hfill
\begin{subfigure}[t]{0.155\textwidth}
\centering
\includegraphics[width=\linewidth]{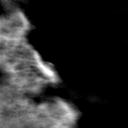}
\caption{SuperRes 77 epochs}
\end{subfigure}
\hfill
\begin{subfigure}[t]{0.155\textwidth}
\centering
\includegraphics[width=\linewidth]{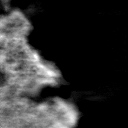}
\caption{SuperRes 102 epochs}
\end{subfigure}
\hfill
\begin{subfigure}[t]{0.155\textwidth}
\centering
\includegraphics[width=\linewidth]{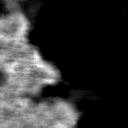}
\caption{SuperRes 97 epochs}
\end{subfigure}
\hfill
\begin{subfigure}[t]{0.155\textwidth}
\centering
\includegraphics[width=\linewidth]{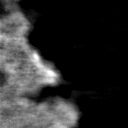}
\caption{SuperRes 103 epochs}
\end{subfigure}

\medskip

% Row 2 (6 columns)
\begin{subfigure}[t]{0.155\textwidth}
\centering
\includegraphics[width=\linewidth]{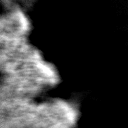}
\caption{SuperRes 75 epochs}
\end{subfigure}
\hfill
\begin{subfigure}[t]{0.155\textwidth}
\centering
\includegraphics[width=\linewidth]{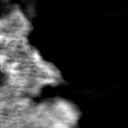}
\caption{SuperRes 95 epochs}
\end{subfigure}
\hfill
\begin{subfigure}[t]{0.155\textwidth}
\centering
\includegraphics[width=\linewidth]{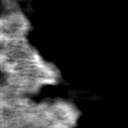}
\caption{SuperRes 96 epochs}
\end{subfigure}
\hfill
\begin{subfigure}[t]{0.155\textwidth}
\centering
\includegraphics[width=\linewidth]{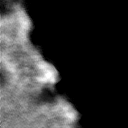}
\caption{SuperRes 27 epochs}
\end{subfigure}
\hfill
\begin{subfigure}[t]{0.155\textwidth}
\centering
\includegraphics[width=\linewidth]{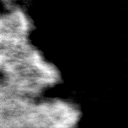}
\caption{SuperRes 67 epochs}
\end{subfigure}
\hfill
\begin{subfigure}[t]{0.155\textwidth}
\centering
\includegraphics[width=\linewidth]{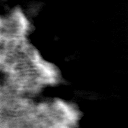}
\caption{SuperRes 84 epochs}
\end{subfigure}

\caption{Test set: Ten best results SuperRes w.r.t. to the metric IoU as listed in Table \ref{tab:Test_Epochs_Top10}. LowRes, HighRes and SuperRes images for an exemplary image pair with intermediate registration 0.835.}
\label{fig:test4021iou_2x6}
\end{figure}

\begin{figure}[htbp]
\centering
\captionsetup[subfigure]{labelformat=empty,justification=centering,font=small,skip=2pt}

% Row 1 (6 columns)
\begin{subfigure}[t]{0.155\textwidth}
\centering
\includegraphics[width=\linewidth]{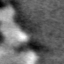}
\caption{LowRes}
\end{subfigure}
\hfill
\begin{subfigure}[t]{0.155\textwidth}
\centering
\includegraphics[width=\linewidth]{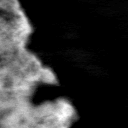}
\caption{HighRes}
\end{subfigure}
\hfill
\begin{subfigure}[t]{0.155\textwidth}
\centering
\includegraphics[width=\linewidth]{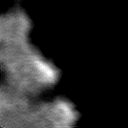}
\caption{SuperRes 5 epochs}
\end{subfigure}
\hfill
\begin{subfigure}[t]{0.155\textwidth}
\centering
\includegraphics[width=\linewidth]{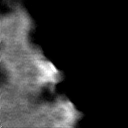}
\caption{SuperRes 14 epochs}
\end{subfigure}
\hfill
\begin{subfigure}[t]{0.155\textwidth}
\centering
\includegraphics[width=\linewidth]{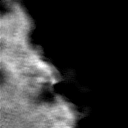}
\caption{SuperRes 21 epochs}
\end{subfigure}
\hfill
\begin{subfigure}[t]{0.155\textwidth}
\centering
\includegraphics[width=\linewidth]{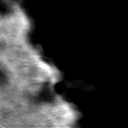}
\caption{SuperRes 24 epochs}
\end{subfigure}

\medskip

% Row 2 (6 columns)
\begin{subfigure}[t]{0.155\textwidth}
\centering
\includegraphics[width=\linewidth]{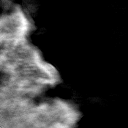}
\caption{SuperRes 65 epochs}
\end{subfigure}
\hfill
\begin{subfigure}[t]{0.155\textwidth}
\centering
\includegraphics[width=\linewidth]{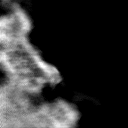}
\caption{SuperRes 40 epochs}
\end{subfigure}
\hfill
\begin{subfigure}[t]{0.155\textwidth}
\centering
\includegraphics[width=\linewidth]{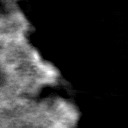}
\caption{SuperRes 120 epochs}
\end{subfigure}
\hfill
\begin{subfigure}[t]{0.155\textwidth}
\centering
\includegraphics[width=\linewidth]{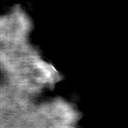}
\caption{SuperRes 39 epochs}
\end{subfigure}
\hfill
\begin{subfigure}[t]{0.155\textwidth}
\centering
\includegraphics[width=\linewidth]{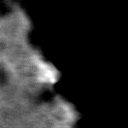}
\caption{SuperRes 20 epochs}
\end{subfigure}
\hfill
\begin{subfigure}[t]{0.155\textwidth}
\centering
\includegraphics[width=\linewidth]{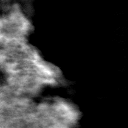}
\caption{SuperRes 94 epochs}
\end{subfigure}

\caption{Test set: Ten best SuperRes results w.r.t. to the metric SRC as listed in Table \ref{tab:Test_Epochs_Top10}. LowRes, HighRes and SuperRes images for an exemplary image pair with intermediate registration score of 0.835.}
\label{fig:test4021spear2x6}
\end{figure}

\begin{figure}[htbp]
\centering
\captionsetup[subfigure]{labelformat=empty,justification=centering,font=small,skip=2pt}

% Row 1 (6 columns)
\begin{subfigure}[t]{0.155\textwidth}
\centering
\includegraphics[width=\linewidth]{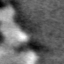}
\caption{LowRes}
\end{subfigure}
\hfill
\begin{subfigure}[t]{0.155\textwidth}
\centering
\includegraphics[width=\linewidth]{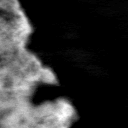}
\caption{HighRes}
\end{subfigure}
\hfill
\begin{subfigure}[t]{0.155\textwidth}
\centering
\includegraphics[width=\linewidth]{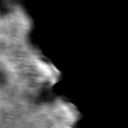}
\caption{SuperRes 22 epochs}
\end{subfigure}
\hfill
\begin{subfigure}[t]{0.155\textwidth}
\centering
\includegraphics[width=\linewidth]{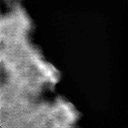}
\caption{SuperRes 15 epochs}
\end{subfigure}
\hfill
\begin{subfigure}[t]{0.155\textwidth}
\centering
\includegraphics[width=\linewidth]{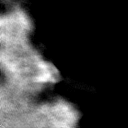}
\caption{SuperRes 26 epochs}
\end{subfigure}
\hfill
\begin{subfigure}[t]{0.155\textwidth}
\centering
\includegraphics[width=\linewidth]{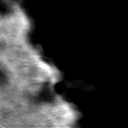}
\caption{SuperRes 24 epochs}
\end{subfigure}

\medskip

% Row 2 (6 columns)
\begin{subfigure}[t]{0.155\textwidth}
\centering
\includegraphics[width=\linewidth]{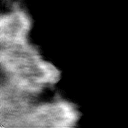}
\caption{SuperRes 29 epochs}
\end{subfigure}
\hfill
\begin{subfigure}[t]{0.155\textwidth}
\centering
\includegraphics[width=\linewidth]{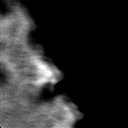}
\caption{SuperRes 18 epochs}
\end{subfigure}
\hfill
\begin{subfigure}[t]{0.155\textwidth}
\centering
\includegraphics[width=\linewidth]{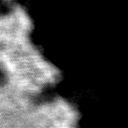}
\caption{SuperRes 38 epochs}
\end{subfigure}
\hfill
\begin{subfigure}[t]{0.155\textwidth}
\centering
\includegraphics[width=\linewidth]{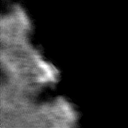}
\caption{SuperRes 25 epochs}
\end{subfigure}
\hfill
\begin{subfigure}[t]{0.155\textwidth}
\centering
\includegraphics[width=\linewidth]{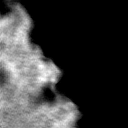}
\caption{SuperRes 19 epochs}
\end{subfigure}
\hfill
\begin{subfigure}[t]{0.155\textwidth}
\centering
\includegraphics[width=\linewidth]{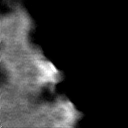}
\caption{SuperRes 14 epochs}
\end{subfigure}

\caption{Test set: Ten best SuperRes results w.r.t. to the metric SSIM as listed in Table \ref{tab:Test_Epochs_Top10}. LowRes, HighRes and SuperRes images for an exemplary image pair with intermediate registration score of 0.835.}
\label{fig:test4021ssim2x6}
\end{figure}

\begin{figure}[htbp]
\centering
\captionsetup[subfigure]{labelformat=empty,justification=centering,font=small,skip=2pt}

% Row 1 (6 columns)
\begin{subfigure}[t]{0.155\textwidth}
\centering
\includegraphics[width=\linewidth]{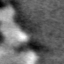}
\caption{LowRes}
\end{subfigure}
\hfill
\begin{subfigure}[t]{0.155\textwidth}
\centering
\includegraphics[width=\linewidth]{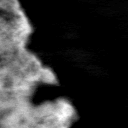}
\caption{HighRes}
\end{subfigure}
\hfill
\begin{subfigure}[t]{0.155\textwidth}
\centering
\includegraphics[width=\linewidth]{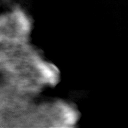}
\caption{SuperRes 48 epochs}
\end{subfigure}
\hfill
\begin{subfigure}[t]{0.155\textwidth}
\centering
\includegraphics[width=\linewidth]{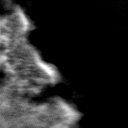}
\caption{SuperRes 59 epochs}
\end{subfigure}
\hfill
\begin{subfigure}[t]{0.155\textwidth}
\centering
\includegraphics[width=\linewidth]{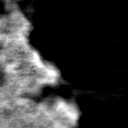}
\caption{SuperRes 118 epochs}
\end{subfigure}
\hfill
\begin{subfigure}[t]{0.155\textwidth}
\centering
\includegraphics[width=\linewidth]{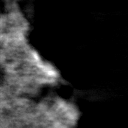}
\caption{SuperRes 119 epochs}
\end{subfigure}

\medskip

% Row 2 (6 columns)
\begin{subfigure}[t]{0.155\textwidth}
\centering
\includegraphics[width=\linewidth]{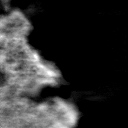}
\caption{SuperRes 102 epochs}
\end{subfigure}
\hfill
\begin{subfigure}[t]{0.155\textwidth}
\centering
\includegraphics[width=\linewidth]{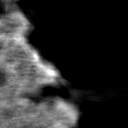}
\caption{SuperRes 107 epochs}
\end{subfigure}
\hfill
\begin{subfigure}[t]{0.155\textwidth}
\centering
\includegraphics[width=\linewidth]{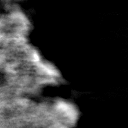}
\caption{SuperRes 106 epochs}
\end{subfigure}
\hfill
\begin{subfigure}[t]{0.155\textwidth}
\centering
\includegraphics[width=\linewidth]{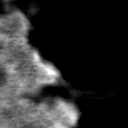}
\caption{SuperRes 109 epochs}
\end{subfigure}
\hfill
\begin{subfigure}[t]{0.155\textwidth}
\centering
\includegraphics[width=\linewidth]{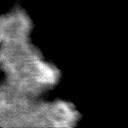}
\caption{SuperRes 6 epochs}
\end{subfigure}
\hfill
\begin{subfigure}[t]{0.155\textwidth}
\centering
\includegraphics[width=\linewidth]{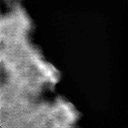}
\caption{SuperRes 15 epochs}
\end{subfigure}

\caption{Test set: Ten best SuperRes results w.r.t. to the metric ESSIM as listed in Table \ref{tab:Test_Epochs_Top10}. LowRes, HighRes and SuperRes images for an exemplary image pair with intermediate registration score of 0.835.}
\label{fig:test4021essim2x6}
\end{figure}

Table \ref{tab:Test_Epochs_Top10} summarizes the top-10 SuperRes epoch configurations for the test set with respect to IoU, SRC, SSIM, and ESSIM. For an exemplary sample of the test set with an intermediate registration score of 0.835, the corresponding LowRes, HighRes, and SuperRes images are shown in \figref{fig:test4021iou_2x6} (top-10 IoU), \figref{fig:test4021spear2x6} (top-10 SRC), \figref{fig:test4021ssim2x6} (top-10 SSIM), and \figref{fig:test4021essim2x6} (top-10 ESSIM). Consistent with earlier observations, the test set’s top-10 results show that varying training epochs has little effect on global appearance in SuperRes outputs, but also fine-scale intensity patterns within silica change noticeably with training. Periodic microstructural artifacts are also evident – typically stronger at lower epochs and diminishing with further training – so high metric scores do not preclude residual periodicity (see sub-40-epoch results in \figref{fig:test4021iou_2x6} and \figref{fig:test4021essim2x6}). The latter is particularly clear for SRC and SSIM: although lower-epoch checkpoints yield the largest gains, visual inspection reveals periodic artifacts in all outputs up to $\sim$40 epochs (\figref{fig:test4021spear2x6}, \figref{fig:test4021ssim2x6}). Given the limited dynamic range – SRC 74.09-98.12$\%$ (only 4/120 below 90$\%$) and SSIM 93.24-98.12$\%$ – and generally high values, these grayscale metrics alone are insufficient to judge output quality. By contrast, the test IoU improvement shows a much wider spread (39.80–74.47$\%$), which motivated IoU as a model-selection criterion. Checkpoints strong in validation IoU (about 65-100 epochs; \figref{fig:model_selection}) also perform well on test IoU improvement (Table \ref{tab:Test_Epochs_Top10}). As noted, training to $\geq 100$ epochs tends to accentuate edges and dark-bright transitions, which inflates ESSIM and explains the high‑epoch ranking (Table \ref{tab:Test_Epochs_Top10}); however, ESSIM improvements are uniformly high with little spread (95.87–99.37$\%$). Overall, there is a trade‑off: too many epochs can boost ESSIM at the expense of realism, while too few epochs can result in underfitting and periodic artifacts. The optimal epoch range balances metric gains with perceptual fidelity. \\

\subsubsection{Super-resolution on a larger nano-CT image}

\begin{figure}[h!]
\centering
\captionsetup[subfigure]{labelformat=empty,justification=centering,font=small}

\begin{subfigure}[t]{0.48\textwidth}
\centering
\includegraphics[width=\linewidth]{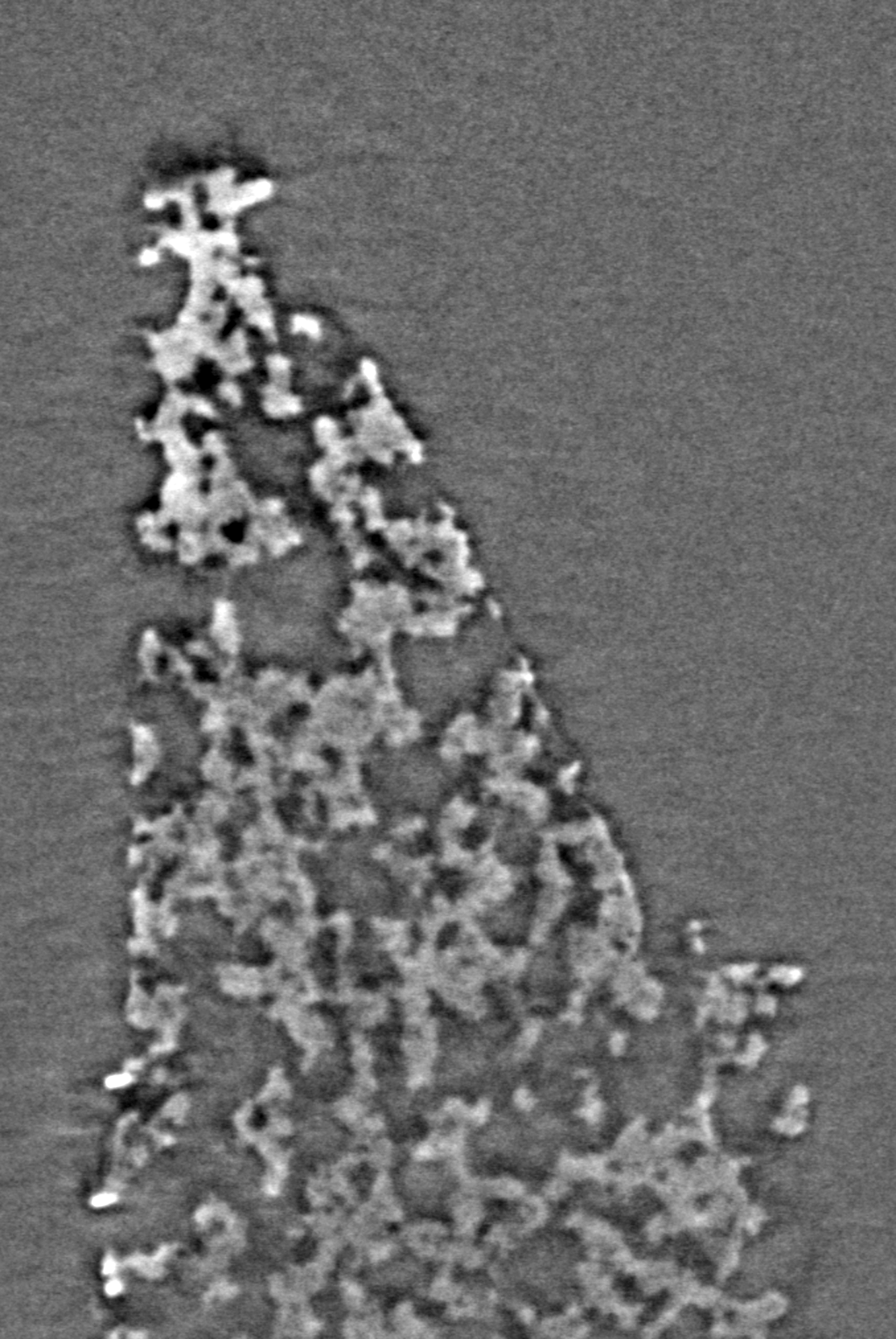}
\caption{LowRes input (678 x 1013 pixels; FOV 10.91 µm x 16.30 µm)}
\end{subfigure}
\hfill
\begin{subfigure}[t]{0.48\textwidth}
\centering
\includegraphics[width=\linewidth]{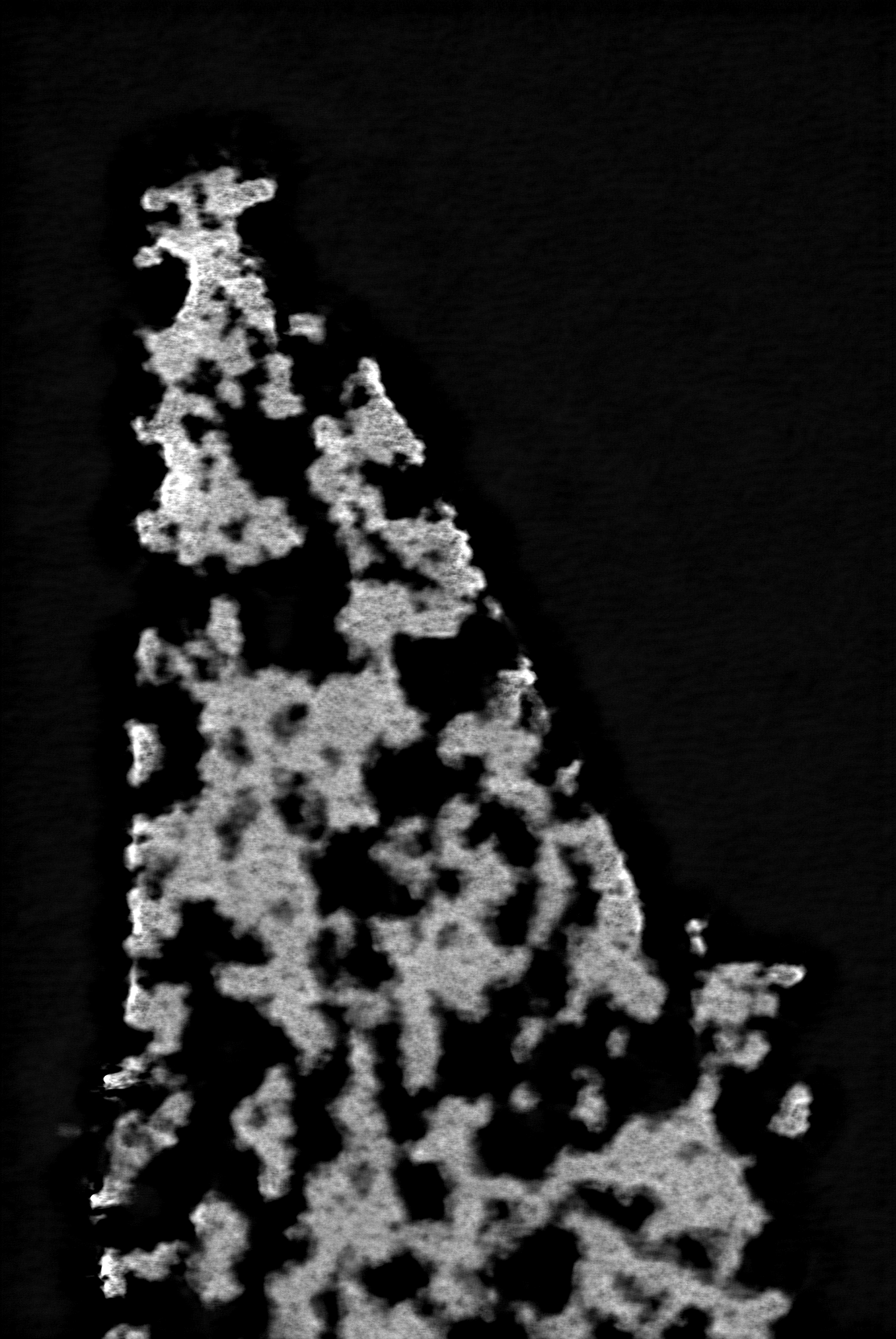}
\caption{SuperRes output (1356 x 2026 pixels)}
\end{subfigure}

\caption{
Applicability of ESRGAN-DP to a larger LowRes nano-CT image: The 75-epoch GAN model is applied at inference to larger ROI without a corresponding HighRes ET target; the SuperRes output (right) is shown alongside its LowRes input (left) for qualitative assessment. Note that only the upper $\sim$1/3 of this ROI was originally covered by the 360°-ET acquisition; the remainder lacks HighRes ground truth.
}
\label{fig:Larger_SuperRes}
\end{figure}

Finally, we tested the applicability of our super-resolution nano-CT approach to larger LowRes nano-CT images. As shown in \figref{fig:Larger_SuperRes}, the above-described trained GAN is applied at inference to larger fields of view without a HighRes ET target; the SuperRes output (right) is displayed alongside its LowRes input (left) for qualitative assessment. Here, we upscale from 678 x 1013 (LowRes) to 1356 x 2026 (SuperRes), instead of the 64 × 64 to 128 × 128 patches used before (x2 super-resolution in both cases). Using the 75-epoch checkpoint, the network produced perceptually convincing SuperRes outputs across the larger ROI, including ET-inaccessible thicker regions with altered Zernike phase contrast relative to the training domain. In these thicker areas, image quality is only slightly reduced, with occasional residual periodic contrast artifacts (see \figref{fig:Larger_SuperRes}, bottom of the right panel). This indicates robust generalization to larger ROIs despite domain shifts, though fine-tuning for thick-region contrast could further improve fidelity.

\FloatBarrier
\section{Conclusion}

We addressed the fundamental field-of-view–resolution trade-off in scale-bridging nanotomography by correlating congruent ET and nano-CT reconstructions to improve nano-CT segmentation and grayscale fidelity. We introduced two ET-informed nano-CT (ETiCT) workflows for Zernike phase‑contrast nano-CT. First, ET-guided segmentation replaces halo-prone thresholding with a supervised cross-modal classifier trained on co-registered ET, yielding smaller, more realistic pores and a narrower pore size distribution consistent with ET. Second, an ET-informed super-resolution method enhances grayscale fidelity and edge sharpness while preserving global morphology; outputs adopt ET-like contrast (darker background, brighter silica), suppress halos, clean interfaces, and exhibit finer silica textures. While this improves overall perceptual image quality, the sub-voxel textures are network-generated priors rather than verified ground truth and should be interpreted qualitatively, not used for quantitative nanoscale pore metrics. \\

Several practical considerations emerged. First, sample preparation should avoid techniques that risk introducing imaging artifacts – most notably gallium redeposition during Ga+ FIB milling – which can alter local contrast and bias segmentation (see STEM energy-dispersive X-ray spectroscopy (EDXS) map in \figref{fig:supp_Ga-Enrichment}). If FIB is unavoidable, mitigation options include alternative ion species (e.g., Xe+ plasma FIB), protective coatings, and a low-kV final clean/polish to limit redeposition and ion implantation. \\

Second, accurate 3D registration of ET and nano‑CT is crucial yet remains challenged by differences in imaging geometry, contrast mechanisms, and residual alignment errors. Incorporating robust fiducials, refined calibration, and, where appropriate, deformable registration can further reduce mismatch and improve cross‑modal learning and validation. \\

Third, as shown in \figref{fig:Larger_SuperRes}, the trained GAN yields plausible SuperRes results even in thicker regions of interest without HighRes ET ground truth. However, besides Ga-induced contrast variations, the spatially varying, non-linear Zernike phase-contrast transfer make contrast thickness-dependent; models trained on thinner regions thus show reduced fidelity and more periodic artifacts in thicker areas. Future work will train on thickness-diverse data and develop scalable phase-contrast correction/retrieval to normalize contrast across thickness. \\
 
These measures are expected to stabilize contrast, improve segmentation robustness, and enhance the reproducibility of quantitative metrics. In this work, both workflows were demonstrated only for ET and HR nano‑CT; the shared specimen geometry readily extends to LFOV nano-CT and, prospectively, to nano-CT-informed micro-CT. Moreover, for higher‑Z materials, ETiCT has the potential to be adapted to absorption‑contrast nano‑CT. Future directions include advancing from slice-wise to fully 3D super-resolution to exploit volumetric context and through‑plane consistency, and developing physics‑informed phase‑contrast models and learning‑based corrections to accommodate thicker specimens and larger fields of view without sacrificing quantitative accuracy. \\

Overall, the presented ETiCT approaches constitute a practical and reproducible path to quantitative, multiscale 3D analysis. By combining optimized sample preparation, rigorous cross-modal registration, and supervised segmentation, ETiCT yields deeper insight into microstructural organization and
transport-relevant descriptors in stationary phase materials, catalysts,  and related porous architectures, informing the
design and optimization of functional hierarchical materials.
\section{Methods Section}

\subsection{Silica sample}
\begin{figure} [h!]
\centering
  \includegraphics[width=12cm]{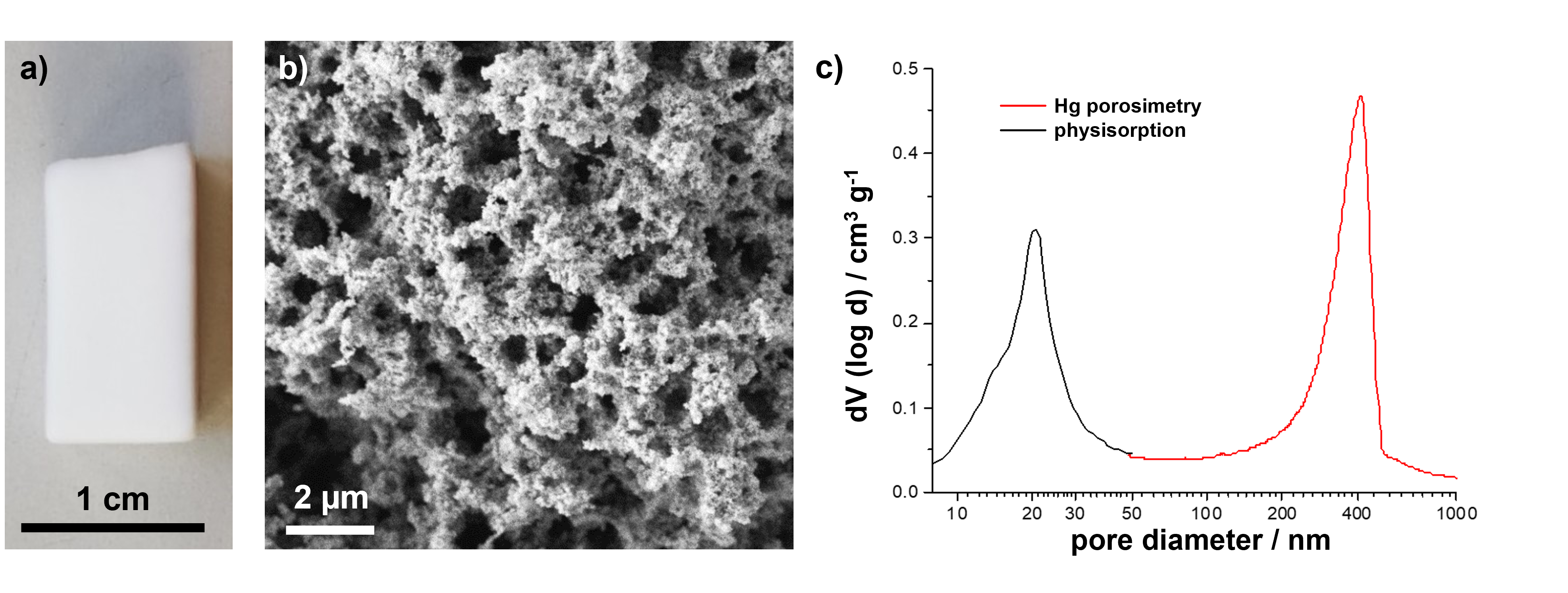}
  \caption{Representation of a meso- and macroporous silica monolith, together with its pore size distribution as determined by nitrogen physisorption and mercury intrusion porosimetry. The photograph in (a) depicts the macroscopic morphology of the monolith sample, while panel (b) shows its microscopic structure obtained by scanning electron microscopy. The corresponding pore size distribution is presented in panel (c), where the mesopore distribution derived from physisorption measurements, with a peak around 20 nm, is indicated by a black curve, and the macropore distribution obtained from mercury porosimetry, with its peak around 400 nm, is represented by a red curve.
 }
  \label{fig:supp_Mono_Materials}
\end{figure}

The basis of this methodological approach is a porous silica monolith (PSM), which was selected because the size of the meso- 
and macropores can be precisely controlled during the synthesis process. In this study, a monolith with a mesopore size of 20 nm and a macropore size of 400 nm was synthesized (see \figref{fig:supp_Mono_Materials}b).\\  

The synthesis was carried out using polymerization-induced phase separation \cite{smaatt2003versatile,smatt2006}. First, a diluted nitric acid solution was prepared by mixing 0.97 g HNO$_{3}$ ($65 \%$, VWR) with 10.26 g of purified water (Purelab Flex 2, Elga Veolia). In this solution, 1.08 g of polyethylene glycol (PEG, 35,000 g·mol$^{-1}$, Sigma-Aldrich) was completely dissolved. Subsequently, 8.32 g of tetraethyl orthosilicate (TEOS, $\geq 99 \%$, VWR) was added under constant stirring (500 rpm) until the solution became clear. The mixture was then poured into a mold and kept at 313.15 K for 3 days to for phase separation, gelation, and aging to form the macropore network.\\  
After this process, the wet monolith was removed from the mold and rinsed with deionized water. To remove unwanted residues and incorporate the desired mesopores \cite{sultan2025}, the PSM was immersed in a 1M NH$_{4}$OH solution at 363.15 K for 9 hours and neutralized using a 0.1 M HNO$_{3}$ solution and washed with ethanol. The PSM was subsequently dried for 1 day at 333.15 K and then calcined at 823.15 K for 6 hours, with the temperature increased at a rate of 1 K/min (see \figref{fig:supp_Mono_Materials}a).\\
To characterize the pore structure, mesopores were analyzed using nitrogen 77 K physisorption (Quadrasorb, Quantachrome Instruments) with measured isotherm relative pressure range p/p$_{0}$ $\approx$ from 10$^{-2}$ to 1. A non-local density functional theory (NLDFT) kernel designed for adsorption in cylindrical silica pores was employed to the obtain a mesopore size distribution (PSD) from the desorption branch. The macropore size distribution was determined via mercury porosimetry using the PASCAL system (Thermo Fisher Scientific). The measurements were performed in a pressure range of 0.1 to 400 MPa. The size values of the pores were calculated using the Washburn equation \cite{washburn1921dynamics,y1998new}, assuming a contact angle of 140° (see \figref{fig:supp_Mono_Materials}c).

\subsection{FIB preparation}

\begin{figure}[h]
    \centering
    \includegraphics[width=16cm]{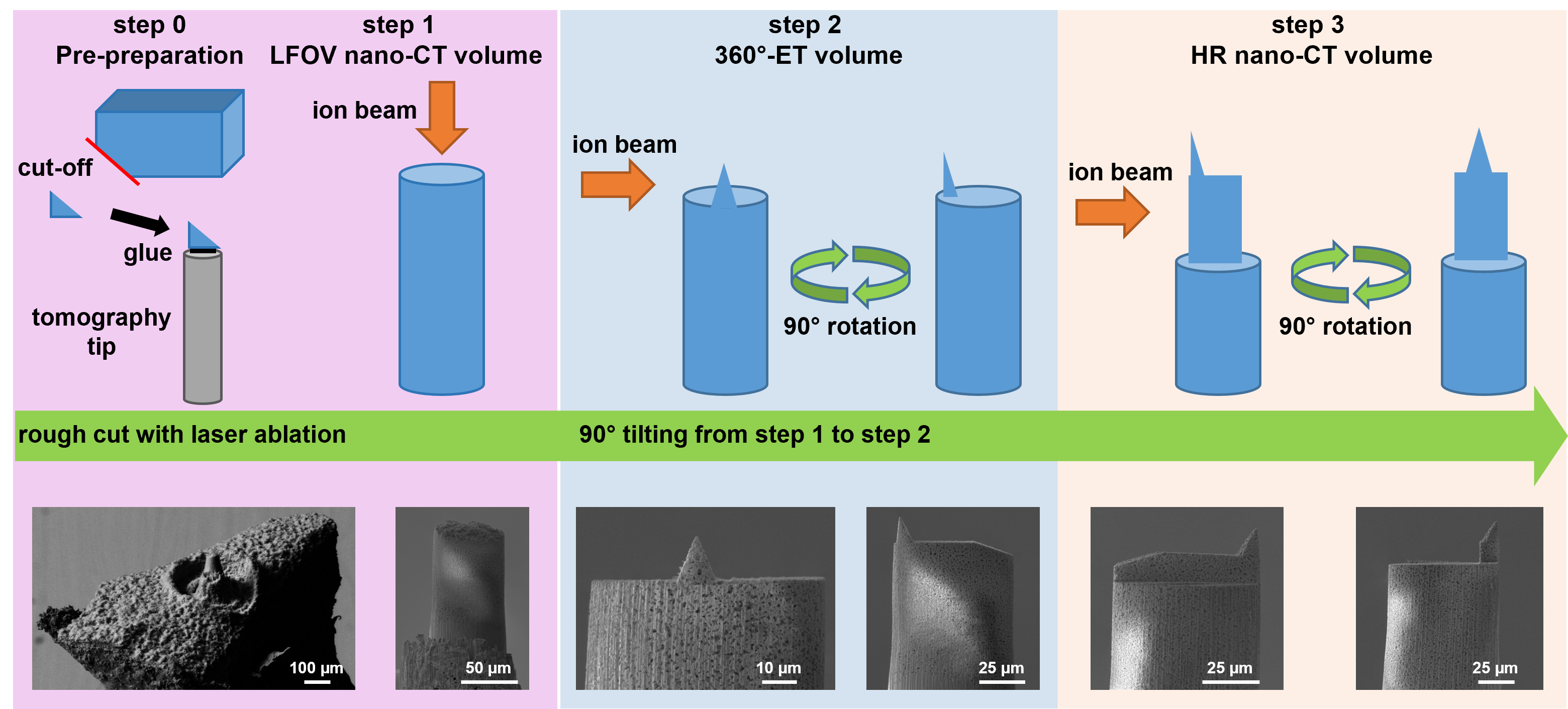}
    \caption{Schematic of the ETiCT sample-preparation workflow. Step 0: A razor-cut fragment of the porous silica monolith is mounted on a tomography tip and coarsely pre-shaped into a pillar by laser ablation. Step 1: Using a Ga+ FIB, excess material is milled top-down along the pillar axis to form a cylindrical pillar with a diameter matched to the LFOV nano-CT field of view. The specimen is then rotated by 90° to enable lateral milling. Step 2: A pyramidal, 360°-ET-compatible volume is milled from two orthogonal sides. Step 3: The structure is extended along the pillar axis to provide sufficient volume for HR nano‑CT.
    }
    \label{fig:supp_prep}
\end{figure}

The sample preparation routine to obtain the tailored tomography sample (see \figref{fig:ETiCT_Principle}) is illustrated in \figref{fig:supp_prep}. At first, a piece of approximatley 0.5 mm along each of the three spatial dimensions was cut from the porous silica monolith  using a razor blade. This piece was then glued with an under UV-light hardening glue (LOCTITE® 4305) to an electron tomography compatible tip made of a copper alloy and subsequently trimmed to a diameter of approximately 100 µm using the laser ablation system microPREP PRO from 3D-Micromac AG (Germany). The tip was mounted in a vertical holder and transferred to an FEI Helios NanoLab 660 DualBeam FIB-SEM. Using a 30 kV Ga+ ion beam at 21 pA, the pillar was milled top-down to a diameter of ~60 µm (kept $<$ 65 µm to fit the LFOV nano-CT field of view), followed by a final low-current polish at 2.5 pA. Subsequently, the tip was mounted horizontally on a custom-modified EM-Tec PS15C pin-stub holder (Micro to Nano, Netherlands) that permits 90° rotation about the specimen’s longitudinal axis. Using a 30 kV, 2.5 pA Ga+ beam, a pyramid was milled from opposing sides for 360°-ET, targeting a base edge length of 10-12 µm. To provide sufficient volume for HR nano-CT, the pyramid base was then extended by 10-12 µm along z, followed by a final low-current polish at 0.79 pA. \\

\begin{figure} [h!]
\centering
  \includegraphics[width=12cm]{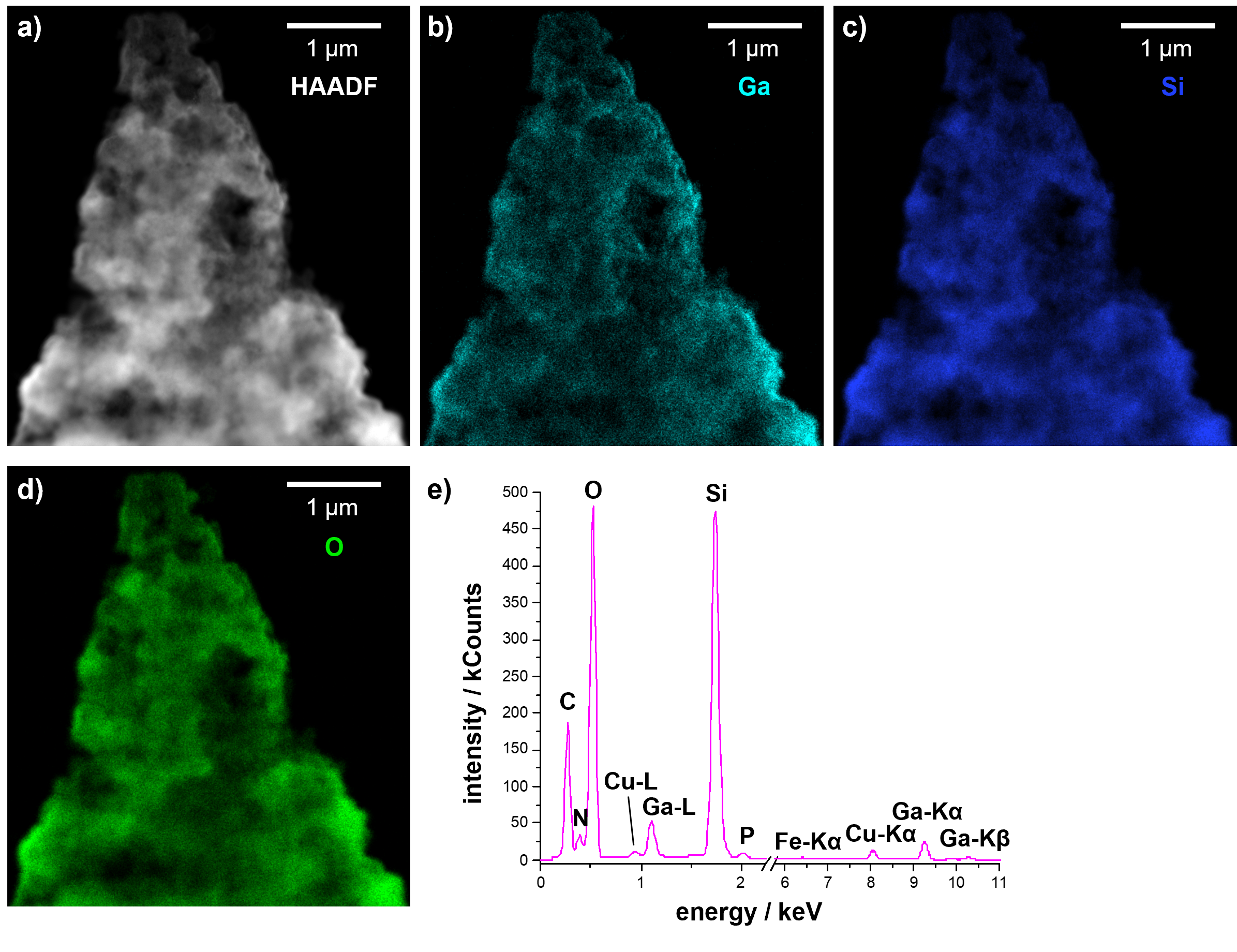}
  \caption{(b–d) STEM‑EDXS net‑signal maps of Ga, Si, and O taken at the sample tip shown in   \figref{fig:Proj_slices}. Ga is enriched at the specimen periphery due to FIB preparation (Ga implantation and redeposition), which largely accounts for the elevated HAADF‑STEM contrast in (a). On average, in that measured region, 3 at.$\%$ Ga are detected with a local composition of more than 5 at.$\%$ Ga. (e) Spectrum integrated over the entire STEM‑EDXS map; extraneous peaks of C, N, Cu, and Fe arise from FIB‑related contamination and stray/scattered radiation from the microscope setup.}
  \label{fig:supp_Ga-Enrichment}
\end{figure}

The FIB preparation came along with Ga implantation and redeposition on the porous silica network (2-5 at.$\%$, see \figref{fig:supp_Ga-Enrichment}), especially onto the pore-silica interface, which resulted in an enhanced HAADF-STEM signal in the pore-surface regions compared to the bulk silica network.

\subsection{Nano-CT}
X-ray nanotomography (nano-CT) was performed on a lab-based Zeiss Xradia 810 Ultra operated in Zernike phase-contrast mode with a rotating chromium anode at 5.4 keV. The instrument provides two magnification modes to balance field of view and spatial resolution. The large-field-of-view (LFOV) mode provides a field of view of 65 µm x 65 µm and achieves a nominal spatial resolution of 150 nm. Moreover, the high-resolution (HR) mode enables imaging with a nominal resolution of 50 nm, covering a smaller field of view of 16 µm x 16 µm. Contrast on weakly absorbing silica arose predominantly from Zernike phase contrast, where a phase ring converts phase gradients at interfaces into intensity, enhancing edges and fine boundaries. This non-linear, spatially variant transfer introduces halo and shade-off artifacts that can bias intensity-based image interpretation and segmentation \cite{Vartiainen2014,Yang2014}. Tilt-series acquisition parameters are listed in Table \ref{tab:ET-CT-parameter}. 

\begin{table}[h!]
\caption{\label{tab:ET-CT-parameter} Electron tomography and nano-CT tilt-series acquisition parameters, and resolution in the 3D reconstructions determined by Fourier shell correlation (FSC) (see also \figref{fig:supp_FSC.png}).}
\centering
\begin{tabular}[htbp]{@{}llllllll@{}} %{|c c c c c c c|}

 \hline
 Imaging modality & Frames & Pixel & Frame & Field of view & Frame & FSC resolution\\ [0.5ex] 

   & & size [nm] & size [Pixel] & [µm x µm] & time [s] & [nm] \\ 
 \hline
  &  & & & & & one-bit &  half-bit \\ 
 \hline
 360°-ET & 360 & 2.40 & 2048 x 2048 & 4.92 x 4.92 & 5.96 & 9.1 & 6.7 \\ 
 \hline
 HR nano-CT & 801 & 16.09 & 1024 x 1024 & 16.48 x 16.48 & 225 & 72.4 & 62.8 \\ 
 \hline
 LFOV nano-CT & 801 & 63.89 & 1024 x 1024 & 65.42 x 65.42 & 60 & 146.9 & 127.8 \\  
 \hline
\end{tabular}
\end{table}

\subsection{360° electron tomography}

360° electron tomography (ET) was performed on a double aberration-corrected FEI Titan Themis$^{3}$ 60-300 operated at 300 kV in high-angle annular dark-field (HAADF) scanning transmission electron microscopy (STEM) mode (collection angle range 61-200 mrad), with the specimen mounted on a Fischione Model 2050 on-axis rotation tomography holder. Two successive tilt series (each spanning 100° with 0.5° increments) were acquired using Thermo Fisher Scientific STEM Tomography software (v4.19), with a manual 90° rotation of the specimen between series. The two partial series were merged into one complete tilt series with an effective 180° tilt range using Inspect3D 4.5 (Thermo Fisher Scientific). Each HAADF-STEM image was taken with a frame size of 2048 px x 2048 px and a pixel size of 2.40 nm resulting in a field of view of 4.92 µm x 4.92 µm, a STEM semi-convergence angle of 0.6 mrad, a dwell time of 1.0 µs and a frame time of 5.96 s. The tilt-series acquisition parameters are listed in Table \ref{tab:ET-CT-parameter}. 

\subsection{Energy-dispersive X-ray spectroscopy}

Energy-dispersive X-ray spectroscopy (EDXS) maps in STEM mode were collected using a double aberration-corrected FEI Titan Themis$^{3}$ 60-300 operated at 300 kV. The STEM semi-convergence angle was 15.7 mrad, the dwell time 50 µs over 250 frames with 539 x 494 pixels each, and the probe current around 100 pA. A camera length of 91 mm was used in combination with a Super-X G2 EDXS detector. For quantification, the background was removed and a multipolynomial background correction was applied to fit each elemental peak. Data acquisition and analysis were performed using the Velox software (version 3.0.0.815; Thermo Fisher Scientific).

\subsection{3D data processing and analysis}

\subsubsection{Tomographic reconstruction}

\begin{figure} [h!]
\centering
  \includegraphics[width=16cm]{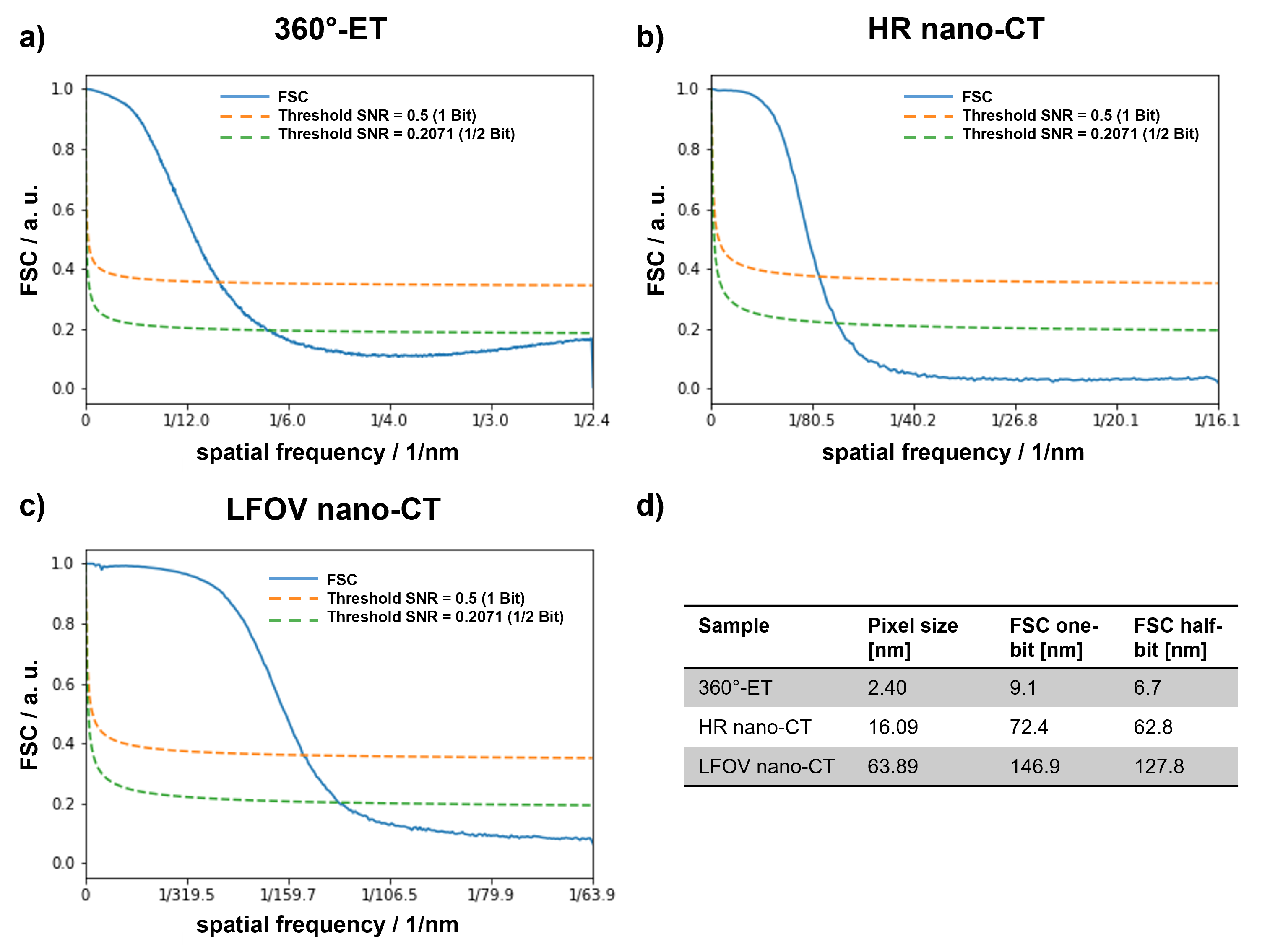}
  \caption{Fourier Shell Correlation (FSC) of the (a) 360°-ET (HighRes), (b) HR nano-CT (LowRes), and (c) LFOV nano-CT datasets. (d) Table of the corresponding pixel sizes and FSC resolution values according to the one-bit and half-bit criterion as indicated in (a)-(c) by green and orange dashed lines.
 }
  \label{fig:supp_FSC.png}
\end{figure}

For accurate 3D reconstruction, the nano‑CT datasets were aligned with the scale invariant feature transform (SIFT) plugin in ImageJ \cite{schindelin2012fiji,lowe2004distinctive}. The 360°-ET tilt series was aligned in MATLAB using the ToReAl implementation based on center-of-mass projection alignment. ET projections were then flat-field corrected by division with the averaged detector response recorded before each experiment and dark-current corrected by subtracting the detector signal from both flat and projection images. Volumes were reconstructed with the simultaneous iterative reconstruction technique (SIRT; 100 iterations) using the ASTRA Toolbox in Python \cite{van2016fast,van2015astra}. For both nano-CT and ET 3D reconstructions, the spatial resolution was evaluated using the Fourier shell correlation (FSC)~\cite{vanheel2005} using a Python implementation. Results are shown in \figref{fig:supp_FSC.png} and listed in Table \ref{tab:ET-CT-parameter}. \\

For the super-resolution approach, volumetric nano-CT and ET images (i.e., 3D reconstructions) are represented by a function $I\colon\Omega\to\mathbb{R}$, where $\Omega=\{1,\ldots,H\}\times\{1,\ldots,W\}\times\{1,\ldots,D\}$ and $H,W,D\in\mathbb{N}$ denote the numbers of voxels along each of the three spatial axes. Each voxel $x\in\Omega$ corresponds to a volumetric region of the specimen, and $I(x)$ denotes its reconstructed intensity. The voxel size specifies the physical distance between the regions corresponding to adjacent voxels. In this study, the voxel size was selected by the chosen imaging modality. The HR nano-CT data exhibits a 16.09 nm voxel size, which satisfies the Nyquist-Shannon sampling theorem \cite{shannon1949communication} given the 3D FSC resolutions of 72.4 nm (one-bit) and 62.8 nm (half-bit), i.e., about 4-5 samples per resolution element. Likewise, ET uses a 2.40 nm voxel size, meeting Nyquist for FSC resolutions of 9.1 nm (one-bit) and 6.7 nm (half-bit), about 3-4 samples per resolution element.

\subsubsection{Segmentation}
\label{sec:segmentation}

Segmentation of the HR nano-CT volumes was performed in arivis Vision4D (v4.1.1) using a random forest classifier with a compact, controlled parameterization to optimize performance and ensure reproducibility across datasets. To minimize human operator bias, except for manually labeling regions of material and pore in a few training slices, we restricted the exposed hyperparameters to a small set with clear, physically interpretable roles. Feature extraction follows ilastik’s feature families~\cite{Sommer2011}, using the \textit{Electron Microscopy – Large Structures} preset (Gaussian-based intensity, edge, and texture operators evaluated across multiple spatial scales). After classification, binary pore/material masks are generated from pixel-wise class-probability maps (either pore or material) using two post-processing parameters: (i) a smoothing scale \textit{sigma} that defines the extent of Gaussian smoothing applied to the probability maps, and (ii) a probability threshold for foreground (material) assignment. Higher \textit{sigma} imposes stronger spatial regularization, suppressing high-frequency noise and favoring coarser structures at the expense of boundary sharpness; lower \textit{sigma} preserves fine morphological details. Raising the probability threshold yields a more conservative material mask (more pore/background; fewer/smaller material objects), whereas lowering it includes lower-confidence boundary voxels (less pore; more material). \\

We trained separate random forest models for ET, uninformed HR nano-CT, and ET-informed HR nano-CT segmentation pipelines. Owing to differing contrast statistics and training annotations, the optimal \textit{sigma} and probability-threshold values differ across these models, as summarized in Table \ref{tab:arivis_features}. The uninformed model was trained exclusively on nano-CT annotations, whereas the informed model used manually adapted labels derived from co-registered ET to account for Zernike phase-contrast shade-off and halo artifacts. For each training regime, we fixed a single global \textit{sigma} and probability threshold based on visual validation performance, yielding consistent, modality-appropriate segmentations with minimal user intervention and high repeatability.

\begin{table}[h]
\caption{Selected arivis Vision4D segmentation parameters for the ET-informed nano-CT segmentation workflow showcased in section \ref{sub:ETiCT_seg}.}
\centering
\begin{tabular}{l c c}
\hline
 Dataset & Smoothing [sigma] & Threshold [\%] \\
\hline
360°-ET & 1 & 69 \\
HR nano-CT -- uninformed & 1.5 & 16 \\
HR nano-CT -- ET-informed & 1 & 21 \\
\hline
\end{tabular}
\label{tab:arivis_features}
\end{table}

\subsubsection{Piece-wise volume registration}
\label{sec:met-registration}

The super-resolution workflow described in Section~\ref{sec:met-superres} requires pairs of nano-CT and ET images corresponding to the same region of the specimen. To obtain such pairs, 
the ET image is registered within the nano-CT image, i.e., the translations and rotations that bring the two images into correspondence, are determined. 
For this purpose, we use an adaptation of the registration algorithm described in~\cite{Furat2018,Kirstein2026}, which determines optimal translations and rotations by maximizing a measure of similarity between the binarized images, obtained using the ET-informed segmentation method as described in Section~\ref{sec:segmentation}. 
For our implementation, the measure of similarity is the normalized cross-correlation provided by OpenCV \cite{opencv_release}, which takes values between $-1$ and $1$, where the latter indicates perfect agreement.  The maximum correlation found for a pair of images is referred to as its registration score.

The registration proceeds in two steps. First, initial translations and rotations are obtained by applying the maximization scheme described above to a large region that is contained in both images. More precisely, the ET segmentation is downsampled to the voxel size of the nano-CT image, and the rotation and translation of the nano-CT image that maximize the correlation of the corresponding segmentations are determined. Second, these initial translations and rotations are refined locally, since a single rigid transformation does not align the two images equally well in all regions.
More precisely, the ET image is divided into small two-dimensional regions, referred to as patches, and the maximization scheme is applied to each patch separately, such that each patch receives its own correction of translation and rotation. Small patches are registered since ET and nano-CT images can show systematic discrepancies in geometry, scale, and local morphology. Contributing factors include: (i) fundamentally different scattering and contrast-formation mechanisms; (ii) non-linear, modality-specific contrast transfer (e.g., multiple scattering in ET; Zernike phase contrast in nano-CT); (iii) slight anisotropic distortions from hollow-cone illumination in the X-ray microscope; (iv) residual errors in tilt-series alignment and instrument calibration; (v) and partial-volume effects due to the coarser voxel size in nano-CT relative to ET. These effects complicate cross-modal volume registration and typically lower quantitative registration metrics.

Since the first step already brings the two images into approximate correspondence, the corrections in the second step are restricted to translations of at most 12 nano-CT voxels along each coordinate axis and rotations of at most $2^\circ$ about each axis. To this end, for each ET patch, a cutout of the nano-CT image around the position determined in the first step is rotated, and the planar section of the rotated cutout that maximizes the correlation with the ET patch is extracted as the corresponding nano-CT patch.

\begin{figure}[H]
\centering
\captionsetup[subfigure]{justification=centering,font=small,skip=2pt}

% Row 1 (centered pair)
\makebox[\textwidth][c]{%
  \begin{subfigure}[t]{0.35\textwidth}
  \centering
  \includegraphics[width=\linewidth]{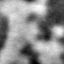}
  \caption{LowRes (score = 0.624)}
  \end{subfigure}
  \hspace{1em}
  \begin{subfigure}[t]{0.35\textwidth}
  \centering
  \includegraphics[width=\linewidth]{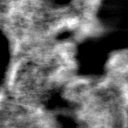}
  \caption{HighRes (score = 0.624)}
  \end{subfigure}
}

\medskip

% Row 2 (centered pair)
\makebox[\textwidth][c]{%
  \begin{subfigure}[t]{0.35\textwidth}
  \centering
  \includegraphics[width=\linewidth]{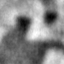}
  \caption{LowRes (score = 0.792)}
  \end{subfigure}
  \hspace{1em}
  \begin{subfigure}[t]{0.35\textwidth}
  \centering
  \includegraphics[width=\linewidth]{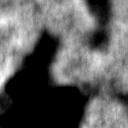}
  \caption{HighRes (score = 0.792)}
  \end{subfigure}
}

\medskip

% Row 3 (centered pair)
\makebox[\textwidth][c]{%
  \begin{subfigure}[t]{0.35\textwidth}
  \centering
  \includegraphics[width=\linewidth]{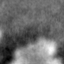}
  \caption{LowRes (score = 0.904)}
  \end{subfigure}
  \hspace{1em}
  \begin{subfigure}[t]{0.35\textwidth}
  \centering
  \includegraphics[width=\linewidth]{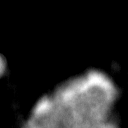}
  \caption{HighRes (score = 0.904)}
  \end{subfigure}
}

\caption{Training set: Exemplary (left) LowRes and (right) HighRes image pairs with different registration scores.}
\label{fig:traininglrhr_2x3}
\end{figure}

The registration results in $n\in\mathbb N$ pairs of two-dimensional grayscale images, each consisting of a nano-CT patch and the corresponding ET patch.
The nano-CT patches are defined on the pixel grid $\Omega_\mathrm{LR}=\{1,\ldots,64\}^2$ and the ET patches on the pixel grid $\Omega_\mathrm{HR}=\{1,\ldots,128\}^2$, i.e., for each $i\in\{1,\ldots,n\}$, the $i$-th pair consists of the images $I_\mathrm{LR}^{(i)}\colon\Omega_\mathrm{LR}\to\mathbb{R}$ and $I_\mathrm{HR}^{(i)}\colon\Omega_\mathrm{HR}\to\mathbb{R}$. Both images of a pair represent the same region of the specimen, namely a planar section perpendicular to one of the coordinate axes of the ET image with a side length of 64 nano-CT voxels. Thus, the pixel size of $I_\mathrm{LR}^{(i)}$ equals the voxel size of the nano-CT image, whereas the pixel size of $I_\mathrm{HR}^{(i)}$ is half of it, and $I_\mathrm{HR}^{(i)}$ is obtained by downsampling the corresponding region of the ET image. Here, the downsampling factor is given by the ratio of the voxel sizes of the two images, i.e., the ET image with a voxel size of $2.40$~nm is downsampled to half of the nano-CT voxel size of $16.09$~nm using cubic spline interpolation as implemented in SciPy (v1.15.0)~\cite{scipy}. Moreover, each pair is assigned the registration score $s^{(i)}\in[-1,1]$ determined in the second step, and only pairs with $s^{(i)}\geq0.70$ are retained, which results in $n=17074$ pairs. Examples with different registration scores are shown in \figref{fig:traininglrhr_2x3}. The resulting dataset is the indexed collection $\mathcal{D}=\bigl((I_\mathrm{LR}^{(i)},I_\mathrm{HR}^{(i)})\bigr)_{i=1}^{n}$ of image pairs, which is divided into training, validation, and test data in Section~\ref{sec:sr_pairs}.

\subsubsection{Pore size analysis}
\label{sec:PSD_Analysis}

Pore size distributions were determind using the fast local thickness algorithm proposed by Dahl and Dahl \cite{dahl2023fast}. This method is a computationally efficient approximation of the conventional local thickness approach based on the maximum sphere inscription (MSI) concept introduced by Hildebrand and Rüegsegger \cite{hildebrand1997new}. For each voxel within the segmented pore space, the local diameter is defined as the diameter of the largest sphere that can be fully inscribed within the pore space while containing the respective voxel. By replacing large spherical dilations with consecutive small dilations of predefined structuring elements, the algorithm substantially reduces computation time while closely approximating conventional MSI-based results. It was therefore selected for the analysis of the large three-dimensional datasets. The analysis was performed in Python using freely available implementation provided by the authors, with a uniform scaling factor of 0.5 applied to all datasets. Pore size distributions for the first ETiCT strategy (ET-informed nano-CT segmentation), computed from the 360°-ET, uninformed HR nano-CT, and ET-informed HR nano-CT segmentations (cf. \figref{fig:ET-inf_nano-CT}), are shown in \figref{fig:supp_PSD}. The full-width-at-half-maximum (FWHM) analysis of the PSDs was determined directly from the distribution data using the Quick Peaks gadget in Origin (2019, v9.6.0.172, OriginLab Corporation). The FWHM was calculated as the difference between the pore diameters at the two intersections of the distribution with half its maximum relative frequency. A zero baseline was used and no baseline subtraction or peak fitting was performed.

\subsubsection{Proxigram analysis}
\label{sec:proxigram}

\begin{figure}[h!]
    \centering
    \includegraphics[width=0.7\linewidth]{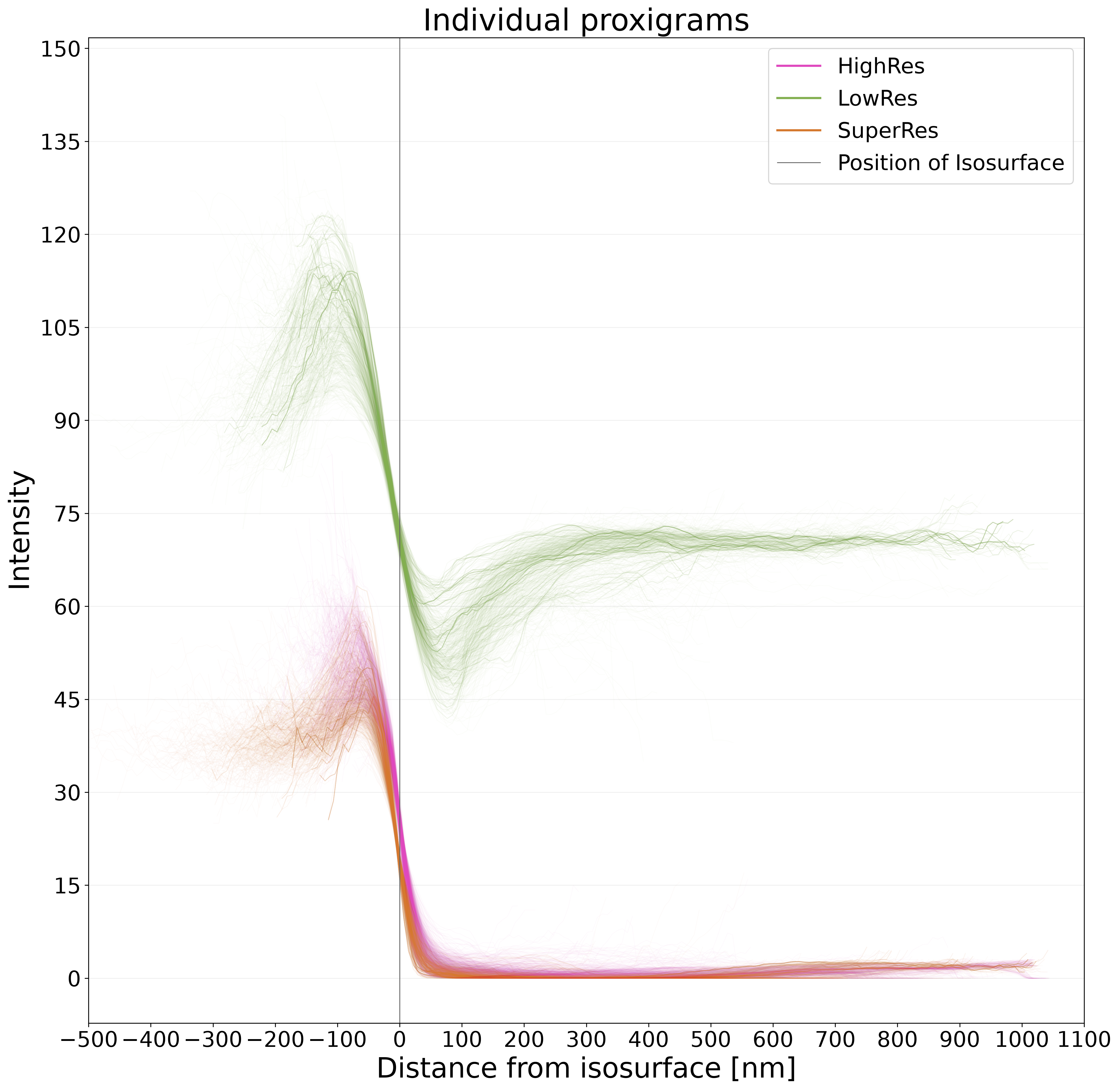}
    \caption{Plot of individual proxigrams from all images in the test set.}
    \label{fig:ind_proxi}
\end{figure}

\begin{figure}[h!]
    \centering
    \includegraphics[width=0.55\linewidth]{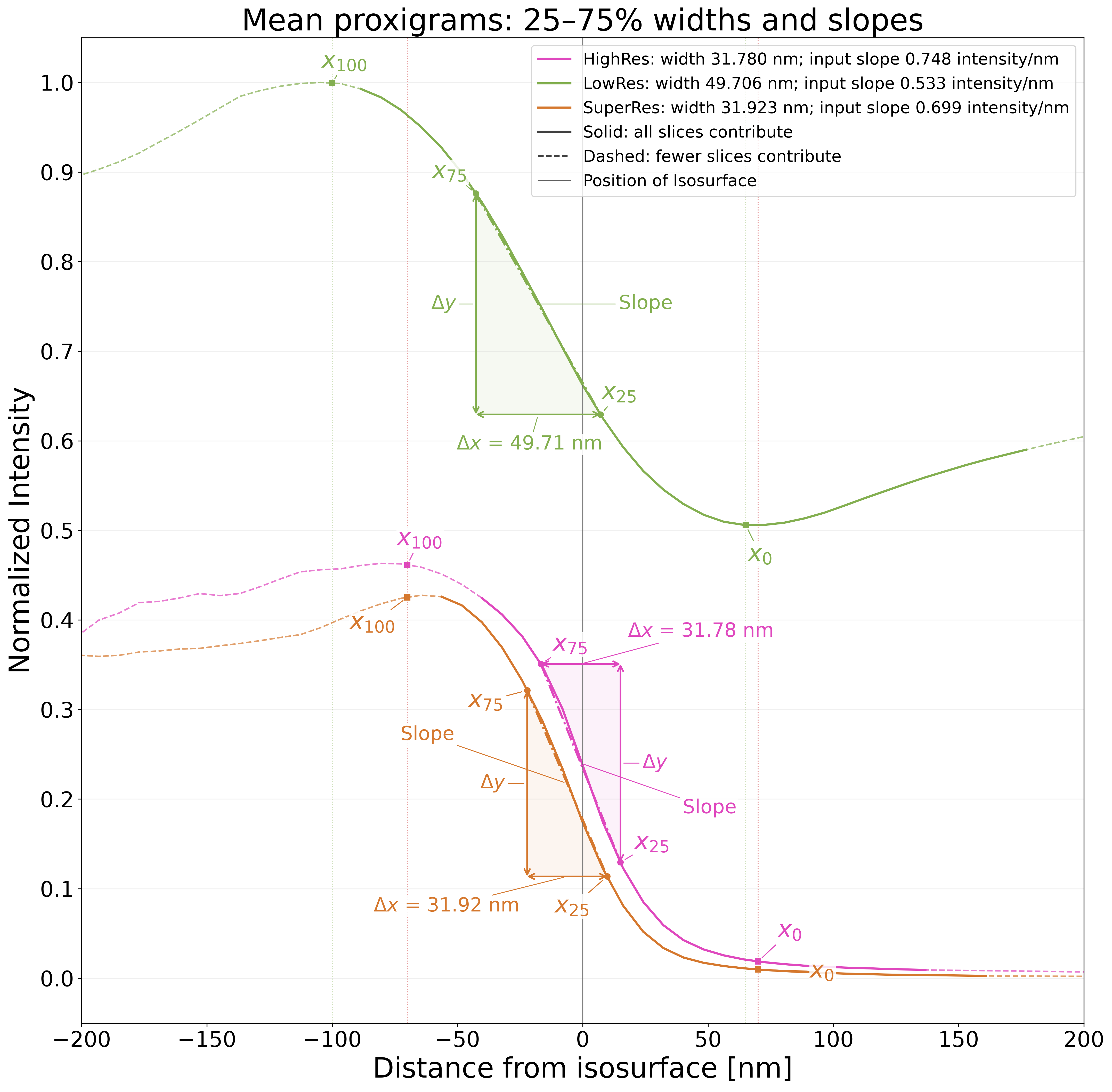}
    \caption{Mean proxigrams from \figref{fig:metrics_test}c with additional position markers used for the determination of the interface width and slope. The x-positions of the local extrema flanking the interface – $x_{100}$ (material side; left) and $x_{0}$ (pore side, right) – define the $100 \%$ and $0 \%$ reference intensity levels. The separation of the x-positions at the $25 \%$ and $75 \%$ levels, $x_{25}$ and $x_{75}$, defines the interface width $\Delta x = \lvert x_{75} - x_{25} \rvert$. The interface slope $m$ is given by $m = \Delta y / \Delta x$ with $\Delta y = \lvert y_{75} - y_{25} \rvert$. Interface slopes given in the legend are reported in original intensity units per nanometer. Solid lines denote distances supported by all slices; dashed lines indicate fewer contributors due to truncated profiles.
    }
    \label{fig:proxi_25_75}
\end{figure}

\begin{figure}[h!]
    \centering
    \includegraphics[width=0.75\linewidth]{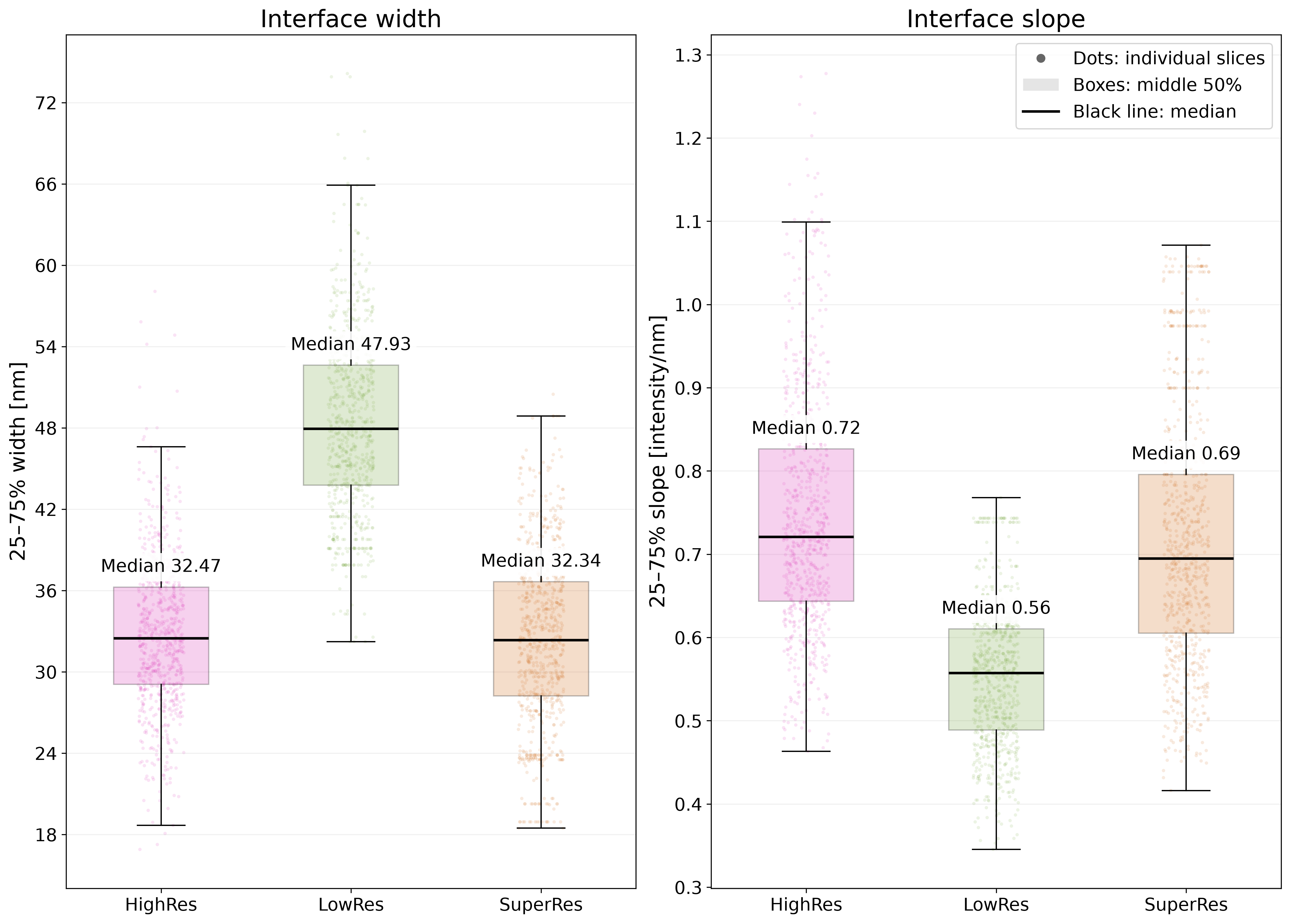}
    \caption{Plot of determined interface width and slope values in individual proxigrams from all images of the test set; medians are marked, and the colored boxes denote the interquartile range (25th–75th percentiles; middle $50 \%$) of slice-wise measurements.
    }
    \label{fig:slope_int_width}
\end{figure}

We quantified interface sharpness via proxigram-derived interface width and the intensity gradient normal to the pore–material interface. The MATLAB workflow in~\cite{kichigin2025improving} was ported to Python and applied to paired 2D grayscale images with corresponding binary segmentations for the test set (HighRes, LowRes, SuperRes), as outlined in sections~\ref{sec:segmentation} and~\ref{sec:sr_evaluation}. To ensure comparability across resolutions, LowRes images were upsampled from 64×64 to 128×128 pixels using bilinear interpolation in Fiji (ImageJ~1.54p)~\cite{schindelin2012fiji}, matching the HighRes/SuperRes grid prior to proxigram computation. The individual proxigrams derived for each image from the test set are displayed in \figref{fig:ind_proxi}. Moreover, mean proxigrams were computed by averaging slice-wise profiles along the isosurfaces, i.e., the interface lines in between pore and material, for all 799 image pairs from the test set. In \figref{fig:metrics_test}c and \figref{fig:proxi_25_75}, solid lines denote distance ranges from the isosurface supported by all slices; dashed lines indicate fewer contributors due to truncated profiles (neighboring pores or image borders). Mean curves are shown on a normalized intensity scale (normalized to highest intensity value in the test set). For each mean proxigram, the x-positions of the local extrema flanking the interface – $x_{100}$ (material side) and $x_{0}$ (pore side) – are user-selected and define the $100 \%$ and $0 \%$ reference intensity levels, respectively (\figref{fig:proxi_25_75}). The x-positions at the $25 \%$ and $75 \%$ levels, $x_{25}$ and $x_{75}$, were obtained by linear interpolation in the proxigrams. Their separation along the x-axis, $\Delta x = \lvert x_{75} - x_{25} \rvert$, defines the interface width. The interface slope $m$ (i.e, interface gradient) is given by 
$m = \Delta y / \Delta x$ with $\Delta y = \lvert y_{75} - y_{25} \rvert$ (\figref{fig:proxi_25_75}). Interface slopes are reported in original intensity units per nanometer. \figref{fig:slope_int_width} shows the interface width and slope for all images in the test set; medians are marked, and the colored boxes denote the interquartile range (25th–75th percentiles; middle $50 \%$) of slice-wise measurements.

\subsubsection{Image processing}

All grayscale images of Section \ref{sec:SR_ETiCT} (Figures and Supplementary Figures of the super-resolution approach) were displayed using ImageJ’s Auto Brightness/Contrast (Window/Level) functionality in Fiji (ImageJ 1.54p) \cite{schindelin2012fiji}. This function analyzes the histogram of grayscale values and selects a display range [Min, Max], allowing a small fraction (about $0.5 \%$) of pixels to saturate at each end. Values below Min/above Max render black/white; values within are linearly mapped to 0-255. Only display scaling was adjusted to span each image’s dynamic range and emphasize perceptual contrast; raw data were not altered and are available in the Zenodo repository.

\subsection{Super-resolution framework}
\label{sec:met-superres}

The second ETiCT workflow generates, from a nano-CT image, a grayscale image with twice as many pixels along each axis that approximates the corresponding ET image, as determined in Section~\ref{sec:met-registration}. For this purpose, a neural network is fitted to the training data specified in Section~\ref{sec:sr_pairs}.
In the following, the nano-CT input of the network is referred to as LowRes, the ET target as HighRes, and the network output as SuperRes, and the pair index $i\in\{1,\ldots,n\}$ is omitted when a single pair is considered.
Section~\ref{sec:sr_pairs} describes the partition of $\mathcal{D}=\bigl((I_\mathrm{LR}^{(i)},I_\mathrm{HR}^{(i)})\bigr)_{i=1}^{n}$ into training, validation, and test data, Section~\ref{sec:sr_networks} the two networks of the framework, Section~\ref{sec:sr_losses} the loss function, and Section~\ref{sec:sr_training} the training procedure.

\subsubsection{Training, validation, and test data}
\label{sec:sr_pairs}

The dataset $\mathcal{D}$ is partitioned into training, validation, and test data by partitioning the index set $J=\{1,\ldots,n\}$ into three pairwise disjoint subsets $J_\mathrm{train}$, $J_\mathrm{val}$, and $J_\mathrm{test}$ with $ J_\mathrm{train} \cup J_\mathrm{val}\cup J_\mathrm{test}= J$. The training data then consists of the pairs $(I_\mathrm{LR}^{(i)},I_\mathrm{HR}^{(i)})$ with $i\in J_\mathrm{train}$, and the validation and test data are defined analogously. The training data is used to fit the parameters of the network, and the validation data to select the final network. The test set is used primarily to evaluate the final selected network (\figref{fig:superrestest3x3}, \figref{fig:model_selection}, \figref{fig:metrics_test}). For comparison, we also report results from models at other training epochs (\figref{fig:testlowscore_832}, \figref{fig:testhighscore_1213}) and quantify their quality-metric improvements (Table~\ref{tab:Test_Epochs_Top10}).

Since patches from neighboring sections of the specimen are similar, a random partition would yield validation and test data that are highly correlated with the training data. Therefore, the partition is based on the positions of the patches within the specimen. More specifically, we consider a cuboid $Q\subset\mathbb{R}^3$ in one corner of the ET volume that extends over about half of the volume along each coordinate axis. This cuboid is split into the two cuboids $Q_\mathrm{val}=\{x\in Q\colon x_k\le m\}$ and $Q_\mathrm{test}=\{x\in Q\colon x_k>m\}$, where $x_k$ denotes the $k$-th coordinate of $x\in\mathbb{R}^3$ with $k=1$ and $m=447$. The validation and test indices are then given by $J_\mathrm{val}=\{i\in J \colon c^{(i)}\in Q_\mathrm{val}\}$ and $J_\mathrm{test}=\{i\in J\colon c^{(i)}\in Q_\mathrm{test}\}$, respectively, where for each $i\in J$, $c^{(i)}\in\mathbb{R}^3$ denotes the center of the ET patch $I_\mathrm{HR}^{(i)}$ in the coordinates of the ET image. The remaining indices are used for training, i.e., we have $J_\mathrm{train}= J\setminus(J_\mathrm{val}\cup J_\mathrm{test})$. This results in $|J_\mathrm{train}|=15476$, $|J_\mathrm{val}|=799$, and $|J_\mathrm{test}|=799$, where $|\cdot|$ denotes the number of elements of a set.

\subsubsection{Generator and discriminator}
\label{sec:sr_networks}
We use an adapted enhanced super-resolution generative adversarial network with adaptive dual perceptual loss (ESRGAN-DP)~\cite{Song2023}.
It utilizes a generative adversarial network (GAN) architecture (see \figref{fig:ETiCT_GAN}) consisting of a generator, which produces the SuperRes image from the LowRes image, and a discriminator, which compares SuperRes images with HighRes images.
For a finite grid $\Omega$, let $\mathcal{F}(\Omega,\mathbb{R})$ denote the set of all images $I\colon\Omega\to\mathbb{R}$.
The generator is a function $G_{\theta_{\mathrm{G}}}\colon\mathcal{F}(\Omega_\mathrm{LR},\mathbb{R})\to\mathcal{F}(\Omega_\mathrm{HR},\mathbb{R})$ with parameters $\theta_{\mathrm{G}}\in\mathbb{R}^{p_{\mathrm{G}}}$, $p_{\mathrm{G}}\in\mathbb{N}$, which maps a LowRes image $I_\mathrm{LR}$ to a SuperRes image
\begin{equation*}
  I_\mathrm{SR}=G_{\theta_{\mathrm{G}}}(I_\mathrm{LR}).
  \label{eq:sr_generator}
\end{equation*}
The discriminator is a function $D_{\theta_{\mathrm{D}}}\colon\mathcal{F}(\Omega_\mathrm{HR},\mathbb{R})\to\mathbb{R}$ with parameters $\theta_{\mathrm{D}}\in\mathbb{R}^{p_{\mathrm{D}}}$, $p_{\mathrm{D}}\in\mathbb{N}$, whose output for an image is supposed to be larger the more the image resembles a HighRes image rather than a SuperRes image. The architectures of both networks are those of ESRGAN-DP~\cite{Song2023}, with two minor adaptations. For one, due to the nature of our data, both networks process single-channel grayscale images instead of three-channel color images.
Moreover, the generator upsamples by a factor of two in a single bicubic interpolation step, instead of by a factor of four in two nearest-neighbor steps.

\subsubsection{Training loss}
\label{sec:sr_losses}

The parameters $\theta_{\mathrm{G}}$ and $\theta_{\mathrm{D}}$ are fitted by minimizing loss functions that are evaluated on so-called mini-batches, i.e., on subsets $\mathcal{B}\subset J_\mathrm{train}$ of $|\mathcal{B}|=4$ training indices, see Section~\ref{sec:sr_training}. 
The loss of the generator quantifies the discrepancy between the SuperRes images and the corresponding HighRes images of a mini-batch, and it consists of four terms that capture different aspects of this discrepancy.
The loss of the generator follows ESRGAN-DP~\cite{Song2023}, where it is a weighted sum of a pixel loss, an adaptive dual perceptual loss, and an adversarial loss, with three modifications. First, the VGG-19 network~\cite{simonyan2014very} features used in the perceptual loss are taken from five layers instead of one, with the layer weights of Real-ESRGAN~\cite{Wang2021}. Second, a Gram loss~\cite{Gatys2016} on the VGG-19 feature maps is added, and third, the individual loss terms are weighted differently. In the following, these individual loss terms are described in more detail.

The pixel loss $\mathcal{L}_\mathrm{pix}$ is the mean absolute difference of the two images, given by
\begin{equation*}
  \mathcal{L}_\mathrm{pix}(\mathcal{B})
  =\frac{1}{|\mathcal{B}|}\sum_{i\in\mathcal{B}}\frac{1}{|\Omega_\mathrm{HR}|}\sum_{x\in\Omega_\mathrm{HR}}
   \bigl|I_\mathrm{SR}^{(i)}(x)-I_\mathrm{HR}^{(i)}(x)\bigr|.
  \label{eq:sr_pixel}
\end{equation*}
It penalizes every deviation in intensity between the two images, but on its own it favors overly smooth SuperRes images~\cite{Wang2018}.
The remaining terms therefore compare the images at levels at which structures rather than intensities are represented.

The second loss term, the so-called dual perceptual loss, compares the two images through feature maps of two convolutional neural networks that were pretrained for image classification on the ImageNet dataset~\cite{Deng2009}  and whose parameters remain fixed throughout training. 
More specifically, for $\ell\in\{1,\ldots,5\}$, we consider the last convolutional layer of the $\ell$-th of the five blocks of the VGG-19 network~\cite{simonyan2014very}, commonly denoted by conv1\_2, conv2\_2, conv3\_4, conv4\_4, and conv5\_4. For an input image $I\in\mathcal{F}(\Omega_\mathrm{HR},\mathbb{R})$, the output of this layer before the activation function consists of $C_\ell\in\mathbb{N}$ images $\Phi_{\ell,1}(I),\ldots,\Phi_{\ell,C_\ell}(I)\in\mathcal{F}(\Omega_\ell,\mathbb{R})$ on a grid $\Omega_\ell$, which are referred to as feature maps.
Analogously, for $\ell\in\{1,2,3\}$, the $\ell$-th stage of the ResNet-50 network~\cite{he2015deepresiduallearningimage} maps $I$ to $\tilde{C}_\ell\in\mathbb{N}$ feature maps $\Psi_{\ell,1}(I),\ldots,\Psi_{\ell,\tilde{C}_\ell}(I)\in\mathcal{F}(\tilde{\Omega}_\ell,\mathbb{R})$.
The VGG-19 and ResNet-50 perceptual losses, denoted by $\mathcal{L}_\mathrm{VGG}$ and $ \mathcal{L}_\mathrm{Res}$, respectively, are the mean absolute difference of these feature maps,   given by
\begin{equation*}
  \mathcal{L}_\mathrm{VGG}(\mathcal{B})
  =\frac{1}{|\mathcal{B}|}\sum_{i\in\mathcal{B}}\sum_{\ell=1}^{5}\frac{w_\ell}{C_\ell\,|\Omega_\ell|}
   \sum_{u=1}^{C_\ell}\sum_{x\in\Omega_\ell}
   \bigl|\Phi_{\ell,u}(I_\mathrm{SR}^{(i)})(x)-\Phi_{\ell,u}(I_\mathrm{HR}^{(i)})(x)\bigr|
  \label{eq:sr_vgg}
\end{equation*}
and
\begin{equation*}
  \mathcal{L}_\mathrm{Res}(\mathcal{B})
  =\frac{1}{|\mathcal{B}|}\sum_{i\in\mathcal{B}}\sum_{\ell=1}^{3}\frac{1}{\tilde{C}_\ell\,|\tilde{\Omega}_\ell|}
   \sum_{u=1}^{\tilde{C}_\ell}\sum_{x\in\tilde{\Omega}_\ell}
   \bigl|\Psi_{\ell,u}(I_\mathrm{SR}^{(i)})(x)-\Psi_{\ell,u}(I_\mathrm{HR}^{(i)})(x)\bigr|,
  \label{eq:sr_res}
\end{equation*}
where the weights $(w_1,\ldots,w_5)=(0.1,0.1,1,1,1)$ are those of Real-ESRGAN~\cite{Wang2021}.  Note that both original pretrained networks take three-channel color images as input, and thus, the input grayscale image is replicated in each channel. Moreover, the input of the VGG-19 network is standardized by the channel-wise mean and the standard deviation of the ImageNet images, as during its pretraining.

Following ESRGAN-DP~\cite{Song2023}, the two perceptual losses are then combined into the dual perceptual loss $\mathcal{L}_\mathrm{DP}$.
In ESRGAN-DP, the ResNet-50 loss is added to the VGG-19 loss of ESRGAN, since the feature maps of VGG-19 represent the structures of the input image more distinctly, but some of them vanish at most pixels, whereas feature maps of ResNet-50 largely retain the intensities of the input image.
In the ablation study of~\cite{Song2023}, this addition improves all considered evaluation metrics.
The dual perceptual loss is given by
\begin{equation}
  \mathcal{L}_\mathrm{DP}(\mathcal{B})=\mathcal{L}_\mathrm{VGG}(\mathcal{B})+2\rho\,\mathcal{L}_\mathrm{Res}(\mathcal{B}),
  \label{eq:sr_dual}
\end{equation}
where $\rho=\mathcal{L}_\mathrm{VGG}/\mathcal{L}_\mathrm{Res}$ is the ratio of the two loss values for the mini-batch $\mathcal{B}$. Here, $\rho$ is recomputed at every training step but treated as a constant
during backpropagation, i.e., it is not
differentiated with respect to the network parameters. Consequently, the
denominator of $\rho$ does not cancel with $\mathcal{L}_\mathrm{Res}$ in the
gradient update in Section~\ref{sec:sr_training}. Since the feature maps of the pretrained networks correspond to edges, shapes, and complex patterns of the input image, the dual perceptual loss penalizes differences in the arrangement and appearance of structures (i.e., texture) rather than just in intensity.
However, it still compares the feature maps position by position, and thus penalizes fine structures that appear at slightly different positions in the two images, even if both are equally plausible.

The third loss term, the so-called Gram loss $\mathcal{L}_\mathrm{Gram}$, compares the two images through correlations between their VGG-19 feature maps, which characterize the texture of an image irrespective of position~\cite{Gatys2016}, where these correlations are also computed from VGG-19 feature maps.
This loss term is given by
\begin{equation*}
  \mathcal{L}_\mathrm{Gram}(\mathcal{B})
  =\frac{1}{|\mathcal{B}|}\sum_{i\in\mathcal{B}}\sum_{\ell=1}^{5}\frac{w_\ell}{C_\ell^{2}}
   \sum_{u,v=1}^{C_\ell}
   \Bigl|\mathrm{Gram}_\ell(I_\mathrm{SR}^{(i)})_{u,v}-\mathrm{Gram}_\ell(I_\mathrm{HR}^{(i)})_{u,v}\Bigr|,
  \label{eq:sr_gramloss}
\end{equation*}
where $\mathrm{Gram}_\ell(I)\in\mathbb{R}^{C_\ell\times C_\ell}$ denotes the Gram matrix of the feature maps $\Phi_{\ell,1}(I),\ldots,\Phi_{\ell,C_\ell}(I)$  for an input image $I\in\mathcal{F}(\Omega_\mathrm{HR},\mathbb{R})$ and $\ell\in\{1,\ldots,5\}$, given by
\begin{equation*}
  \mathrm{Gram}_\ell(I)_{u,v}=\frac{1}{C_\ell\,|\Omega_\ell|}\sum_{x\in\Omega_\ell}\Phi_{\ell,u}(I)(x)\,\Phi_{\ell,v}(I)(x),
  \label{eq:sr_gram}
\end{equation*}
for all $u,v\in\{1,\ldots,C_\ell\}$.

The fourth loss term, the so-called adversarial loss $\mathcal{L}_\mathrm{adv}$, uses the relativistic discriminator of ESRGAN~\cite{Wang2018}, which is also used in ESRGAN-DP. More specifically, let $\bar{D}_\mathrm{HR}$ and $\bar{D}_\mathrm{SR}$ denote the mean discriminator outputs for the HighRes and SuperRes images of $\mathcal{B}$, respectively, given by
\begin{equation*}
  \bar{D}_\mathrm{HR}=\frac{1}{|\mathcal{B}|}\sum_{i\in\mathcal{B}}D_{\theta_{\mathrm{D}}}\bigl(I_\mathrm{HR}^{(i)}\bigr)
  \qquad\text{and}\qquad
  \bar{D}_\mathrm{SR}=\frac{1}{|\mathcal{B}|}\sum_{i\in\mathcal{B}}D_{\theta_{\mathrm{D}}}\bigl(I_\mathrm{SR}^{(i)}\bigr).
  \label{eq:sr_meanout}
\end{equation*} 
The loss of the discriminator $\mathcal{L}_\mathrm{D}$ and the adversarial loss term are then given by
\begin{equation}
  \mathcal{L}_\mathrm{D}(\mathcal{B})
  =-\frac{1}{2|\mathcal{B}|}\sum_{i\in\mathcal{B}}
   \Bigl[\log\sigma\bigl(D_{\theta_{\mathrm{D}}}(I_\mathrm{HR}^{(i)})-\bar{D}_\mathrm{SR}\bigr)
        +\log\Bigl(1-\sigma\bigl(D_{\theta_{\mathrm{D}}}(I_\mathrm{SR}^{(i)})-\bar{D}_\mathrm{HR}\bigr)\Bigr)\Bigr]
  \label{eq:sr_disc}
\end{equation}
and
\begin{equation*}
  \mathcal{L}_\mathrm{adv}(\mathcal{B})
  =-\frac{1}{2|\mathcal{B}|}\sum_{i\in\mathcal{B}}
   \Bigl[\log\sigma\bigl(D_{\theta_{\mathrm{D}}}(I_\mathrm{SR}^{(i)})-\bar{D}_\mathrm{HR}\bigr)
        +\log\Bigl(1-\sigma\bigl(D_{\theta_{\mathrm{D}}}(I_\mathrm{HR}^{(i)})-\bar{D}_\mathrm{SR}\bigr)\Bigr)\Bigr],
  \label{eq:sr_adv}
\end{equation*}
respectively, where $\sigma\colon\mathbb{R}\to(0,1)$ with $\sigma(t)=1/(1+e^{-t})$ for all $t\in\mathbb{R}$ denotes the logistic function.

With these loss terms in place, we can finally consider the loss $\mathcal{L}_\mathrm{G}$ of the generator, given by 
\begin{equation}
  \mathcal{L}_\mathrm{G}(\mathcal{B})=\mathcal{L}_\mathrm{pix}(\mathcal{B})+0.1\,\mathcal{L}_\mathrm{DP}(\mathcal{B})+\,\mathcal{L}_\mathrm{Gram}(\mathcal{B})+0.005\,\mathcal{L}_\mathrm{adv}(\mathcal{B}).
  \label{eq:sr_total}
\end{equation}
These weights differ from those of ESRGAN-DP, where the pixel loss and dual perceptual loss  are weighted by $0.01$ and $1$, respectively, in ESRGAN-DP~\cite{Song2023}.

\subsubsection{Training procedure}
\label{sec:sr_training}

Finding optimal parameters $\theta_{\mathrm{D}}$  and $\theta_{\mathrm{G}}$  with respect to the losses in Eq.~\eqref{eq:sr_disc} and Eq.~\eqref{eq:sr_total}, respectively, is referred to as training.
Since evaluating the losses on all training pairs at once is computationally too expensive, the parameters are adjusted in iterations, each of which is based on a single mini-batch.
In each iteration, a mini-batch $\mathcal{B}\subset J_\mathrm{train}$ of $|\mathcal{B}|=4$ indices is drawn from the training indices, and the parameters are adjusted based on this mini-batch only.

In each iteration, the generator and the discriminator are updated alternately.
First, the SuperRes images $I_\mathrm{SR}^{(i)}=G_{\theta_{\mathrm{G}}}(I_\mathrm{LR}^{(i)})$ are computed for all $i\in\mathcal{B}$, and $\theta_{\mathrm{G}}$ is updated by a step of the Adam optimizer~\cite{Kingma2015} based on the gradient of $\mathcal{L}_\mathrm{G}(\mathcal{B})$ with respect to $\theta_{\mathrm{G}}$, while $\theta_{\mathrm{D}}$ is held fixed. This gradient is computed by backpropagation, where the ratio $\rho$ in Eq.~\eqref{eq:sr_dual} is considered a constant for each step, i.e., the ratio is computed but does not contribute to gradients directly. Second, $\theta_{\mathrm{D}}$ is updated by a step of the Adam optimizer based on the gradient of $\mathcal{L}_\mathrm{D}(\mathcal{B})$ with respect to $\theta_{\mathrm{D}}$, using the same SuperRes images. For both networks, the learning rate of the Adam optimizer is $10^{-4}$ initially and is halved after $50{,}000$ and after $100{,}000$ iterations, as in ESRGAN-DP~\cite{Song2023}. Moreover, as in ESRGAN~\cite{Wang2018}, the training data is enlarged by so-called data augmentations, i.e., for each training pair, both images are transformed by the same random combination of flips and rotations by $90^\circ$. In total, training proceeds for 120 consecutive epochs, consisting of 1000 iterations each. 

\begin{figure}[H]
    \centering
    \includegraphics[width=\linewidth]{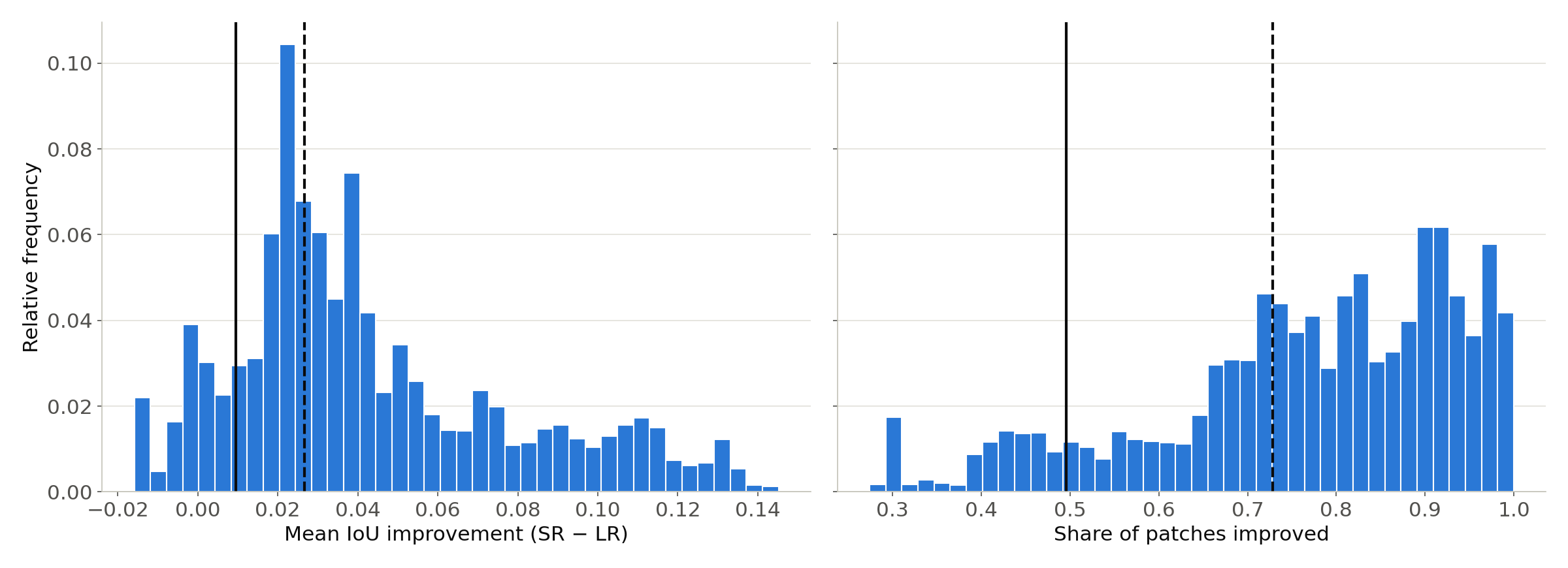}
    \caption{Variability of the held-out score with the choice of held-out region. 5000 pseudo-validation sets of 799 patches each were drawn as
    spatially compact blocks: around a randomly chosen training patch, the 799 nearest patches within a
    box of the validation half's proportions. For each block, the mean IoU improvement
    (IoU$_\text{SR}$ $-$ IoU$_\text{LR}$, left) and the share of patches with a positive improvement
    (right) were computed with the selected model (epoch 75, threshold 21); the histograms show their
    relative frequency over all pseudo-validation sets. The solid and dashed vertical lines mark the actual validation
    and test sets, respectively.}
    \label{fig:heldout_variability}
\end{figure}

\begin{figure}[htbp]
\centering

\begin{subfigure}[t]{0.24\textwidth}
\centering
\includegraphics[width=\linewidth]{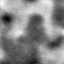}
\caption{LowRes input}
\end{subfigure}
\hfill
\begin{subfigure}[t]{0.24\textwidth}
\centering
\includegraphics[width=\linewidth]{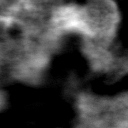}
\caption{HighRes target}
\end{subfigure}
\hfill
\begin{subfigure}[t]{0.24\textwidth}
\centering
\includegraphics[width=\linewidth]{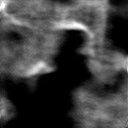}
\caption{SuperRes 10 epochs}
\end{subfigure}
\hfill
\begin{subfigure}[t]{0.24\textwidth}
\centering
\includegraphics[width=\linewidth]{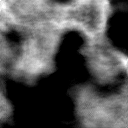}
\caption{SuperRes 40 epochs}
\end{subfigure}

\par\medskip

\begin{subfigure}[t]{0.24\textwidth}
\centering
\includegraphics[width=\linewidth]{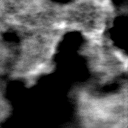}
\caption{SuperRes 60 epochs}
\end{subfigure}
\hfill
\begin{subfigure}[t]{0.24\textwidth}
\centering
\includegraphics[width=\linewidth]{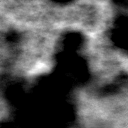}
\caption{SuperRes 80 epochs}
\end{subfigure}
\hfill
\begin{subfigure}[t]{0.24\textwidth}
\centering
\includegraphics[width=\linewidth]{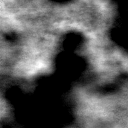}
\caption{SuperRes 100 epochs}
\end{subfigure}
\hfill
\begin{subfigure}[t]{0.24\textwidth}
\centering
\includegraphics[width=\linewidth]{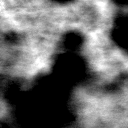}
\caption{SuperRes 120 epochs}
\end{subfigure}

\caption{Validation set: Exemplary LowRes, HighRes and SuperRes images for an image pair with an intermediate registration score (0.726) for different number of epochs.}
\label{fig:vallowscore_813}
\end{figure}

Training thus yields one generator after each epoch, and the generator used for the results in Section~\ref{sec:SR_ETiCT} is selected among them by the IoU on the validation data, see Section~\ref{sec:sr_evaluation}.
However, since the validation pairs originate from a single small region of the specimen, the mean IoU on these pairs has a non-negligible variance (\figref{fig:heldout_variability}), and directly maximizing it over many generators can lead to over-fitting in model selection~\cite{Cawley2010}. Therefore, only the generators obtained after every fifth epoch are considered. Moreover, we only consider epochs from epoch $60$ onward, since the SuperRes images of the validation data show strong periodic patterns for earlier epochs (\figref{fig:vallowscore_813}c).

\subsection{Quality metrics}
\label{sec:sr_evaluation}

To assess whether the generator improves the agreement with ET, both the SuperRes image and the LowRes image of each validation or test pair are compared with the HighRes image of the pair by means of four metrics.
More specifically, for $i\in J_\mathrm{val}\cup J_\mathrm{test}$, let $\tilde{I}_\mathrm{LR}^{(i)}\in\mathcal{F}(\Omega_\mathrm{HR},\mathbb{R})$ denote the LowRes image $I_\mathrm{LR}^{(i)}$ upscaled to the HighRes grid by bilinear interpolation, and let $I_\mathrm{SR}^{(i)}=G_{\theta_{\mathrm{G}}}(I_\mathrm{LR}^{(i)})$ denote the SuperRes image at a given training epoch.

Each metric $q$ considered below assigns a real number $q(X,Y)$ to a pair of images $X,Y\in\mathcal{F}(\Omega_\mathrm{HR},\mathbb{R})$, where larger values indicate better agreement. The improvement of SuperRes over LowRes with respect to $q$ is then given by
\begin{equation}
  \textrm{Improvement(SR - LR)}(i,q)=q\bigl(I_\mathrm{SR}^{(i)},I_\mathrm{HR}^{(i)}\bigr)-q\bigl(\tilde{I}_\mathrm{LR}^{(i)},I_\mathrm{HR}^{(i)}\bigr),
  \label{eq:sr_improvement}
\end{equation}
and the percentages reported in Table~\ref{tab:Test_Epochs_Top10} are the fractions of the test pairs with \linebreak
$\textrm{Improvement(SR - LR)}(i,q)>0$.

The first metric, the intersection over union (IoU)~\cite{jaccard1902lois,bertels2019optimizing}, compares binary masks and is given by
\begin{equation*}
  \mathrm{IoU}(X,Y)=\frac{|M_X\cap M_Y|}{|M_X\cup M_Y|},
  \label{eq:sr_iou}
\end{equation*}
where $M_X,M_Y\subset\Omega_\mathrm{HR}$ denote the sets of foreground pixels of $X$ and $Y$, respectively. For the HighRes images, the foreground is the segmentation described in Section~\ref{sec:segmentation}.
For the LowRes images, the corresponding segmentation on the LowRes grid is enlarged to the HighRes grid by nearest-neighbor interpolation.
For the SuperRes images, the foreground consists of all pixels with an intensity greater than $21$, where the same threshold is used for all SuperRes images.

The second metric, Spearman's rank correlation coefficient (SRC)~\cite{spearman1904,howell1992statistical}, compares the ordering of the intensities at corresponding pixels.
For an image $X\in\mathcal{F}(\Omega_\mathrm{HR},\mathbb{R})$ and a pixel $x\in\Omega_\mathrm{HR}$, let $R_X(x)$ denote the rank of the intensity $X(x)$ among all intensities of $X$, where tied intensities receive the mean of their ranks. The coefficient $\mathrm{SRC}$ is the correlation of the rank images, given by
\begin{equation*}
  \mathrm{SRC}(X,Y)=\frac{\sum_{x\in\Omega_\mathrm{HR}}\bigl(R_X(x)-\bar{R}\bigr)\bigl(R_Y(x)-\bar{R}\bigr)}
  {\sqrt{\sum_{x\in\Omega_\mathrm{HR}}\bigl(R_X(x)-\bar{R}\bigr)^2\sum_{x\in\Omega_\mathrm{HR}}\bigl(R_Y(x)-\bar{R}\bigr)^2}},
  \label{eq:sr_spearman}
\end{equation*} 
where $\bar{R}=(|\Omega_\mathrm{HR}|+1)/2$ denotes the mean rank.
This metric takes values in $[-1,1]$ and does not change if the intensities of an image are transformed by a strictly increasing function.

The third metric, the structural similarity index (SSIM)~\cite{Wang2004}, is computed on the two images after each of them is normalized to $[0,1]$ by subtracting its minimum and dividing by its range, such that differences in overall brightness and contrast between the modalities do not affect the comparison.
For each pixel, the means, variances, and covariance of the normalized intensities within a $7\times7$ window centered at the pixel are combined into a similarity score, and the SSIM is the average of these scores over the image.
It equals one for identical normalized images, and it decreases with differences in local brightness, contrast, or structure.
We use the implementation of scikit-image~\cite{scikit} with its default settings to compute $\mathrm{SSIM}(X,Y)$.

The fourth metric, the edge-based SSIM (ESSIM)~\cite{Sadykova2017}, is the SSIM of the edge images of the two images, each normalized to $[0,1]$ as above.
The edge image of an image is the magnitude of its Sobel gradient~\cite{Duda1973,Burger2016}, which is obtained by convolving the image with the two Sobel kernels $S_1$ and $S_2$, given by
\begin{equation*}
  S_1=\begin{pmatrix}1&0&-1\\2&0&-2\\1&0&-1\end{pmatrix}
  \qquad\text{and}\qquad
  S_2=S_1^{\top}
  \label{eq:sr_sobel}
\end{equation*}
and taking the pixel-wise Euclidean norm of the two results,  where $S_1^{\top}$ denotes the transpose of $S_1$.
Each kernel approximates the derivative along one coordinate axis by a central difference and smooths along the other axis, such that the magnitude is large where the intensity changes rapidly, i.e., at edges, and small in homogeneous regions.
Consequently, the ESSIM compares the positions and strengths of intensity changes rather than the intensities themselves.
We use the implementation of SciPy (v1.15.0)~\cite{scipy} to compute $\mathrm{ESSIM}(X,Y)$.
    % Sources: \\
    % $https://scikit-image.org/docs/0.25.x/auto_examples/transform/plot_ssim.html$ \\
    % $https://docs.scipy.org/doc/scipy/reference/generated/scipy.ndimage.sobel.html$ \\

We calculated per-slice improvement values as SuperRes minus LowRes, i.e., Improvement(SR - LR), for the metrics of interest: IoU, SRC, SSIM, and ESSIM. These improvement scores were used to compare the relative performance of SuperRes against LowRes across the dataset.

% ---------------------------------------------------------------
% Back matter
% ---------------------------------------------------------------
\section*{Supporting Information}
Supporting Information is provided at the end of this document.

\section*{Data Availability Statement}
Related data is available at \href{https://doi.org/10.5281/zenodo.22751124}{10.5281/zenodo.22751124}.

\section*{Acknowledgements}
We gratefully acknowledge financial support by the German Research Foundation (DFG) within the Collaborative Research Centre (CRC) 1411 ``Design of Particulate Products'' (Project-ID 416229255), the Research Training Group (RTG) 3103 ``Correlative Materials Microscopy (CorMic)'' (Project-ID 537140136), the CRC 1452 ``Catalysis at Liquid Interfaces'' (Project-ID 431791331) and project SP648/8 ``High-resolution X-ray microscopy for correlative tomography, high throughput screening and in situ mechanical testing of structural and functional materials'' (Project-ID 316992193). Thanks to Georg Haberfehlner from the Institute of Electron Microscopy and Nanoanalysis (TU Graz, Austria) for providing the ``ToReAl'' Matlab script for stack tilt series alignment. We thank Dr.\ Janis Wirth for help with Blender renderings and Alexander Kichigin for fruitful discussions.

\medskip
\noindent During the preparation of this work, the authors used the generative AI tool ChatGPT (OpenAI) to improve the language and readability of the manuscript. After using these tools, the authors reviewed and edited the content as needed and take full responsibility for the content of the publication.

% ---------------------------------------------------------------
% References
% ---------------------------------------------------------------
\FloatBarrier
\printbibliography[title={References}]

@inproceedings{Liang2021,
  title = {{SwinIR}: Image Restoration Using {Swin} Transformer},
  author = {Liang, Jingyun and Cao, Jiezhang and Sun, Guolei and Zhang, Kai and Van Gool, Luc and Timofte, Radu},
  booktitle = {2021 IEEE/CVF International Conference on Computer Vision Workshops (ICCVW)},
  address = {Montreal, BC, Canada},
  publisher = {IEEE},
  pages = {1833--1844},
  year = {2021},
  doi = {10.1109/ICCVW54120.2021.00210}
}

@article{Wang2004,
  title = {Image Quality Assessment: From Error Visibility to Structural Similarity},
  author = {Wang, Zhou and Bovik, Alan C. and Sheikh, Hamid R. and Simoncelli, Eero P.},
  journal = {IEEE Transactions on Image Processing},
  volume = {13},
  number = {4},
  pages = {600--612},
  month = apr,
  year = {2004},
}

@article{Furat2018,
  title = {Description of Ore Particles From {X}-Ray Microtomography ({XMT}) Images, Supported by Scanning Electron Microscope ({SEM})-Based Image Analysis},
  author = {Furat, Orkun and Lei{\ss}ner, Thomas and Ditscherlein, Ralf and {\v S}ediv{\'y}, Ond{\v r}ej and Weber, Matthias and Bachmann, Kai and Gutzmer, Jens and Peuker, Urs A. and Schmidt, Volker},
  year = 2018,
  journal = {Microscopy and Microanalysis},
  volume = {24},
  number = {5},
  pages = {461--470},
}

@inproceedings{Gatys2016,
  title = {Image Style Transfer Using Convolutional Neural Networks},
  author = {Gatys, Leon A and Ecker, Alexander S and Bethge, Matthias},
  booktitle = {2016 IEEE Conference on Computer Vision and Pattern Recognition (CVPR)},
  address = {Las Vegas, NV, USA},
  publisher = {IEEE},
  pages = {2414--2423},
  month = jun,
  year = {2016},
  doi = {10.1109/CVPR.2016.265}
}

@article{Saharia2023,
  title = {Image Super-Resolution via Iterative Refinement},
  author = {Saharia, Chitwan and Ho, Jonathan and Chan, William and Salimans, Tim and Fleet, David J. and Norouzi, Mohammad},
  journal = {IEEE Transactions on Pattern Analysis and Machine Intelligence},
  volume = {45},
  number = {4},
  pages = {4713--4726},
  month = apr,
  year = {2023},
}

@inproceedings{Deng2009,
  title = {{ImageNet}: A Large-Scale Hierarchical Image Database},
  author = {Deng, Jia and Dong, Wei and Socher, Richard and Li, Li-Jia and Li, Kai and Fei-Fei, Li},
  booktitle = {2009 IEEE Conference on Computer Vision and Pattern Recognition (CVPR)},
  address = {Miami, FL, USA},
  publisher = {IEEE},
  pages = {248--255},
  month = jun,
  year = {2009},
  doi = {10.1109/CVPR.2009.5206848}
}

@inproceedings{Wang2021,
  title = {{Real-ESRGAN}: Training Real-World Blind Super-Resolution With Pure Synthetic Data},
  author = {Wang, Xintao and Xie, Liangbin and Dong, Chao and Shan, Ying},
  booktitle = {2021 IEEE/CVF International Conference on Computer Vision Workshops (ICCVW)},
  address = {Montreal, BC, Canada},
  publisher = {IEEE},
  pages = {1905--1914},
  month = oct,
  year = {2021},
  doi = {10.1109/ICCVW54120.2021.00217}
}

@article{Kirstein2026,
  title = {{CNN}-Based {3D} Characterization and Liberation Analysis of Lithium-Bearing Slag Particles Using Correlative {CT} and {SEM} Imaging},
  author = {Kirstein, Tom and Rachmawati, Cindytami and Bachmann, Kai and L{\"o}wer, Erik and Ditscherlein, Ralf and Furat, Orkun and Peuker, Urs A. and Schmidt, Volker},
  year = 2026,
  journal = {Applied Sciences},
  volume = {16},
  number = {11},
  pages = {5609},
}

@inproceedings{Rombach2022,
  title = {High-Resolution Image Synthesis With Latent Diffusion Models},
  author = {Rombach, Robin and Blattmann, Andreas and Lorenz, Dominik and Esser, Patrick and Ommer, Bj{\"o}rn},
  booktitle = {2022 IEEE/CVF Conference on Computer Vision and Pattern Recognition (CVPR)},
  address = {New Orleans, LA, USA},
  publisher = {IEEE},
  pages = {10674--10685},
  month = jun,
  year = {2022},
  doi = {10.1109/CVPR52688.2022.01042}
}

@article{Cawley2010,
  author  = {Gavin C Cawley and Nicola L C Talbot},
  title   = {On Over-Fitting in Model Selection and Subsequent Selection Bias in Performance Evaluation},
  journal = {Journal of Machine Learning Research},
  year    = {2010},
  volume  = {11},
  number  = {70},
  pages   = {2079--2107}
}

@inproceedings{Chen2023,
  title = {Activating More Pixels in Image Super-Resolution Transformer},
  author = {Chen, Xiangyu and Wang, Xintao and Zhou, Jiantao and Qiao, Yu and Dong, Chao},
  booktitle = {2023 IEEE/CVF Conference on Computer Vision and Pattern Recognition (CVPR)},
  address = {Vancouver, BC, Canada},
  publisher = {IEEE},
  pages = {22367--22377},
  month = jun,
  year = {2023},
  doi = {10.1109/CVPR52729.2023.02142}
}

@book{Duda1973,
  title = {Pattern Classification and Scene Analysis},
  author = {Duda, Richard O and Hart, Peter E},
  publisher = {John Wiley \& Sons},
  year = {1973}
}

@inproceedings{Kingma2015,
  title = {{Adam}: {A} Method for Stochastic Optimization},
  author = {Kingma, Diederik P. and Ba, Jimmy},
  editor = {Bengio, Yoshua and LeCun, Yann},
  year = 2015,
    address = {San Diego, CA, USA},
   editor = {Bengio, Yoshua and LeCun, Yann},
  booktitle = {Proceedings of the 3rd International Conference on Learning Representations (ICLR)},
  eprint = {1412.6980},
  archiveprefix = {arXiv}
}

@book{Burger2016,
  title = {Digital Image Processing: An Algorithmic Introduction Using Java},
  author = {Burger, Wilhelm and Burge, Mark J},
  year = 2016,
  edition = {2},
  publisher = {Springer},
}

@inproceedings{Wang2018,
  title = {{ESRGAN}: Enhanced Super-Resolution Generative Adversarial Networks},
  author = {Wang, Xintao and Yu, Ke and Wu, Shixiang and Gu, Jinjin and Liu, Yihao and Dong, Chao and Qiao, Yu and Loy, Chen Change},
  booktitle = {Computer Vision -- {ECCV} 2018 Workshops},
  editor = {Leal-Taix{\'e}, Laura and Roth, Stefan},
  series = {Lecture Notes in Computer Science},
  pages = {63--79},
  publisher = {Springer},
  address = {Cham},
  year = {2019},
  doi = {10.1007/978-3-030-11021-5_5}
}

@inproceedings{Ledig2017,
  title = {Photo-Realistic Single Image Super-Resolution Using a Generative Adversarial Network},
  author = {Ledig, Christian and Theis, Lucas and Husz{\'a}r, Ferenc and Caballero, Jose and Cunningham, Andrew and Acosta, Alejandro and Aitken, Andrew and Tejani, Alykhan and Totz, Johannes and Wang, Zehan and Shi, Wenzhe},
  booktitle = {2017 IEEE Conference on Computer Vision and Pattern Recognition (CVPR)},
  address = {Honolulu, HI},
  publisher = {IEEE},
  pages = {105--114},
  month = jul,
  year = {2017},
  doi = {10.1109/CVPR.2017.19}
}

@article{apeleo2021,
  title={Correlative Laboratory Nano-CT and 360° Electron Tomography of Macropore Structures in Hierarchical Zeolites},
  author={Apeleo Zubiri, Benjamin and Wirth, Janis and Drobek, Dominik and Englisch, Silvan and Przybilla, Thomas and Weissenberger, Tobias and Schwieger, Wilhelm and Spiecker, Erdmann},
  journal={Advanced Materials Interfaces},
  volume={8},
  number={4},
  pages={2001154},
  year={2021},
  publisher={Wiley Online Library}
}

@article{englisch2023,
title = {Expanding Accessible 3D Sample Size in Lab-Based X-Ray Nanotomography Without Compromising Resolution},
journal = {Precision Engineering},
volume = {82},
pages = {169-183},
year = {2023},
issn = {0141-6359},
author = {Silvan Englisch and Janis Wirth and Dominik Drobek and Benjamin {Apeleo Zubiri} and Erdmann Spiecker}
}

@article{dahari2023,
author = {Dahari, Amir and Kench, Steve and Squires, Isaac and Cooper, Samuel J.},
title = {Fusion of Complementary 2D and 3D Mesostructural Datasets Using Generative Adversarial Networks},
journal = {Advanced Energy Materials},
volume = {13},
number = {2},
pages = {2202407},
year = {2023}
}

@article{furat2022,
  title={Super-Resolving Microscopy Images of Li-Ion Electrodes for Fine-Feature Quantification Using Generative Adversarial Networks},
  author={Furat, Orkun and Finegan, Donal P and Yang, Zhenzhen and Kirstein, Tom and Smith, Kandler and Schmidt, Volker},
  journal={npj Computational Materials},
  volume={8},
  number={1},
  pages={68},
  year={2022},
  publisher={Nature Publishing Group UK London}
}

@article{smaatt2003versatile,
  title={Versatile Double-Templating Synthesis Route to Silica Monoliths Exhibiting a Multimodal Hierarchical Porosity},
  author={Sm{\aa}tt, Jan-Henrik and Schunk, Stephan and Lind{\'e}n, Mika},
  journal={Chemistry of Materials},
  volume={15},
  number={12},
  pages={2354--2361},
  year={2003},
  publisher={ACS Publications}
}

@article{washburn1921dynamics,
  title={The Dynamics of Capillary Flow},
  author={Washburn, Edward W},
  journal={Physical Review},
  volume={17},
  number={3},
  pages={273},
  year={1921},
  publisher={APS}
}

@article{y1998new,
  title={New Perspectives in Mercury Porosimetry},
  author={León y León, Carlos A},
  journal={Advances in Colloid and Interface Science},
  volume={76},
  pages={341--372},
  year={1998},
  publisher={Elsevier}
}

@article{withers2021x,
  title={X-Ray Computed Tomography},
  author={Withers, Philip J and Bouman, Charles and Carmignato, Simone and Cnudde, Veerle and Grimaldi, David and Hagen, Charlotte K and Maire, Eric and Manley, Marena and Du Plessis, Anton and Stock, Stuart R},
  journal={Nature Reviews Methods Primers},
  volume={1},
  number={1},
  pages={18},
  year={2021},
  publisher={Nature Publishing Group UK London}
}

@article{burnett2019completing,
  title={Completing the Picture Through Correlative Characterization},
  author={Burnett, TL and Withers, PJ},
  journal={Nature Materials},
  volume={18},
  number={10},
  pages={1041--1049},
  year={2019},
  publisher={Nature Publishing Group UK London}
}

@article{Withers_2019,
year = {2019},
month = {aug},
publisher = {IOP Publishing},
volume = {580},
number = {1},
pages = {012014},
author = {Withers, Philip J and Burnett, Timothy L},
title = {Rich Multi-Dimensional Correlative Imaging},
journal = {IOP Conference Series: Materials Science and Engineering}
}

@article{scharf2022bridging,
  title={Bridging Nano- and Microscale X-Ray Tomography for Battery Research by Leveraging Artificial Intelligence},
  author={Scharf, Jonathan and Chouchane, Mehdi and Finegan, Donal P and Lu, Bingyu and Redquest, Christopher and Kim, Min-
  Cheol and Yao, Weiliang and Franco, Alejandro A and Gostovic, Dan and Liu, Zhao and Riccio, Mark and Zelenka František and Doux, Jean-Marie and  Meng, Ying Shirley},
  journal={Nature Nanotechnology},
  volume={17},
  number={5},
  pages={446--459},
  year={2022},
  publisher={Nature Publishing Group UK London}
}

@article{kyrieleis2009image,
  title={Image Stitching Strategies for Tomographic Imaging of Large Objects at High Resolution at Synchrotron Sources},
  author={Kyrieleis, Albrecht and Ibison, Mark and Titarenko, Valeriy and Withers, Philip J},
  journal={Nuclear Instruments and Methods in Physics Research Section A: Accelerators, Spectrometers, Detectors and Associated Equipment},
  volume={607},
  number={3},
  pages={677--684},
  year={2009},
  publisher={Elsevier}
}

@article{villarraga2024assessing,
  title={Assessing Electronics With Advanced 3D X-Ray Imaging Techniques, Nanoscale Tomography, and Deep Learning},
  author={Villarraga-G{\'o}mez, Herminso and Crosby, Kyle and Terada, Masako and Rad, Mansoureh Norouzi},
  journal={Journal of Failure Analysis and Prevention},
  volume={24},
  number={5},
  pages={2113--2128},
  year={2024},
  publisher={Springer}
}

@article{mirzaee2023minireview,
  title={Minireview on Porous Media and Microstructure Reconstruction Using Machine Learning Techniques: Recent Advances and Outlook},
  author={Mirzaee, Hossein and Kamrava, Serveh and Tahmasebi, Pejman},
  journal={Energy \& Fuels},
  volume={37},
  number={20},
  pages={15348--15372},
  year={2023},
  publisher={ACS Publications}
}

@article{englisch20233d,
  title={3D Analysis of Equally X-Ray Attenuating Mineralogical Phases Utilizing a Correlative Tomographic Workflow Across Multiple Length Scales},
  author={Englisch, Silvan and Ditscherlein, Ralf and Kirstein, Tom and Hansen, Leonard and Furat, Orkun and Drobek, Dominik and Lei{\ss}ner, Thomas and Apeleo Zubiri, Benjamin and Weber, Alfred P and Schmidt, Volker and Peuker, Urs A and Spiecker, Erdmann},
  journal={Powder Technology},
  volume={419},
  pages={118343},
  year={2023},
  publisher={Elsevier}
}

@article{della2024physics,
  title={Physics Informed Self-Supervised Segmentation of Elastic Composite Materials},
  author={Della Mea, Guilherme Basso and Ovalle, Cristian and Laiarinandrasana, Lucien and Decenci{\`e}re, Etienne and Dokl{\'a}dal, Petr},
  journal={Computer Methods in Applied Mechanics and Engineering},
  volume={432},
  pages={117355},
  year={2024},
  publisher={Elsevier}
}

@article{ugolkov2025super,
title = {Super-Resolution of 3D Micro-CT Images Using Generative Adversarial Networks: Enhancing Resolution and Segmentation Accuracy},
journal = {Computers \& Geosciences},
volume = {205},
pages = {106018},
year = {2025},
issn = {0098-3004},
author = {Evgeny Ugolkov and Xupeng He and Hyung Kwak and Hussein Hoteit}
}

@article{baba2023three,
  title={Three-Dimensional Electron Tomography and Recent Expansion of Its Applications in Materials Science},
  author={Baba, Norio and Hata, Satoshi and Saito, Hikaru and Kaneko, Kenji},
  journal={Microscopy},
  volume={72},
  number={2},
  pages={111--134},
  year={2023},
  publisher={Oxford University Press UK}
}

@article{lowe2004distinctive,
  title={Distinctive Image Features From Scale-Invariant Keypoints},
  author={Lowe, David G},
  journal={International Journal of Computer Vision},
  volume={60},
  pages={91--110},
  year={2004},
  publisher={Springer}
}

@article{van2016fast,
  title={Fast and Flexible X-Ray Tomography Using the ASTRA Toolbox},
  author={Van Aarle, Wim and Palenstijn, Willem Jan and Cant, Jeroen and Janssens, Eline and Bleichrodt, Folkert and Dabravolski, Andrei and De Beenhouwer, Jan and Joost Batenburg, K and Sijbers, Jan},
  journal={Optics Express},
  volume={24},
  number={22},
  pages={25129--25147},
  year={2016},
  publisher={Optical Society of America}
}

@article{van2015astra,
  title={The ASTRA Toolbox: A Platform for Advanced Algorithm Development in Electron Tomography},
  author={Van Aarle, Wim and Palenstijn, Willem Jan and De Beenhouwer, Jan and Altantzis, Thomas and Bals, Sara and Batenburg, K Joost and Sijbers, Jan},
  journal={Ultramicroscopy},
  volume={157},
  pages={35--47},
  year={2015},
  publisher={Elsevier}
}

@article{ziesche2023multi,
  title={Multi-Dimensional Characterization of Battery Materials},
  author={Ziesche, Ralf F and Heenan, Thomas MM and Kumari, Pooja and Williams, Jarrod and Li, Weiqun and Curd, Matthew E and Burnett, Timothy L and Robinson, Ian and Brett, Dan JL and Ehrhardt, Matthias J and Quinn, Paul D and Mehdi, Layla B and  Withers, Philip J and Britton, Melanie M and Browning, Nigel D and Shearing, Paul R},
  journal={Advanced Energy Materials},
  volume={13},
  number={23},
  pages={2300103},
  year={2023},
  publisher={Wiley Online Library}
}

@article{lou2020multi,
  title={Multi-Scale Imaging of Solid-State Battery Interfaces: From Atomic Scale to Macroscopic Scale},
  author={Lou, Shuaifeng and Yu, Zhenjiang and Liu, Qingsong and Wang, Han and Chen, Ming and Wang, Jiajun},
  journal={Chem},
  volume={6},
  number={9},
  pages={2199--2218},
  year={2020},
  publisher={Elsevier}
}

@article{maire2014quantitative,
  title={Quantitative X-Ray Tomography},
  author={Maire, Eric and Withers, Philip John},
  journal={International Materials Reviews},
  volume={59},
  number={1},
  pages={1--43},
  year={2014},
  publisher={SAGE Publications Sage UK: London, England}
}

@article{Goris2013,
author = {Goris, Bart and De Backer, Annick and Van Aert, Sandra and Gómez-Gra{\~n}a, Sergio and Liz-Marzán, Luis M. and Van Tendeloo, Gustaaf and Bals, Sara},
title = {Three-Dimensional Elemental Mapping at the Atomic Scale in Bimetallic Nanocrystals},
journal = {Nano Letters},
volume = {13},
number = {9},
pages = {4236-4241},
year = {2013},
}

@INPROCEEDINGS{Sadykova2017,
  author={Sadykova, Diana and James, Alex Pappachen},
  booktitle={2017 International Conference on Advances in Computing, Communications and Informatics (ICACCI)}, 
  title={Quality Assessment Metrics for Edge Detection and Edge-Aware Filtering: A Tutorial Review}, 
  year={2017},
  volume={},
  number={},
  pages={2366-2369},
  doi={10.1109/ICACCI.2017.8126200}}

@INPROCEEDINGS{Sommer2011,
  author={Sommer, Christoph and Straehle, Christoph and Köthe, Ullrich and Hamprecht, Fred A.},
  booktitle={2011 IEEE International Symposium on Biomedical Imaging: From Nano to Macro}, 
  title={Ilastik: Interactive Learning and Segmentation Toolkit}, 
  year={2011},
  volume={},
  number={},
  pages={230-233},
  doi={10.1109/ISBI.2011.5872394}}

@misc{opencv_release,
  title        = {OpenCV},
  note         = {https://github.com/opencv/opencv/releases/tag/4.13.0, Accessed: 12/01/2026}
}

@ARTICLE{Koguchi2001,
  author={Koguchi, Masanari and Kakibayashi, H and Tsuneta, R and Yamaoka, M and Niino, T and Tanaka, N and Kase, K and Iwaki, M},
  journal={Microscopy}, 
  title={Three-Dimensional STEM for Observing Nanostructures}, 
  year={2001},
  volume={50},
  number={3},
  pages={235-241},
}

@article{Song2023,
title = {ESRGAN-DP: Enhanced Super-Resolution Generative Adversarial Network With Adaptive Dual Perceptual Loss},
journal = {Heliyon},
volume = {9},
number = {4},
pages = {e15134},
year = {2023},
issn = {2405-8440},
author = {Jie Song and Huawei Yi and Wenqian Xu and Xiaohui Li and Bo Li and Yuanyuan Liu},
}

@article{Vartiainen2014,
author = {Ismo Vartiainen and Rajmund Mokso and Marco Stampanoni and Christian David},
journal = {Optics Letters},
number = {6},
pages = {1601--1604},
publisher = {Optica Publishing Group},
title = {Halo Suppression in Full-Field X-Ray Zernike Phase Contrast Microscopy},
volume = {39},
month = {Mar},
year = {2014},
}

@article{Yang2014,
    author = {Yang, Yang and Heine, Ruth and Cheng, Yin and Wang, Chun-Chieh and Song, Yen-Fang and Baumbach, Tilo},
    title = {Approaching Quantitative Zernike Phase Contrast in Full-Field Transmission Hard X-Ray Microscopy: Origin and Reduction of Artifacts},
    journal = {Applied Physics Letters},
    volume = {105},
    number = {9},
    pages = {094101},
    year = {2014},
    month = {09},
    issn = {0003-6951},
}

@article{fienup1982phase,
  title={Phase Retrieval Algorithms: A Comparison},
  author={Fienup, James R},
  journal={Applied Optics},
  volume={21},
  number={15},
  pages={2758--2769},
  year={1982},
  publisher={Optical Society of America}
}

@article{fienup1978reconstruction,
  title={Reconstruction of an Object From the Modulus of Its Fourier Transform},
  author={Fienup, James R},
  journal={Optics Letters},
  volume={3},
  number={1},
  pages={27--29},
  year={1978},
  publisher={Optical Society of America}
}

@article{kumar2015image,
  title={Image Segmentation of Nanoscale Zernike Phase Contrast X-Ray Computed Tomography Images},
  author={Kumar, Arjun S and Mandal, Pratiti and Zhang, Yongjie and Litster, Shawn},
  journal={Journal of Applied Physics},
  volume={117},
  number={18},
  year={2015},
  publisher={AIP Publishing}
}

@article{zuo2020transport,
  title={Transport of Intensity Equation: A Tutorial},
  author={Zuo, Chao and Li, Jiaji and Sun, Jiasong and Fan, Yao and Zhang, Jialin and Lu, Linpeng and Zhang, Runnan and Wang, Bowen and Huang, Lei and Chen, Qian},
  journal={Optics and Lasers in Engineering},
  volume={135},
  pages={106187},
  year={2020},
  publisher={Elsevier}
}

@inproceedings{mohan2016direct,
  title={Direct Model-Based Tomographic Reconstruction of the Complex Refractive Index},
  author={Mohan, K Aditya and Xiao, Xianghui and Bouman, Charles A},
  booktitle={2016 IEEE International Conference on Image Processing (ICIP)},
  pages={1754--1758},
  year={2016},
  organization={IEEE}
}

@article{paganin2002simultaneous,
  title={Simultaneous Phase and Amplitude Extraction From a Single Defocused Image of a Homogeneous Object},
  author={Paganin, David and Mayo, Sheridan C and Gureyev, Tim E and Miller, Peter R and Wilkins, Steve W},
  journal={Journal of Microscopy},
  volume={206},
  number={1},
  pages={33--40},
  year={2002},
  publisher={Wiley Online Library}
}

@article{langer2008quantitative,
  title={Quantitative Comparison of Direct Phase Retrieval Algorithms in In-Line Phase Tomography},
  author={Langer, Max and Cloetens, Peter and Guigay, Jean-Pierre and Peyrin, Fran{\c{c}}oise},
  journal={Medical Physics},
  volume={35},
  number={10},
  pages={4556--4566},
  year={2008},
  publisher={Wiley Online Library}
}

@inproceedings{yu2017phase,
  title={Phase Retrieval in 3D X-Ray Magnified Phase Nano CT: Imaging Bone Tissue at the Nanoscale},
  author={Yu, Boliang and Weber, Loriane and Pacureanu, Alexandra and Langer, Max and Olivier, Cecile and Cloetens, Peter and Peyrin, Fran{\c{c}}oise},
  booktitle={2017 IEEE 14th International Symposium on Biomedical Imaging (ISBI 2017)},
  pages={56--59},
  year={2017},
  organization={IEEE}
}

@article{burvall2011phase,
  title={Phase Retrieval in X-Ray Phase-Contrast Imaging Suitable for Tomography},
  author={Burvall, Anna and Lundstr{\"o}m, Ulf and Takman, Per AC and Larsson, Daniel H and Hertz, Hans M},
  journal={Optics Express},
  volume={19},
  number={11},
  pages={10359--10376},
  year={2011},
  publisher={Optical Society of America}
}

@article{allen2001phase,
  title={Phase Retrieval From Series of Images Obtained by Defocus Variation},
  author={Allen, Leslie J and Oxley, Mark P},
  journal={Optics Communications},
  volume={199},
  number={1-4},
  pages={65--75},
  year={2001},
  publisher={Elsevier}
}

@article{beltran20102d,
  title={2D and 3D X-Ray Phase Retrieval of Multi-Material Objects Using a Single Defocus Distance},
  author={Beltran, Mario Alejandro and Paganin, David M and Uesugi, Kentaro and Kitchen, Marcus John},
  journal={Optics Express},
  volume={18},
  number={7},
  pages={6423--6436},
  year={2010},
  publisher={Optical Society of America}
}

@article{mayo2002quantitative,
  title={Quantitative X-Ray Projection Microscopy: Phase-Contrast and Multi-Spectral Imaging},
  author={Mayo, Sheridan C and Miller, Peter Robert and Wilkins, SW and Davis, Timothy J and Gao, D and Gureyev, Timur Eugenievich and Paganin, David and Parry, DJ and Pogany, A and Stevenson, Andrew W},
  journal={Journal of Microscopy},
  volume={207},
  number={2},
  pages={79--96},
  year={2002},
  publisher={Wiley Online Library}
}

@article{guigay2007mixed,
  title={Mixed Transfer Function and Transport of Intensity Approach for Phase Retrieval in the Fresnel Region},
  author={Guigay, Jean Pierre and Langer, Max and Boistel, Renaud and Cloetens, Peter},
  journal={Optics Letters},
  volume={32},
  number={12},
  pages={1617--1619},
  year={2007},
  publisher={Optical Society of America}
}

@article{wang2024use,
  title={On the Use of Deep Learning for Phase Recovery},
  author={Wang, Kaiqiang and Song, Li and Wang, Chutian and Ren, Zhenbo and Zhao, Guangyuan and Dou, Jiazhen and Di, Jianglei and Barbastathis, George and Zhou, Renjie and Zhao, Jianlin and Lam, Edmund Y},
  journal={Light: Science \& Applications},
  volume={13},
  number={1},
  pages={4},
  year={2024},
  publisher={Nature Publishing Group UK London}
}

@article{dong2023phase,
  title={Phase Retrieval: From Computational Imaging to Machine Learning: A Tutorial},
  author={Dong, Jonathan and Valzania, Lorenzo and Maillard, Antoine and Pham, Thanh-an and Gigan, Sylvain and Unser, Michael},
  journal={IEEE Signal Processing Magazine},
  volume={40},
  number={1},
  pages={45--57},
  year={2023},
  publisher={IEEE}
}

@article{nishizaki2020analysis,
  title={Analysis of Non-Iterative Phase Retrieval Based on Machine Learning},
  author={Nishizaki, Yohei and Horisaki, Ryoichi and Kitaguchi, Katsuhisa and Saito, Mamoru and Tanida, Jun},
  journal={Optical Review},
  volume={27},
  number={1},
  pages={136--141},
  year={2020},
  publisher={Springer}
}

@article{wu2021three,
  title={Three-Dimensional Coherent X-Ray Diffraction Imaging via Deep Convolutional Neural Networks},
  author={Wu, Longlong and Yoo, Shinjae and Suzana, Ana F and Assefa, Tadesse A and Diao, Jiecheng and Harder, Ross J and Cha, Wonsuk and Robinson, Ian K},
  journal={npj Computational Materials},
  volume={7},
  number={1},
  pages={175},
  year={2021},
  publisher={Nature Publishing Group UK London}
}

@article{han2022phase,
  title={Phase Contrast Image Restoration by Formulating Its Imaging Principle and Reversing the Formulation With Deep Neural Networks},
  author={Han, Liang and Su, Hang and Yin, Zhaozheng},
  journal={IEEE Transactions on Medical Imaging},
  volume={42},
  number={4},
  pages={1068--1082},
  year={2022},
  publisher={IEEE}
}

@article{silveira2024deep,
  title={Deep Learning to Overcome Zernike Phase-Contrast NanoCT Artifacts for Automated Micro-Nano Porosity Segmentation in Bone},
  author={Silveira, Andreia and Greving, Imke and Longo, Elena and Scheel, Mario and Weitkamp, Timm and Fleck, Claudia and Shahar, Ron and Zaslansky, Paul},
  journal={Synchrotron Radiation},
  volume={31},
  number={1},
  pages={136--149},
  year={2024},
  publisher={International Union of Crystallography}
}

@article{fu2026computational,
  title={Computational Intelligence in Stochastic Reconstruction of Porous Microstructures for Image-Based Poro/Micro-Mechanical Modeling},
  author={Fu, Jinlong and Tan, Wei and Xiao, Dunhui and Zhuang, Xiaoying},
  journal={Archives of Computational Methods in Engineering},
  volume={33},
  number={1},
  pages={433--501},
  year={2026},
  publisher={Springer}
}

@article{spearman1904,
 ISSN = {00029556},
 author = {Charles Spearman},
 journal = {The American Journal of Psychology},
 number = {1},
 pages = {72--101},
 publisher = {University of Illinois Press},
 title = {The Proof and Measurement of Association Between Two Things},
 urldate = {2026-03-26},
 volume = {15},
 year = {1904}
}

@article{scikit,
 title = {scikit-image: Image Processing in Python},
 author = {van der Walt, Stéfan and Schönberger, Johannes L. and Nunez-Iglesias, Juan and Boulogne, François and Warner, Joshua D. and Yager, Neil and Gouillart, Emmanuelle and Yu, Tony and the scikit-image contributors},
 year = 2014,
 month = jun,
 volume = 2,
 pages = {e453},
 journal = {PeerJ},
 issn = {2167-8359},
}

@ARTICLE{scipy,
  author  = {Virtanen, Pauli and Gommers, Ralf and Oliphant, Travis E. and
            Haberland, Matt and Reddy, Tyler and Cournapeau, David and
            Burovski, Evgeni and Peterson, Pearu and Weckesser, Warren and
            Bright, Jonathan and {van der Walt}, St{\'e}fan J. and
            Brett, Matthew and Wilson, Joshua and Millman, K. Jarrod and
            Mayorov, Nikolay and Nelson, Andrew R. J. and Jones, Eric and
            Kern, Robert and Larson, Eric and Carey, C J and
            Polat, {\.I}lhan and Feng, Yu and Moore, Eric W. and
            {VanderPlas}, Jake and Laxalde, Denis and Perktold, Josef and
            Cimrman, Robert and Henriksen, Ian and Quintero, E. A. and
            Harris, Charles R. and Archibald, Anne M. and
            Ribeiro, Ant{\^o}nio H. and Pedregosa, Fabian and
            {van Mulbregt}, Paul and {SciPy 1.0 Contributors}},
  title   = {{{SciPy} 1.0: Fundamental Algorithms for Scientific
            Computing in Python}},
  journal = {Nature Methods},
  year    = {2020},
  volume  = {17},
  pages   = {261--272},
}

@article{vanheel2005,
title = {Fourier Shell Correlation Threshold Criteria},
journal = {Journal of Structural Biology},
volume = {151},
number = {3},
pages = {250-262},
year = {2005},
issn = {1047-8477},
author = {Marin {van Heel} and Michael Schatz},
}

@article{bull2013,
title = {Partial Volume Correction for Approximating Crack Opening Displacements in CFRP Material Obtained From Micro-Focus X-Ray CT Scans},
journal = {Composites Science and Technology},
volume = {81},
pages = {9-16},
year = {2013},
issn = {0266-3538},
author = {DJ Bull and I Sinclair and SM Spearing},
}

@article{jaccard1902lois,
  title={Lois de Distribution Florale dans la Zone Alpine},
  author={Jaccard, Paul},
  journal={Bulletin de la Société Vaudoise des Sciences Naturelles},
  volume={38},
  pages={69--130},
  year={1902}
}

@inproceedings{bertels2019optimizing,
  title={Optimizing the Dice Score and Jaccard Index for Medical Image Segmentation: Theory and Practice},
  author={Bertels, Jeroen and Eelbode, Tom and Berman, Maxim and Vandermeulen, Dirk and Maes, Frederik and Bisschops, Raf and Blaschko, Matthew B},
  booktitle={International Conference on Medical Image Computing and Computer-Assisted Intervention},
  pages={92--100},
  year={2019},
  organization={Springer}
}

@article{nguyen2024,
author = {Kayla X Nguyen  and Yi Jiang  and Chia-Hao Lee  and Priti Kharel  and Yue Zhang  and Arend M van der Zande  and Pinshane Y Huang },
title = {Achieving Sub-0.5-Angstrom–Resolution Ptychography in an Uncorrected Electron Microscope},
journal = {Science},
volume = {383},
number = {6685},
pages = {865-870},
year = {2024},
}

@article{romanov2025,
year = {2024},
month = {dec},
publisher = {IOP Publishing},
volume = {8},
number = {1},
pages = {015005},
author = {Romanov, Andrey and Cho, Min Gee and Scott, Mary Cooper and Pelz, Philipp},
title = {Multi-Slice Electron Ptychographic Tomography for Three-Dimensional Phase-Contrast Microscopy Beyond the Depth of Focus Limits},
journal = {Journal of Physics: Materials},
}

@book{howell1992statistical,
  title={Statistical Methods for Psychology},
  author={Howell, David C},
  year={1992},
  publisher={PWS-Kent Publishing Co}
}

@article{wu2023diffusion,
  title={Diffusion of Gold Nanoparticles in Porous Silica Monoliths Determined by Dynamic Light Scattering},
  author={Wu, Wenchang and Cui, Junwei and Sultan, Umair and Gromotka, Lukas and Malgaretti, Paolo and Damm, Cornelia and Harting, Jens and Vogel, Nicolas and Peukert, Wolfgang and Inayat, Alexandra and Fröba, Andreas P},
  journal={Journal of Colloid and Interface Science},
  volume={641},
  pages={251--264},
  year={2023},
  publisher={Elsevier}
}

@inproceedings{dahl2023fast,
  title={Fast Local Thickness},
  author={Dahl, Vedrana Andersen and Dahl, Anders Bjorholm},
  booktitle={2023 IEEE/CVF Conference on Computer Vision and Pattern Recognition Workshops (CVPRW)},
  pages={4336--4344},
  year={2023},
  organization={IEEE}
}

@article{hildebrand1997new,
  title={A New Method for the Model-Independent Assessment of Thickness in Three-Dimensional Images},
  author={Hildebrand, Tor and R{\"u}egsegger, Peter},
  journal={Journal of Microscopy},
  volume={185},
  number={1},
  pages={67--75},
  year={1997},
  publisher={Wiley Online Library}
}

@article{schindelin2012fiji,
  title={Fiji: An Open-Source Platform for Biological-Image Analysis},
  author={Schindelin, Johannes and Arganda-Carreras, Ignacio and Frise, Erwin and Kaynig, Verena and Longair, Mark and Pietzsch, Tobias and Preibisch, Stephan and Rueden, Curtis and Saalfeld, Stephan and Schmid, Benjamin and Tinevez, Jean-Yves and  White, Daniel James and Hartenstein, Volker and Eliceiri, Kevin and Tomancak, Pavel and Cardona, Albert},
  journal={Nature Methods},
  volume={9},
  number={7},
  pages={676--682},
  year={2012},
  publisher={Nature Publishing Group}
}

@article{simonyan2014very,
  title={Very Deep Convolutional Networks for Large-Scale Image Recognition},
  author={Simonyan, Karen and Zisserman, Andrew},
  journal={arXiv Preprint arXiv:1409.1556},
  year={2014}
}

@article{he2015deepresiduallearningimage,
      title={Deep Residual Learning for Image Recognition}, 
      author={Kaiming He and Xiangyu Zhang and Shaoqing Ren and Jian Sun},
      journal={arXiv Preprint arXiv:1512.03385},
      year={2015}
}

@article{BROSSET2026114414,
title = {Unsupervised Deep Image Prior for Sparse-View and Limited-Angle Electron Tomography},
journal = {Ultramicroscopy},
volume = {285},
pages = {114414},
year = {2026},
issn = {0304-3991},
author = {Serge Brosset and Daniel del Pozo Bueno and Thomas David and Laure Guetaz and Philippe Ciuciu and Zineb Saghi},
}

@article{han2021deep,
  title={Deep Image Prior for Super Resolution of Noisy Image},
  author={Han, Sujy and Lee, Tae Bok and Heo, Yong Seok},
  journal={Electronics},
  volume={10},
  number={16},
  pages={2014},
  year={2021},
  publisher={MDPI}
}

@article{ulyanov2020deep,
  title={Deep Image Prior},
  author={Dmitry, Ulyanov and Vedaldi, Andrea and Victor, Lempitsky},
  journal={International Journal of Computer Vision},
  volume={128},
  number={7},
  pages={1867--1888},
  year={2020},
  publisher={Springer Nature BV}
}

@inproceedings{ulyanov2018deep,
  title={Deep Image Prior},
  author={Ulyanov, Dmitry and Vedaldi, Andrea and Lempitsky, Victor},
  booktitle={Proceedings of the IEEE Conference on Computer Vision and Pattern Recognition},
  pages={9446--9454},
  year={2018}
}

@article{shannon1949communication,
  title={Communication in the Presence of Noise},
  author={Shannon, Claude E},
  journal={Proceedings of the IRE},
  volume={37},
  number={1},
  pages={10--21},
  year={1949},
  publisher={IEEE}
}

@article{odena2016deconvolution,
  title={Deconvolution and Checkerboard Artifacts},
  author={Odena, Augustus and Dumoulin, Vincent and Olah, Chris},
  journal={Distill},
  volume={1},
  number={10},
  pages={e3},
  year={2016}
}

@article{klos2025super,
  title={Super-Resolution X-Ray Tomography Using Deep Learning Applied to the 3D Quantification of Defects in Lattice Structures},
  author={Klos, Antoine and Salvo, Luc and Lhuissier, Pierre},
  journal={Scientific Reports},
  volume={15},
  number={1},
  pages={36664},
  year={2025},
  publisher={Nature Publishing Group UK London}
}

@article{smatt2006,
    author = {Smått, Jan-Henrik and Weidenthaler, Claudia and Rosenholm, Jarl B. and Lindén, Mika},
    title = {Hierarchically Porous Metal Oxide Monoliths Prepared by the
Nanocasting Route},
    journal = {Chemistry of Materials},
    volume = {18},
    number = {6},
    pages = {1443-1450},
    year = {2006},
    month = {03},
    issn = {0897-4756},
}

@article{sultan2025,
    author = {Sultan, Umair and Götz, Allison and Salcedo, Nicolas and Sandner, Lukas and Beunen, Johannes Martinus Peter and Kichigin, Alexander and Vorndran, Carola and Malgaretti, Paolo and Apeleo Zubiri, Benjamin and Thommes, Matthias and Harting, Jens and Spiecker, Erdmann and Vogel, Nicolas},
    title = {Open the Pores: Particles With Fully Accessible Hierarchical
Pore Networks by Controlling Phase Separation in Confinement},
    journal = {Journal of the American Chemical Society},
    volume = {147},
    number = {23},
    pages = {19841-19850},
    year = {2025},
    month = {06},
    issn = {0002-7863},
}

@article{wang2018magic,
  title={Magic Number Colloidal Clusters as Minimum Free Energy Structures},
  author={Wang, Junwei and Mbah, Chrameh Fru and Przybilla, Thomas and Apeleo Zubiri, Benjamin and Spiecker, Erdmann and Engel, Michael and Vogel, Nicolas},
  journal={Nature Communications},
  volume={9},
  number={1},
  pages={5259},
  year={2018},
  publisher={Nature Publishing Group UK, London}
}

@article{sultan2023meso,
  title={From Meso to Macro: Controlling Hierarchical Porosity in Supraparticle Powders},
  author={Sultan, Umair and G{\"o}tz, Allison and Schlumberger, Carola and Drobek, Dominik and Bleyer, Gudrun and Walter, Teresa and L{\"o}wer, Erik and Peuker, Urs Alexander and Thommes, Matthias and Spiecker, Erdmann and Apeleo Zubiri, Benjamin and Inayat, Alexandra and Vogel, Nicolas},
  journal={Small},
  volume={19},
  number={27},
  pages={2300241},
  year={2023},
  publisher={Wiley Online Library}
}

@article{schwieger2016hierarchy,
  title={Hierarchy Concepts: Classification and Preparation Strategies for Zeolite Containing Materials With Hierarchical Porosity},
  author={Schwieger, Wilhelm and Machoke, Albert Gonche and Weissenberger, Tobias and Inayat, Amer and Selvam, Thangaraj and Klumpp, Michael and Inayat, Alexandra},
  journal={Chemical Society Reviews},
  volume={45},
  number={12},
  pages={3353--3376},
  year={2016},
  publisher={The Royal Society of Chemistry}
}

@article{kichigin2025improving,
  title={Improving Electron Tomography of Mesoporous Silica by Ga Intrusion},
  author={Kichigin, Alexander and B{\"o}hmer, Johannes and Buwen, Moritz and Apeleo Zubiri, Benjamin  and Wu, Mingjian and Will, Johannes and Drobek, Dominik and G{\"o}tz, Allison and Vorlaufer, Nora and S{\"o}llner, Jakob and Thommes, Matthias and Felfer, Peter and Przybilla, Thomas and Spiecker, Erdmann},
  journal={Tomography of Materials and Structures},
  volume={8},
  pages={100068},
  year={2025},
  publisher={Elsevier}
}

@article{bailey2017laser,
  title={Laser-Preparation of Geometrically Optimised Samples for X-Ray Nano-CT},
  author={Bailey, JJ and Heenan, TMM and Finegan, DP and Lu, X and Daemi, SR and Iacoviello, F and Backeberg, NR and Taiwo, OO and Brett, DJL and Atkinson, A and Shearing, PR},
  journal={Journal of Microscopy},
  volume={267},
  number={3},
  pages={384--396},
  year={2017},
  publisher={Wiley Online Library}
}

@article{jabbar2021survey,
  title={A Survey on Generative Adversarial Networks: Variants, Applications, and Training},
  author={Jabbar, Abdul and Li, Xi and Omar, Bourahla},
  journal={ACM Computing Surveys (CSUR)},
  volume={54},
  number={8},
  pages={1--49},
  year={2021},
  publisher={ACM, New York, NY}
}

@article{Wu2026survey,
title = {Generative Adversarial Networks for Image Super-Resolution: A Survey},
author = {Ziang Wu and Xuanyu Zhang and Yinbo Yu and Qi Zhu and Jerry Chun-Wei Lin and Chunwei Tian},
journal = {Computers, Materials and Continua},
volume = {87},
number = {3},
year = {2026},
issn = {1546-2218},
}

% ---------------------------------------------------------------
% Supplementary Information
% ---------------------------------------------------------------
\clearpage
\clearpage

% --- Start Supplementary Material ---
\beginsupplement

% Same title block as the main manuscript (macro defined in main_arxiv.tex)
\TitleBlock[Supplementary Information]

\section{Porous silica sample}

\FloatBarrier

\clearpage
\section{Sample preparation for tomography}

% See \figref{fig:supp_prep}.

\FloatBarrier

\FloatBarrier

\clearpage
\section{Spatial resolution of 3D reconstructions}

\FloatBarrier

\clearpage
\section{Comparison uninformed/informed nano-CT segmentation}

\FloatBarrier

\clearpage
\section{Pore size analysis}

\begin{figure} [h!]
\centering
  \includegraphics[width=12cm]{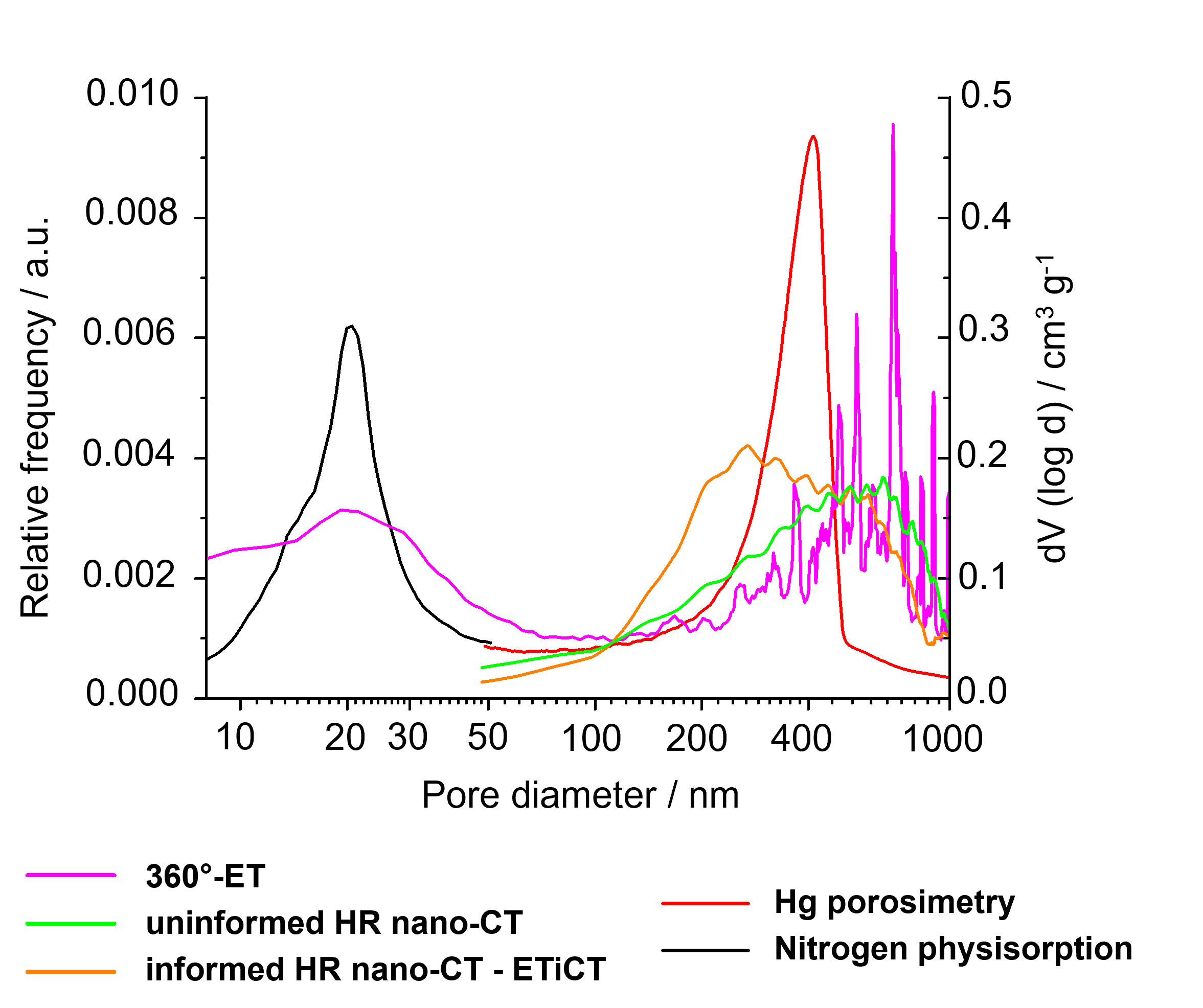}
  \caption{Pore size distributions for the first ETiCT strategy (ET-informed nano-CT segmentation), derived from the 360°-ET, uninformed HR nano-CT, and ET-informed HR nano-CT segmentations (cf. \figref{fig:ET-inf_nano-CT}). For comparison, the combined distribution from nitrogen physisorption and mercury intrusion porosimetry (Hg porosimetry) is also shown.
  }
  \label{fig:supp_PSD}
\end{figure}

\figref{fig:supp_PSD} shows pore size distributions from the scale-bridging analysis based on segmented 3D reconstructions of the first ETiCT strategy (cf. \figref{fig:ET-inf_nano-CT}). Supplementary Videos 10-12 visualize local pore sizes computed by fast local thickness algorithm for the 360°-ET volume, the segmented uninformed HR nano-CT volume, and the segmented ET-informed HR nano-CT volume used in \figref{fig:supp_PSD}.

In \figref{fig:supp_PSD}, the distributions from 360°-ET (pink) and uninformed HR nano-CT (green) appear to agree for larger macropores; however, registered slice-by-slice comparisons reveal that HR nano-CT tends to oversegment pores (i.e., too large). ET-informed HR nano-CT shifts the distribution toward smaller, more realistic pore sizes (orange). \\

Note that the ET volume samples only a small fraction of macropores, which results in a spiked rather than a continuous distribution. In addition, pores intersecting the ET volume boundary are partially truncated yet still counted, leading to an overemphasis of large pores (see Supplementary Videos 7 and 10). For comparability, HR nano-CT pore size distributions was resampled to a common voxel size of 2.4 nm; a moving average was applied to reduce binning noise. Residual undulations reflect the upsampling. \\

In the mesopore range, the ET-derived pore size distribution matches well with nitrogen physisorption (black). In the macropore range, ET and nano-CT agree with mercury intrusion porosimetry (red). Broader pore size distributions from nano-CT and ET relative to physisorption and intrusion arise because (i) enclosed pores are included, (ii) connectivity does not constrain the measurement, and (iii) surface roughness is realistically captured.

\FloatBarrier

\clearpage

\section{Validation and test score variability}

\clearpage

\section{LowRes and HighRes image pairs from training set}

\clearpage
\section{SuperRes results from validation set}

\clearpage
\section{Best SuperRes results}

Ten best SuperRes results (number of epochs) from the test sets w.r.t. to the metrics IoU, SRC, SSIM and ESSIM as listed in Table  \ref{tab:Test_Epochs_Top10}. Corresponding experimental LowRes and HighRes images pairs always shown for comparison, respectively.

\clearpage
\section{Proxigram analysis}

\clearpage
\section{Supplementary Videos}

\begin{itemize}
    \item Supplementary Video 1: 360°-ET tilt series (cf. \figref{fig:Proj_slices}) 
    \item Supplementary Video 2: HR nano-CT tilt series (cf. \figref{fig:Proj_slices}) 
    \item Supplementary Video 3: LFOV nano-CT tilt series (cf. \figref{fig:Proj_slices}) 
    \item Supplementary Video 4: 360°-ET slices from 3D reconstruction (cf. \figref{fig:Proj_slices}) 
    \item Supplementary Video 5: HR nano-CT slices from 3D reconstruction (cf. \figref{fig:Proj_slices}) 
    \item Supplementary Video 6: LFOV nano-CT slices from 3D reconstruction (cf. \figref{fig:Proj_slices}) 
    \item Supplementary Video 7: Segmented 360°-ET slices (cf. \figref{fig:ET-inf_nano-CT})
    \item Supplementary Video 8: Segmented uninformed HR nano-CT slices (cf. \figref{fig:ET-inf_nano-CT})
    \item Supplementary Video 9: Segmented ET-informed HR nano-CT slices (cf. \figref{fig:ET-inf_nano-CT})
    \item Supplementary Video 10: Local pore size determined by maximum sphere inscription (MSI) for the 360°-ET slices (cf. \figref{fig:supp_PSD})
    \item Supplementary Video 11: Local pore size determined by maximum sphere inscription (MSI) for the segmented uninformed HR nano-CT slices (cf. \figref{fig:supp_PSD})
    \item Supplementary Video 12: Local pore size determined by maximum sphere inscription (MSI) for the segmented ET-informed HR nano-CT slices (cf. \figref{fig:supp_PSD})
\end{itemize}

\end{document}